\RequirePackage{fix-cm}
\documentclass[11pt]{article}
\usepackage{geometry}
\usepackage{amsthm, amsmath, amssymb, bbm, bm, mathrsfs}
\usepackage[round]{natbib}
\usepackage[colorlinks, 
			linkcolor=blue,
			anchorcolor=blue,
			urlcolor=blue,
			citecolor=blue]{hyperref}
\usepackage{graphicx}
\usepackage{mathrsfs}
\usepackage{threeparttable}
\usepackage[title]{appendix}
\usepackage{url}
\usepackage{diagbox}
\usepackage{booktabs}
\usepackage{caption}
\usepackage{subfigure}
\usepackage{float}
\usepackage{listings}
\usepackage{multirow}
\usepackage{rotating}
\usepackage{longtable}
\usepackage{enumitem}
\usepackage{cases}
\usepackage{algorithm}
\usepackage{algorithmic}

\usepackage{xr}

\newtheorem{theorem}{Theorem}[section]

\newtheorem{lemma}{Lemma}[section]

\newtheorem{assumption}{Assumption}

\usepackage[normalem]{ulem}

\newtheoremstyle{mycase}{5pt}{5pt}{\upshape}{}{\bfseries}{.}{ }{} \theoremstyle{mycase}

\newtheoremstyle{myexample}{5pt}{5pt}{\upshape}{}{\bfseries}{.}{ }{} \theoremstyle{myexample}
\newtheorem{example}{Example}

\renewcommand{\theequation}{\thesection.\arabic{equation}}
\numberwithin{equation}{section}

\renewcommand{\hat}{\widehat}
\renewcommand{\tilde}{\widetilde}
\newcommand{\indep}{\perp\!\!\!\perp}
\newcommand{\Cov}{\mathrm{Cov}}
\newcommand{\Var}{\mathrm{Var}}
\newcommand{\dd}{\mathrm{d}}
\newcommand{\vech}{\mathrm{vech}}
\newcommand{\fr}{Fr{\'e}chet }

\newcommand{\bX}{\mathbf{X}}
\newcommand{\bZ}{\mathbf{Z}}

\newcommand{\bv}{\mathbf{v}}
\newcommand{\bU}{\mathbf{U}}
\newcommand{\bW}{\mathbf{W}}
\newcommand{\bA}{\mathbf{A}}
\newcommand{\bB}{\mathbf{B}}

\newcommand{\bI}{\mathbf{I}}

\newcommand{\bM}{\mathbf{M}}

\newcommand{\ba}{\mathbf{a}}

\newcommand{\tY}{\tilde{Y}}
\newcommand{\bbeta}{\bm{\beta}}

\newcommand{\mbR}{\mathbb{R}}

\newcommand{\mcA}{\mathcal{A}}
\newcommand{\mcB}{\mathcal{B}}
\newcommand{\mcC}{\mathcal{C}}

\newcommand{\mcT}{\mathcal{T}}
\newcommand{\mcH}{\mathcal{H}}

\newcommand{\mcS}{\mathcal{S}}

\newcommand{\mcF}{\mathcal{F}}

\newcommand{\bSigma}{\mathbf{\Sigma}}

\newcommand{\tr}{\operatorname{tr}}
\newcommand{\diag}{\operatorname{diag}}

\begin{document}
\allowdisplaybreaks[3] 
	
\title{\bf Testing the Conditional Significance of High-Dimensional Predictors for Random Objects}

\author{{Xingwei Liu$^1$, Yeqing Zhou$^2$, Wangli Xu$^1$\thanks{Corresponding author. Email: wlxu@ruc.edu.cn}}\\~\\
    {\small \it $^{1}$ Center for Applied Statistics and School of Statistics, Renmin University of China, Beijing, China}\\
    {\small \it $^{2}$ School of Mathematical Sciences, Tongji University, Shanghai, China}}

\date{}
\maketitle
\vspace{-0.8cm}
    
\begin{abstract}
Modern scientific applications increasingly involve complex data taking values in general metric spaces. Testing the conditional significance of Euclidean predictors for such non-Euclidean responses becomes particularly challenging when the predictor dimension diverges with the sample size. We develop a model-free test for this high-dimensional setting. Combining distance profile embedding with sufficient dimension reduction recasts the testing problem in terms of a residual cross-covariance operator. The distance between two profiles depends on a reference measure, which we either fix in advance or take to be the empirical response distribution. For both choices, we derive the asymptotic distribution of the test statistic under the null hypothesis and local alternatives. In the empirical case, we derive a signal-dependent bound on the estimation error, accounting for the dependence induced by using the same sample for estimation and testing. Under suitable conditions, the test retains the asymptotic local power of the oracle test when the empirical response distribution replaces the true marginal distribution as the reference measure. The testing procedure requires only pairwise response distances and matrix operations, avoiding resampling, optimization, and numerical integration. Numerical simulations and real-data applications demonstrate favorable performance and practical applicability across different response spaces.

\medskip
		
	
\end{abstract}

\section{Introduction}
The statistical analysis of non-Euclidean data has attracted growing interest, driven by the needs of modern applications in fields such as biomedical research, demography and transportation. Applications include regional PET intensity distributions in the Alzheimer's Disease Neuroimaging Initiative \citep{tian2025screening}, country-level mortality distributions \citep{petersen2019frechet}, and daily transportation networks constructed from New York taxi trips \citep{Zhou2022NetworkRW}. 
These and other types of non-Euclidean observations can be represented as random objects taking values in metric spaces. The following examples illustrate several such spaces and their associated metrics.

\begin{example}\label{ex:01}
 Let $\Omega_1$ be the space of probability distributions on $\mbR$ with finite second moments, equipped with the Wasserstein metric $d_W$. Here $d_W^2(\nu_1,\nu_2)=\int_0^1\{F_{\nu_1}^{-1}(t)-F_{\nu_2}^{-1}(t)\}^2\dd t$ with $F_{\nu_1}^{-1}(\cdot)$ and $F_{\nu_2}^{-1}(\cdot)$ denoting the quantile function for $\nu_1,\nu_2\in\Omega_1$, respectively. 
\end{example}

\begin{example}\label{ex:02}
    Let $\Omega_2=\{Y=(y_{ij})_{i,j=1}^m:Y=Y^T; Y\mathbf{1}_m=\mathbf{0}_m;-W\leq y_{ij}\leq0 \text{ for } i\neq j\}$ be the space of graph Laplacians of undirected weighted networks with a fixed number of nodes $m$ and bounded edge weights equipped with the Frobenius metric $d_F$. Here $W$ is some universal constant. $\mathbf{1}_m$ and $\mathbf{0}_m$ denote the $m$-vectors of ones and zeroes, respectively. 
\end{example}

\begin{example}\label{ex:03}
Let $\Omega_3=\mathbb S^2=\{Y\in\mathbb R^3:\|Y\|_2=1\}$ be the two-dimensional sphere, equipped with the geodesic distance $d_G(\nu_1,\nu_2)=\arccos(\nu_1^T\nu_2)$ for $\nu_1,\nu_2\in\Omega_3$. 
\end{example}

\begin{example}\label{ex:04}
    Let $\Omega_4$ be the space of symmetric positive semidefinite matrices in $\mbR^{m\times m}$, equipped with the Frobenius metric $d_F$. 
\end{example}

These metric-space-valued responses are often observed together with Euclidean covariates. A basic inferential question is whether a group of covariates contributes to the response after accounting for other covariates. In imaging genetics, for example, one may ask whether genetic variants are associated with PET intensity distributions after adjustment for clinical covariates, where the dimension of the predictors of interest can substantially exceed the sample size. 
For Euclidean responses, high-dimensional inference includes coefficient tests under specified regression models \citep{zhong2011tests,cui2018test} and model-free tests of predictor significance \citep{guo2025modelfree}. 

Analyzing random objects in general metric spaces poses substantial challenges, as these spaces need not possess a linear structure or be equipped with an inner product or a norm. The \fr regression framework of \cite{petersen2019frechet} provides a general approach extending conditional mean regression to metric-space-valued responses with Euclidean predictors. Subsequent developments include regression methods based on different targets \citep{Qiu2024,wang2026varying} and dimension reduction approaches developed from different perspectives \citep{Ying2022sdr,Bhattacharjee2023}. For inference on predictor effects,  \cite{Petersen2021WassersteinA} developed Wasserstein $F$-tests for overall and partial effects with density responses. More recently, \cite{Song2026IFR} proposed significance tests for global \fr regression in general metric spaces by introducing random multipliers. \cite{liu2026fr} introduced \fr regression-assisted tests for predictor significance based on sample splitting. 

Within the \fr regression framework, a natural formulation of predictor significance is through an analogue of conditional mean independence, which concerns whether the conditional \fr mean of the response depends on the predictors of interest given the remaining covariates. However, these predictors may also affect the conditional dispersion or other distributional features without changing the conditional \fr mean.
This motivates the study of predictor significance at the level of the entire conditional distribution. To this end, a tractable representation that preserves the distributional information of the non-Euclidean response is required. \cite{wang2024metricdistribution} introduced metric distribution functions and established conditions under which they uniquely determine the underlying probability measure. Similarly, \cite{dubey2024metric} developed distance profiles, defined as the distributions of distances from a random object to fixed reference points, for exploration and inference. Joint distance profiles further underpin the profile association of \cite{zhou2026association} and the mutual independence tests of \cite{chen2026dipmind}. 
However, their theoretical guarantees rely on a stringent structural assumption of one-to-one correspondence \citep{tan2026distance}.

More recently, \cite{tan2026distance} proposed distance profile embedding, which maps each object to its entire distance function in an $L_2$ space. Under suitable conditions, this map is injective and preserves the distributional information of the original random object. From this representation, they derived tests of independence and conditional independence. Their conditional independence test allows the conditioning variable to be random object. In a related approach, \cite{zhang2026conditional} proposed a conditional independence test in which generative neural networks estimate the conditional distributions of the embedded objects and a wild bootstrap approximates the null distribution of the test statistic. More directly related to predictor significance is the marginal coordinate test developed by \cite{chen2026marginal} for random object responses in a semi-supervised setting. 
Their test assesses the significance of each predictor given all the others. In some applications, however, the question is whether predictors with individually weak effects are jointly significant. We therefore consider the significance of a group of predictors given a fixed number of covariates. When the number of predictors in the group grows with the sample size, we develop new asymptotic theory to derive the limiting null distribution of the test statistic and characterize the power of the test against local alternatives. Estimating the distribution of the high-dimensional predictors of interest conditional on the remaining covariates can also be challenging.

In this paper, we develop a model-free test for high-dimensional predictor significance given a fixed set of low-dimensional covariates, with three main contributions. 
\begin{itemize}
    \item First, the test targets the conditional response distribution. We represent each response by its distance profile in an $L_2$ space defined by a reference measure. Under suitable conditions, distance profile embedding and sufficient dimension reduction characterize conditional independence through a vanishing residual cross-covariance operator. 
    This characterization allows us to adjust for the remaining covariates by least squares without estimating the full conditional distribution of either the response or the predictors of interest. 
    The resulting framework accommodates distributional changes beyond those in the conditional \fr mean. 
    \item Second, we establish the asymptotic theory of the proposed high-dimensional test for both fixed and empirical reference measures. A key  challenge arises when the same observations are used to construct both the distance profile embedding and the test statistic, inducing intricate dependence among the kernel entries. To address this challenge, we derive a bound on the empirical-reference error that explicitly captures its dependence on the strength of the underlying signal. This bound enables us to establish asymptotic normality under both the null hypothesis and local alternatives and, in particular, to show that the empirical-reference test achieves the same asymptotic local power as the oracle test based on the true marginal response distribution. 
    \item Third, we provide a computationally efficient implementation procedure based solely on pairwise response distances and matrix operations. With the empirical reference measure, the procedure requires neither specification of an external reference measure nor numerical integration. The asymptotic normal limiting distribution further eliminates the need for numerical optimization or resampling, making the procedure particularly attractive for high-dimensional applications.
\end{itemize}

Our theoretical and simulation results support the empirical response distribution as the default reference measure. The weight of each region equals the proportion of observed responses it contains. Because the observations themselves serve as reference points, the procedure requires neither an external reference measure nor numerical integration. With this choice, the test depends on the responses only through their intrinsic geometry as captured by pairwise distances. It is therefore invariant under isometric changes in coordinate representation, such as rotations of the coordinate axes for spherical data. Under suitable conditions, the resulting test matches the asymptotic local power of the oracle test based on the true marginal response distribution.

The remainder of the paper is organized as follows. Section~\ref{sec:reformulation} presents the problem reformulation. Section~\ref{sec:asymptotics} establishes the asymptotic results for both fixed and empirical reference measures. Section~\ref{sec:implementation} describes implementation. Sections~\ref{sec_simu} and~\ref{sec_realdata} report simulations and the ADNI analysis, respectively. Proofs, additional numerical studies and the mortality and taxi applications are provided in the Supplementary Material.

\textit{Notation.} Let $[p]=\{1,\ldots,p\}$ and $\mcA^c=[p]\setminus\mcA$ for $\mcA\subseteq[p]$. The subscript $\mcA$ selects the corresponding entries of a vector or rows of a matrix. The symbols $\mathbf0$ and $\bI_n$ denote a zero vector or matrix of the appropriate size and the $n\times n$ identity matrix, respectively. We use $\|\cdot\|_2$, $\|\cdot\|_F$ and $\|\cdot\|_{\mathrm{op}}$ for the Euclidean, Frobenius and operator norms, respectively, and $\tr(\cdot)$ for the trace. We write $\lambda_{\min}(\cdot)$ and $\lambda_{\max}(\cdot)$ for the smallest and largest eigenvalues of a symmetric matrix, respectively. For symmetric matrices of the same size, $\bA\preceq\bB$ means that $\bB-\bA$ is positive semidefinite. Let $\Phi(\cdot)$ denote the standard normal distribution function and $z_\alpha=\Phi^{-1}(\alpha)$. Throughout, $C$ denotes a generic positive constant independent of $n$ and $p$. For nonnegative sequences, we write $a_n\asymp b_n$ if $C^{-1}b_n\le a_n\le Cb_n$ for some $C\ge1$ and all sufficiently large $n$.

\section{Problem Reformulation}\label{sec:reformulation}

Let $Y$ be a random element taking values in a complete separable metric space $(\Omega,d)$ with an underlying probability space $(S,\mcF,P)$. Denote by $\mcB(\Omega)$ the Borel $\sigma$-algebra of $\Omega$ and by $P_Y=P\circ Y^{-1}$ the marginal distribution of $Y$ on $(\Omega,\mcB(\Omega))$. Let $\bX=(X_1,\dots,X_p)^T\in\mathbb{R}^p$ be a random vector with a positive definite covariance matrix $\bSigma=\Cov(\bX)$. We assume $E(\bX)=\mathbf0$ without loss of generality. Let $P_{Y|\bX}$ denote the conditional distribution of $Y$ given $\bX$.
For a given index set $\mathcal A\subseteq[p]$, we aim to test whether $\mathbf X_{\mathcal A}$ provides additional information about the conditional distribution of $Y$ given $\mathbf X_{\mathcal A^c}$.
The hypothesis of interest is formulated as 
\begin{equation}\label{eq_02}
    H_{0,\mcA}:P_{Y|\bX}=P_{Y|\bX_{\mcA^c}}\ a.e.\quad v.s. \quad H_{1,\mcA}:P_{Y|\bX}\neq P_{Y|\bX_{\mcA^c}},
\end{equation}
where $\bX_\mcA\in\mathbb{R}^{p_1}$ and $\bX_{\mcA^c}\in\mathbb{R}^{p_2}$ with $p_1+p_2=p$. 


Since the metric space $\Omega$ need not possess a linear structure, we seek a Hilbert space representation of $Y$ that preserves its distributional information. Following \cite{tan2026distance}, we adopt the distance profile embedding. Let $\lambda$ be a reference measure on $(\Omega,\mathcal B(\Omega))$, and let $L_2(\Omega,\lambda)$ denote the Hilbert space of real-valued Borel measurable functions that are square-integrable with respect to $\lambda$, with inner product $\langle f_1, f_2 \rangle_{\lambda}=\int f_1(u)f_2(u)\dd \lambda(u)$. 

\begin{assumption}\label{ass_00}
    $\lambda$ is a finite Borel measure on $\Omega$ such that $\operatorname{supp}(\lambda)=\Omega$ and $d(\cdot,\omega)\in L_2(\Omega,\lambda)$ for every $\omega\in\Omega$. 
\end{assumption}

Under Assumption~\ref{ass_00}, we define the distance profile embedding $\Phi_Y:\Omega\to L_2(\Omega,\lambda)$ by $\Phi_Y(\omega)=d(\cdot,\omega)$. Consequently, the random object $Y$ in $(\Omega,d)$ can be mapped as a random object $\tY:=\Phi_Y(Y)$ in $L_2(\Omega,\lambda)$. Since $\Phi_Y$ is continuous and injective with a Borel measurable inverse on its image, we have $\sigma(\widetilde Y)=\sigma(Y)$. We use sufficient dimension reduction to show that, under suitable conditions, the null hypothesis is equivalent to the vanishing of a residual cross-covariance operator. Specifically, the central subspace $\mcS_{\tY|\bX}$ is the smallest subspace spanned by $\bB\in\mathbb{R}^{p\times d}$ satisfying $\tY\indep \bX| \bB^T \bX$ with $d\leq p$. Whenever we invoke the central subspace, we write $\operatorname{span}(\bB)=\mcS_{\tY|\bX}$. We impose the following linearity assumption.

\begin{assumption}\label{ass_01}
    $E(\bX|\bB^T \bX)$ is a linear function of $\bB^T \bX$. 
\end{assumption}

Assumption~\ref{ass_01} is widely adopted in the sufficient dimension reduction literature \citep{li1991sliced,zhu2010cumulative,Ying2022sdr}. It holds when $\bX$ has an elliptically symmetric distribution with finite second moments, which includes  normal distributions and $t$-distributions \citep{cui2018test}. 
This assumption does not require specifying a regression model for $Y$ given $\mathbf X$. Under Assumption~\ref{ass_01}, the coefficient vector obtained by regressing any square-integrable transformation of $\widetilde Y$ on $\mathbf X$ lies in the central subspace. Exploiting this property, \cite{guo2025modelfree} applied a fixed, finite collection of transformations to the response and fitted least-squares regressions of the transformed responses on the predictors. They recovered the central subspace as the column space of the resulting coefficient matrix. 

We embed the random element $\tY$ into a separable reproducing kernel Hilbert space (RKHS) to include a rich class of transformation functions. For this direction, let $k(\cdot,\cdot)$ be a continuous positive definite kernel on $L_2(\Omega,\lambda)$ satisfying $E\{k(\tY,\tY)^2\}<C$, or equivalently, $E\|k(\tY,\cdot)\|_{\mcH_k}^4<C$. This bound holds for every fixed bounded kernel. Let $\mcH_k$ be the RKHS generated by $k(\cdot,\cdot)$. Define the cross-covariance operator $\mcC_{k}:\mcH_k\to\mathbb{R}^p$ by
$$
\mcC_{k}h=\Cov\{\bX,\langle k(\tY,\cdot),h\rangle_{\mcH_k}\},\quad \text{for} \quad h\in\mcH_k.
$$
Let $\bB_0$ be a basis matrix of $\operatorname{ran}(\bSigma^{-1}\mcC_{k})$, the range of the operator $\bSigma^{-1}\mcC_{k}$. We can show that $\operatorname{span}(\bB_0)\subseteq\mathcal{S}_{\tY|\bX}$ under Assumption~\ref{ass_01}. We further assume the coverage condition, $\operatorname{span}(\bB_0)=\mathcal{S}_{\tY|\bX}$, which is analogous to that used by \cite{guo2025modelfree} for transformed-response least squares. See \cite{li2018sufficient} for a detailed discussion. It is required only for the converse implication in Lemma~\ref{lemma_01} and is not needed to establish the asymptotic null distribution of the proposed test. Under this condition, the null hypothesis can be reformulated as follows. 


\begin{lemma}\label{lemma_01}
    Suppose that Assumptions~\ref{ass_00}--\ref{ass_01} and $\operatorname{span}(\bB_0)=\mathcal{S}_{\tY|\bX}$ hold. Then, for every $\mcA\subseteq[p]$, $H_{0,\mcA}$ in \eqref{eq_02} holds if and only if $H_{0,\mcA}':(\bB_0)_\mcA=\mathbf{0}$.
\end{lemma}

Motivated by Lemma~\ref{lemma_01}, we quantify the discrepancy between $(\bB_0)_{\mcA}$ and $\mathbf 0$ through least squares with respect to the $L_2$ metric. We denote $\phi=k(\tY,\cdot)\in\mcH_k$. Define the residualized response 
\begin{equation}\label{eq:response-population}
    \psi:=\phi-\mu_\phi-E\{(\phi-\mu_\phi)\otimes\bX_{\mcA^c}\}\bSigma_{\mcA^c,\mcA^c}^{-1}\bX_{\mcA^c},
\end{equation}
where $\mu_\phi=E\phi$ and $(\phi-\mu_\phi)\otimes\bX_{\mcA^c}$ denotes the tensor product. As usual, we omit the notation $\otimes$ throughout the paper. Thus $\psi$ is the residual from the best linear least-squares predictor of the RKHS feature given $\bX_{\mcA^c}$.  

\begin{lemma}\label{lemma_02}
It holds that $\|E(\bX_{\mcA}\psi)\|_{\mbR^{p_1}\otimes\mcH_k}=0$ if and only if $(\bB_0)_{\mcA}=\mathbf0$.
\end{lemma}

\section{Asymptotic Results}\label{sec:asymptotics}
\subsection{Fixed Reference Measure}\label{sec:fixed-reference}
Suppose that $\{(Y_i,\bX_i)\}_{i=1}^n$ are independent and identically distributed random objects taking values in $\Omega\times\mbR^p$. Let $\{\tY_i\}_{i=1}^n$ be the corresponding distance profile embeddings with respect to a fixed reference measure $\lambda$ and $\phi_i=k(\tY_i,\cdot)$ for a fixed kernel $k(\cdot,\cdot)$. We consider a high-dimensional setting in which $p_1$ diverges with the sample size $n$, while $p_2$ remains fixed. 

Denote $\bW_i=(1,(\bX_i)_{\mcA^c}^T)^T$ and $\bU_i=(\bX_i)_{\mcA}$ for $i=1,\dots,n$ with second-moment matrices $\bSigma_W=E(\bW\bW^T)$, $\bSigma_U=E(\bU\bU^T)$, and $\bSigma_{UW}=E(\bU\bW^T)$. 
Motivated by Lemma~\ref{lemma_02}, we construct a test of $H_{0,\mcA}$ by estimating $\|E(\bU\psi)\|_{\mbR^{p_1}\otimes\mcH_k}^2 =E\{(\bU_1^T\bU_2) \langle\psi_1,\psi_2\rangle_{\mcH_k}\}$. Since $E(\bX)=\mathbf{0}$ and $\bW$ includes an intercept, we can write the residual in \eqref{eq:response-population} as $\psi=\phi-E(\phi\bW^T)\bSigma_W^{-1}\bW$. We estimate $\psi_i$ by
\begin{equation}\label{eq:response-fit}
    \hat\psi_i=\phi_i-\bigg(\sum_{\ell=1}^n\phi_\ell\bW_\ell^T\bigg)\bigg(\sum_{\ell=1}^n\bW_\ell\bW_\ell^T\bigg)^{-1}\bW_i.
\end{equation}
To ensure invariance to a common shift of the testing predictors, we apply U-centering \citep{szekely2014partial} to the Gram matrix of $\bU_1,\ldots,\bU_n$. Let $G_{ij}=\bU_i^T\bU_j$ for $i\ne j$ and $G_{ii}=0$. For $n\ge4$, the U-centered matrix $\tilde{\mathbf G}$ has zero diagonal and off-diagonal entries
\begin{equation}\label{eq:u-centered-gram}
    \tilde G_{ij}=G_{ij}-\frac{g_i+g_j}{n-2}
       +\frac{g_\cdot}{(n-1)(n-2)},\quad i\ne j,
\end{equation}
where $g_i=\sum_{j=1}^n G_{ij}$ and $g_\cdot=\sum_{i=1}^n g_i$. We propose the test statistic
\begin{equation}\label{eq_tf}
    T_n^{f}=\frac{1}{n(n-1)}\sum_{i\ne j}\tilde G_{ij}\langle\hat\psi_i,\hat\psi_j\rangle_{\mcH_k}.
\end{equation}
U-centering and the intercept in $\bW_i$ ensure that $T_n^f$ and the variance estimator defined below are location-invariant with respect to the predictors (Lemma~\ref{lem:location-u-centering}).

Let $S_i=\bU_i\psi_i\in\mathcal K_n$ with $\mathcal K_n=\mbR^{p_1}\otimes\mcH_k$.
Define the second-moment operator $\mathcal V_n=E(S_i\otimes S_i)$, where $S_i\otimes S_i$ maps $x$ to $\langle S_i,x\rangle_{\mathcal K_n}S_i$. Under $H_{0,\mcA}$, $E(S_i)=0$, so $\mathcal V_n$ is also the covariance operator. The variance parameter is $\nu_n^2=\tr(\mathcal V_n^2)=E\{(\bU_1^T\bU_2)^2\langle\psi_1,\psi_2\rangle_{\mcH_k}^2\}$. Throughout the asymptotic results, we assume $0<\nu_n^2<\infty$ for each $n$. To derive its limiting distribution, several assumptions are required. 

\begin{assumption}\label{ass_04}
$1/C\leq\lambda_{\min}({\bSigma}_W)\leq\lambda_{\max}({\bSigma}_W)\leq C$, and $E(\|\bW\|_2^4)\leq C$. 
\end{assumption}

\begin{assumption}\label{ass_05}
For every deterministic vector $\bv$, $E(\bv^T\bU)^4\le C(\bv^T\bSigma_U \bv)^2$. 
\end{assumption}

\begin{assumption}\label{ass_06}
For two independent copies $(\bU_1,\psi_1)$ and $(\bU_2,\psi_2)$, as $p_1,n\to\infty$, $E\{(\bU_1^T\bU_2)^4\langle\psi_1,\psi_2\rangle_{\mcH_k}^4\}= o(n\nu_n^4)$, $\tr(\mathcal V_n^4)=o(\nu_n^4)$,
and 
\begin{equation}\label{eq:response-fitting-condition}\|\bSigma_U\|_{\mathrm{op}}\|\bSigma_{UW}\|_F^2=o(\nu_n^2),\quad \tr(\bSigma_U^2)=o(n\nu_n^2). 
\end{equation}
\end{assumption}

Assumption~\ref{ass_04} is mild for the fixed and low-dimensional $\bW$. 
Assumption~\ref{ass_05} is the $L_4$--$L_2$ norm equivalence condition \citep[Definition~1.5]{Mendelson2020RobustCE}. It holds for linear transformations of random vectors with independent, standardized components and uniformly bounded fourth moments, and is also weaker than the commonly imposed pseudo-independence assumption \citep{cui2018test}. 
The first two conditions in Assumption~\ref{ass_06} are used to apply the martingale central limit theorem \citep{zhong2011tests,cui2018test,liu2026ensemble}, while the condition in \eqref{eq:response-fitting-condition} controls the effect of estimating the response residuals. Specifically, $\|\bSigma_U\|_{\mathrm{op}}\|\bSigma_{UW}\|_F^2=o(\nu_n^2)$ restricts the correlations among the covariates, and $\tr(\bSigma_U^2)=o(n\nu_n^2)$ holds, for example, when $\nu_n^2\asymp\tr(\bSigma_U^2)$, as in standard Euclidean linear models \citep{zhong2011tests}. 


\begin{theorem}\label{th_01}
Suppose Assumptions~\ref{ass_00}--\ref{ass_06} hold. Under $H_{0,\mcA}$, as $p_1,n\to\infty$, it holds that 
\begin{equation*}
 \frac{\sqrt{n(n-1)}T_n^f}{\sqrt{2}\nu_n}\overset{d}{\to}N(0,1).
\end{equation*}
\end{theorem}

The standardization of $T_n^f$ in Theorem~\ref{th_01} depends on the unknown variance parameter $\nu_n^2$. We propose the estimator $\hat\nu_n^f{}^2=\sum_{i\ne j}\tilde G_{ij}^{2}\langle\hat\psi_i,\hat\psi_j\rangle_{\mcH_k}^2/\{n(n-1)\}$. The following theorem shows that the estimator is ratio consistent. 

\begin{theorem}\label{th_02}
Suppose Assumptions~\ref{ass_04}--\ref{ass_06} hold. As $n,p_1\to\infty$, it holds that 
\begin{equation*}
 \frac{\hat\nu_n^f{}^2}{\nu_n^2}\overset{p}{\to}1.
\end{equation*}
\end{theorem}

Consequently, by Theorems~\ref{th_01}--\ref{th_02} and Slutsky's theorem, an asymptotic level-$\alpha$ test rejects when ${\sqrt{n(n-1)}T_n^f}/{(\sqrt{2}\hat\nu_n^f{})}>z_{1-\alpha}$. 
Next, we investigate the local power of the proposed test. Define the following family of local alternatives as 
\begin{equation}\label{eq:emp-local}
\mathscr{L}(\tY,\bX)=\bigg\{(\tY,\bX):\|E(\bX_{\mcA}\psi)\|_{\mathcal K_n}^2=O\bigg(\frac{\nu_n}{n}\bigg)\bigg\}, 
\end{equation}
which specifies the order of the nonzero mean score. Theorem~\ref{th_03} establishes the limiting distribution under the local alternatives.

\begin{theorem}\label{th_03}
Suppose Assumptions~\ref{ass_00}--\ref{ass_06} hold. For the local alternatives $(\tY,\bX)\in\mathscr{L}(\tY,\bX)$, as $n,p_1\to\infty$, it holds that 
\begin{equation*}
 \frac{\sqrt{n(n-1)}}{\sqrt2\nu_n}\{T_n^f-\|E(\bX_{\mcA}\psi)\|_{\mathcal K_n}^{2}\}\overset{d}{\to} N(0,1).
\end{equation*}
\end{theorem}

Combining Theorems~\ref{th_02}--\ref{th_03}, the asymptotic power under the local alternatives of the $\alpha$-level test is  
\begin{equation}\label{eq_12}
   1-\Phi\bigg(z_{1-\alpha}-\frac{\sqrt{n(n-1)}}{\sqrt2\nu_n}\|E(\bX_{\mcA}\psi)\|_{\mathcal K_n}^{2}\bigg). 
\end{equation}

\subsection{Empirical Reference Measure}\label{sec_32}
The test statistic $T_n^f$ in \eqref{eq_tf} depends on the responses through the kernel matrix of their distance profiles. For kernels based on inner products or distances in $L_2(\Omega,\lambda)$, computing this matrix involves integration with respect to $\lambda$. For example, Gaussian kernels require the distance
\begin{equation}\label{eq_distance}
    \|\tY_i-\tY_j\|_\lambda^2=\int_\Omega\{d(u,Y_i)-d(u,Y_j)\}^2\dd\lambda(u).
\end{equation}
The choice of $\lambda$ may affect the power of the test. In general metric spaces, it may be difficult to find a reference measure that permits explicit integration or efficient sampling. The empirical response distribution offers a natural alternative, simplifying computation and giving greater weight to regions of high response probability. Using the same responses to construct the reference measure and compute the statistic introduces additional dependence, which we account for when deriving the asymptotic null distribution and local power of the test.

Throughout this subsection, we assume that $E\{(1+\|\bW\|_2^2)d(Y,y_0)^4\}\le C$ for some $y_0\in\Omega$. This condition on the response distance holds automatically under Assumption~\ref{ass_04} when the response space is bounded, as in Examples~\ref{ex:02}--\ref{ex:03}.
Throughout this subsection, we take $\lambda=P_Y$ in Assumption~\ref{ass_00} and restrict $\Omega$ to the support of $P_Y$.
The empirical reference measure is $\lambda_n=n^{-1}\sum_{\ell=1}^n\delta_{Y_\ell}$, where $\delta_y$ denotes the Dirac measure at $y$. Then the distance corresponding to \eqref{eq_distance} is given by 
\[
\|\tY_i-\tY_j\|_{\lambda_n}^2=\frac1n\sum_{\ell=1}^n\{d(Y_\ell,Y_i)-d(Y_\ell,Y_j)\}^2.
\]
For the asymptotic analysis in this subsection, we consider radial kernels of the form
\[
 k_n(\tY_i,\tY_j)=\rho\bigg(\frac1n\sum_{\ell=1}^n\{d(Y_\ell,Y_i)-d(Y_\ell,Y_j)\}^2\bigg), 
\]
where $\rho:[0,\infty)\to\mbR$. Denote $\phi_i^e=k_n(\tY_i,\cdot)\in\mcH_{k_n}$, and denote by $\hat\psi_i^e$ the residual obtained from \eqref{eq:response-fit} with $\phi_\ell$ replaced by $\phi_\ell^e$. The empirical-reference statistic is
\begin{align}\label{eq:emp-T}
 T_n^e=\frac{1}{n(n-1)}\sum_{i\ne j}\tilde G_{ij}\langle{\hat\psi_i^e},{\hat\psi_j^e}\rangle_{\mcH_{k_n}}.
\end{align}
Replacing the empirical distribution by the true marginal response distribution $P_Y$ while keeping $\rho(\cdot)$ fixed gives the population kernel
\begin{equation}\label{eq_21}
    k(\tY_i,\tY_j)=\rho\bigg(\int_\Omega\{d(u,Y_i)-d(u,Y_j)\}^2\dd P_Y(u)\bigg).
\end{equation}
Here the distance profiles are viewed as elements of $L_2(\Omega,P_Y)$. All population quantities below use $k$. Let $\phi=k(\tY,\cdot)\in\mcH_k$ and let $\psi$ be its population residual as in \eqref{eq:response-population}. Recall that $S_i=\bU_i\psi_i\in\mathcal K_n$, $\mathcal V_n=E(S_i\otimes S_i)$, and  $\nu_n^2=\tr(\mathcal V_n^2)=E\{(\bU_1^T\bU_2)^2\langle\psi_1,\psi_2\rangle_{\mcH_k}^2\}$. The following conditions control the dependence introduced by the empirical reference measure.

\begin{assumption}\label{ass:emp-kernel}
The function $\rho(\cdot)$ satisfies $\rho(0)=1$ and $|\rho(s)-\rho(t)|\leq C|s-t|$ for all $s,t\geq0$. For every $m\geq1$, the radial kernel induced by $m^{-1}\sum_{\ell=1}^m\delta_{Z_\ell}$ is almost surely positive definite on the set of distance profiles, where $Z_1,\ldots,Z_m$ are independent copies of $Y$.
\end{assumption}

\begin{assumption}\label{ass:emp2}
$E(\bU|\bW)$ is a linear function of $\bW$, and $E(\bU\bU^T|Y,\bW)\preceq C(1+\|\bW\|_2^2)\bSigma_U$ a.e.
\end{assumption}

Assumption~\ref{ass:emp-kernel} is satisfied by the Gaussian kernel $\rho(t)=\exp\{-t/(2h^2)\}$ and the rational quadratic kernel $\rho(t)=(1+t/a)^{-\beta}$ for fixed $h,a,\beta>0$, with Lipschitz constants $1/(2h^2)$ and $\beta/a$, respectively.
The first part of Assumption~\ref{ass:emp2} is similar to Assumption~\ref{ass_01}, and the same elliptical-distribution argument applies. 
The second part allows the upper bound on the conditional second moment matrix of $\bU$ to grow with $\|\bW\|_2^2$. Under $H_{0,\mcA}$, it suffices that $\Var(\bU|\bW)\preceq C(1+\|\bW\|_2^2)\bSigma_U$. In particular, it holds for Gaussian predictors, and for multivariate $t$ predictors with fixed degrees of freedom greater than four under Assumption~\ref{ass_04} \citep{ding2016conditional}. Hence the bound allows heteroscedasticity, whereas a constant conditional covariance condition is widely adopted in sliced average variance estimation \citep{li2007save}. 
The following theorem establishes the asymptotic normality of $T_n^e$ under $H_{0,\mcA}$.

\begin{theorem}\label{th:emp-null}
Suppose Assumptions~\ref{ass_00}--\ref{ass:emp2} hold. Under $H_{0,\mcA}$, as $n,p_1\to\infty$,
\[
 \frac{\sqrt{n(n-1)}T_n^e}{\sqrt{2}\nu_n}\overset{d}{\to}N(0,1).
\]
\end{theorem}

Similarly, we estimate the variance parameter $\nu_n^2$ by $\hat\nu_n^e{}^2=\sum_{i\ne j}\tilde G_{ij}^2\langle\hat\psi_i^e,\hat\psi_j^e\rangle_{\mcH_{k_n}}^2/\{n(n-1)\}$. The following theorem shows that the estimator is also ratio consistent.

\begin{theorem}\label{th:emp-var}
Suppose Assumptions~\ref{ass_04}--\ref{ass:emp2} hold. Then, as $n,p_1\to\infty$,
\[
 \frac{\hat\nu_n^e{}^2}{\nu_n^2}\overset{p}{\to}1.
\]
\end{theorem}

Consequently, an asymptotic level-$\alpha$ test rejects $H_{0,\mcA}$ when $\sqrt{n(n-1)}T_n^e/(\sqrt{2}\hat\nu_n^e)>z_{1-\alpha}$. Under the local alternatives \eqref{eq:emp-local} with $\psi$, $\mathcal K_n$ and $\nu_n$ defined by $k(\cdot,\cdot)$, the next theorem gives the limiting distribution of $T_n^e$ centered at this signal.

\begin{theorem}\label{th:emp-local}
Suppose Assumptions~\ref{ass_00}--\ref{ass:emp2} hold and $\|\bSigma_U\|_{\mathrm{op}}=o(\nu_n)$.
Suppose also that $\rho(\cdot)$ is twice continuously differentiable on $[0,\infty)$ and $\sup_{s\ge0}|\rho''(s)|\le C$. For the local alternatives $(\tY,\bX)\in\mathscr{L}(\tY,\bX)$, as $n,p_1\to\infty$, it holds that 
\begin{equation*}
 \frac{\sqrt{n(n-1)}}{\sqrt2\nu_n}\{T_n^e-\|E(\bX_{\mcA}\psi)\|_{\mathcal K_n}^{2}\}\overset{d}{\to} N(0,1).
\end{equation*}
\end{theorem}

The kernel conditions hold for the Gaussian kernel with fixed bandwidth and for the rational quadratic kernel with fixed $a,\beta>0$. The additional spectral condition $\|\bSigma_U\|_{\mathrm{op}}=o(\nu_n)$ ensures that the empirical-reference error is negligible at the local testing scale. In particular, when $\nu_n^2\asymp\tr(\bSigma_U^2)$, it is equivalent to $\lambda_{\max}(\bSigma_U)^2/\tr(\bSigma_U^2)\to0$, which indicates that no single squared eigenvalue dominates the sum of squared eigenvalues.


Let $T_n^f$ denote the oracle statistic based on the population kernel $k(\cdot,\cdot)$ in \eqref{eq_21}. We bound $T_n^e-T_n^f$ to quantify the effect of using the same sample to estimate the reference measure and compute the test statistic. Under the local alternatives and conditions of Theorem~\ref{th:emp-local}, Lemmas~\ref{prop:emp-gaussian-transfer} and~\ref{lem:location-u-centering} establish that 
$$
T_n^e-T_n^f=O_p\bigg(\sqrt{\frac{\|E(\bX_{\mcA}\psi)\|_{\mathcal K_n}^2\|\bSigma_U\|_{\mathrm{op}}}{n}}+\frac{\|\bSigma_U\|_{\mathrm{op}}}{n}+\frac{\tr(\bSigma_U^2)^{1/2}}{n^{3/2}}\bigg).
$$
Since $\|E(\bX_{\mcA}\psi)\|_{\mathcal K_n}^2=O(\nu_n/n)$ under the local alternatives, this signal-dependent bound yields $n(T_n^e-T_n^f)/\nu_n=o_p(1)$.
Together with the variance consistency established in Theorem~\ref{th:emp-var}, this result yields the asymptotic local power in \eqref{eq_12}, evaluated at the population kernel in \eqref{eq_21}. Thus the empirical-reference test matches the asymptotic local power of the oracle test with reference measure $P_Y$.

\section{Implementation}
\label{sec:implementation}

The implementation consists of constructing the distance profile kernel matrix, residualizing it with respect to the nuisance covariates, and computing two off-diagonal sums. 
We first give the procedure for the empirical reference measure, followed by outlines for direct integration and Monte Carlo approximation under a fixed reference measure. 

\subsection{Empirical Reference Measure}\label{sec:empirical-implementation}
We construct a matrix $\mathbf H$ whose off-diagonal entries are the summands in \eqref{eq:emp-T}. Averaging these entries gives $T_n^e$, and averaging their squares gives the variance estimator $(\hat\nu_n^e)^2$. 
Let $\mathbf{D}=(d(Y_i,Y_j))_{i,j=1}^n$ be the response distance matrix. Let $\mathbb{U}\in\mathbb R^{n\times p_1}$ and $\mathbb{W}\in\mathbb R^{n\times q}$ have rows $\bU_i^T$ and $\bW_i^T$, respectively, where $q=p_2+1$ and the first column of $\mathbb{W}$ is the intercept. Suppose $n\ge4$, $n>q$ and $\mathbb{W}$ has full column rank. Write $\circ$ for the Hadamard product. 

Under the empirical reference measure $\lambda_n=n^{-1}\sum_{\ell=1}^n\delta_{Y_\ell}$, the matrix of squared distances between profiles is

\begin{equation}\label{eq:implementation-profile-distance}
\mathbf{L}=\frac{\operatorname{diag}(\mathbf{D}^T\mathbf{D})\mathbf1_n^T+\mathbf1_n\operatorname{diag}(\mathbf{D}^T\mathbf{D})^T-2\mathbf{D}^T\mathbf{D}}{n}.
\end{equation}
Denote the $(i,j)$-th element of $\mathbf{L}$ by $L_{ij}$. It is verified that $L_{ij}=\|\tY_i-\tY_j\|_{\lambda_n}^2$ in Section~\ref{sec_discussion_imple}. For a radial kernel of the form considered in Section~\ref{sec_32}, apply $\rho(\cdot)$ entry-wise to obtain $K_{ij}=\rho(L_{ij})$ and form the matrix $\mathbf{K}=(K_{ij})_{i,j=1}^n$. The projection matrix can be calculated as $\mathbf{P}_W=\mathbf{I}_n-\mathbb{W}(\mathbb{W}^T\mathbb{W})^{-1}\mathbb{W}^T$ and $\widehat{\mathbf{K}}=\mathbf{P}_W\mathbf{K}\mathbf{P}_W$. For numerical computation, the Moore--Penrose inverse can replace the ordinary inverse.  
The intercept accounts for centering the response features. When there are no nuisance covariates, $\mathbf{P}_W=\mathbf{I}_n-\mathbf1_n\mathbf1_n^T/n$. 
Form $\mathbf G$ from $\mathbb U\mathbb U^T$ by setting its diagonal to zero, then compute $\tilde{\mathbf G}$ by \eqref{eq:u-centered-gram}. Define ${\mathbf H}=\tilde{\mathbf G}\circ\widehat{\mathbf K}$, whose diagonal is zero.
Then compute
\begin{equation*}
 T_n^e=\frac{\mathbf1_n^T\mathbf{H}\mathbf1_n}{n(n-1)},\quad \hat\nu_n^e{}^2=\frac{\tr(\mathbf{H}^T\mathbf{H})}{n(n-1)}.
\end{equation*}
For $\hat\nu_n^e{}^2>0$, set
\begin{equation}\label{eq:implementation-calibration}
 Z_n=\frac{\sqrt{n(n-1)}T_n^e}{\sqrt{2}\hat\nu_n^e},\quad p_{\mathrm{asy}}=1-\Phi(Z_n).
\end{equation}
Under the assumptions of Theorems~\ref{th:emp-null} and~\ref{th:emp-var}, the asymptotic level-$\alpha$ test rejects when $Z_n>z_{1-\alpha}$. These steps are summarized in Algorithm~\ref{alg:distance-profile-test}.

\begin{algorithm}[htbp]
\caption{Matrix implementation with the empirical reference measure}
\label{alg:distance-profile-test}
\begin{algorithmic}[1]
\REQUIRE Distance matrix $\mathbf{D}$, predictor matrix $\mathbb{U}$,  nuisance matrix $\mathbb{W}$, positive definite kernel $k_n$ with fixed parameters, and significance level $\alpha$; $n\geq4$, $n>q$.
\STATE Treat the columns of $\mathbf{D}$ as distance profiles. Compute $\mathbf{L}$ by \eqref{eq:implementation-profile-distance} and set ${K}_{ij}=k_n(\tY_i,\tY_j)$. 
\STATE Compute $\mathbf{P}_W=\mathbf{I}_n-\mathbb{W}(\mathbb{W}^T\mathbb{W})^{-1}\mathbb{W}^T$, and $\widehat{\mathbf{K}}=\mathbf{P}_W\mathbf{K}\mathbf{P}_W$.
\STATE Set $G_{ij}=\bU_i^T\bU_j$ for $i\ne j$ and $G_{ii}=0$. Compute $\tilde{\mathbf G}$ by \eqref{eq:u-centered-gram}, and form ${\mathbf H}=\tilde{\mathbf G}\circ\widehat{\mathbf K}$.
\STATE Compute $T_n^e=\mathbf1_n^T\mathbf{H}\mathbf1_n/\{n(n-1)\}$ and $\hat\nu_n^e{}^2=\|\mathbf{H}\|_F^2/\{n(n-1)\}$.
\IF{$\hat\nu_n^e{}^2>0$}
\STATE Compute $Z_n$ and $p_{\mathrm{asy}}$ from
\eqref{eq:implementation-calibration}, and reject if $Z_n>z_{1-\alpha}$.
\ELSE
\STATE Report a zero variance estimate and an undefined normal calibration.
\ENDIF
\ENSURE $T_n^e$, $\hat\nu_n^e{}^2$, and $Z_n$, $p_{\mathrm{asy}}$, and the test decision.
\end{algorithmic}
\end{algorithm}

\subsection{Fixed Reference Measure: Direct Integration}
The main difference from Section~\ref{sec:empirical-implementation} is that we compute $\mathbf L$ by direct integration with respect to a fixed reference measure $\lambda$. Specifically, define $\mathbf{L}^\lambda=(L^\lambda_{ij})_{i,j=1}^n$ by 
$$L^\lambda_{ij}=\int_\Omega\{d(u,Y_i)-d(u,Y_j)\}^2\dd\lambda(u).$$
The geometry of $(\Omega,d)$ and the choice of $\lambda$ may permit an explicit formula for the integral. For example, geodesic distance on $\mathbb S^2$ with normalized surface measure permits a spherical-harmonic expansion \citep{atkinson2012spherical}; see details in Section~\ref{sec_discussion_imple}. For a radial kernel considered in Section~\ref{sec_32}, set $K_{ij}=\rho(L^\lambda_{ij})$. With the resulting $\mathbf{K}$, the test is carried out as in Algorithm~\ref{alg:distance-profile-test}.

\subsection{Fixed Reference Measure: Monte Carlo Approximation}
When direct integration is infeasible but sampling from a fixed probability measure $\lambda$ is possible, generate $y_1,\dots,y_m$ independently from $\lambda$ and independently of the observed data. Replace $\lambda$ by the empirical measure $\lambda^{(m)}=m^{-1}\sum_{\ell=1}^m\delta_{y_\ell}$ to obtain
\[
 L^{(m)}_{ij}=\int_\Omega\{d(u,Y_i)-d(u,Y_j)\}^2\dd\lambda^{(m)}(u)
 =\frac1m\sum_{\ell=1}^m\{d(y_\ell,Y_i)-d(y_\ell,Y_j)\}^2.
\]
Set $K_{ij}=\rho(L^{(m)}_{ij})$ and proceed as in Algorithm~\ref{alg:distance-profile-test}.

\section{Simulations}\label{sec_simu}
We investigate the finite-sample size and power of the proposed test for responses taking values in the spaces of probability distributions, graph Laplacians, and spheres, as detailed in Examples~\ref{ex:01}--\ref{ex:03}. The space of symmetric positive semidefinite matrices in Example~\ref{ex:04} is studied in Section~\ref{sec_simu_spd}. 
We compare its performance with existing methods across settings, examine the effect of different reference measures, and assess the Gaussian approximation to the finite-sample null distribution.

\subsection{Probability Distribution}
To assess the finite-sample performance of the proposed methods, we first consider random objects taking values in the space of probability distributions on $\mathbb R$ with finite second moments, equipped with the $2$-Wasserstein metric.
The random response $Y$ is generated conditionally on $\bX\in\mbR^p$ by adding noise to the quantile functions. 
For each observation $i=1,\dots,n$, the mean and standard deviation of the Gaussian distribution are generated conditionally on $\bX_i$ as follows 
\begin{equation}\label{eq:15}
    \eta_i|\bX_i\sim N(\mu_i,0.5^2),\quad\sigma_i|\bX_i\sim\text{Gamma}(\theta_i^2,\theta_i^{-1}),
\end{equation}
where the Gamma distribution is parameterized by shape and scale. The corresponding distributional response is represented as a quantile function 
$$
Y_i=\eta_i+\sigma_i\Phi^{-1}(\cdot).
$$ 
We independently sample $100$ observations $\{Y_{i}^{(\ell)}\}_{\ell=1}^{100}$ from each distributional response $Y_i$ to mimic practical data-generation scenarios. 

\noindent\textbf{Simulation 1 (Linear Structure).} Suppose that $\mu_i$ and $\theta_i$ in \eqref{eq:15} depend on the covariates through the following relationship,
\[
\mu_i = X_{i1} + 2X_{i2}+\sum_{r=4}^p \beta_{r-3} X_{ir}, \quad 
\theta_i = 3 + |X_{i1}| + 2|X_{i2}|+\sum_{r=4}^p \beta_{r-3} |X_{ir}|,
\]
where the covariates $\bX_i=(X_{i1}, \dots, X_{ip})^T, i=1,2,\dots, n$, are generated from two distributions: (1) normal: a multivariate normal distribution $N_p(0, \bSigma)$, and (2) uniform: $\bX\sim\bSigma^{1/2}\bZ$ with $\bZ=(Z_{1}, \dots, Z_{p})^T$ and $Z_j\sim\operatorname{Uniform}(-\sqrt{3},\sqrt{3})$ independently for $j=1,\dots,p$. Here, $\bSigma=(\sigma_{rs})$ with $\sigma_{rs} = 0.3^{|r-s|}$ for $r,s = 1, \dots, p$. We fix $p_2=3$ and $\mcA^c=\{1,2,3\}$, $(n,p_1)\in\{(50,20),(100,80),(150,400)\}$. We consider two cases for $\bbeta=(\beta_1,\dots,\beta_{p_1})^T$: (a) non-sparse case: $\beta_j=\|\bbeta\|_2/\sqrt{p_1/2}$ for $j=1,\dots,p_1/2$ and $\beta_j=0$, otherwise; (b) sparse case: $\beta_j=\|\bbeta\|_2/\sqrt{5}$ for $j=1,\dots,5$ and $\beta_j=0$, otherwise, where $\|\bbeta\|_2\in\{0,0.5,1,1.5,2\}$, with $\|\bbeta\|_2=0$ corresponding to the null hypothesis.

\noindent\textbf{Simulation 2 (Non-linear Structure).} 
Suppose $\mu_i$ in \eqref{eq:15} depend on the covariates through a non-linear relationship
\[
\mu_i=X_{i1}+2X_{i2}
+3\tanh\bigg(\sum_{r=4}^p\beta_{r-3} X_{ir}\bigg),
\]
and $\theta_i$ is fixed at $\theta_i=3$. The covariates are generated in the same manner as in Simulation~1, and the sparse and non-sparse signal cases for $\beta_r$'s are identical to those specified in Simulation~1.

The proposed test is implemented with the empirical reference measure $\lambda_n=n^{-1}\sum_{i=1}^n\delta_{Y_i}$ and the Gaussian kernel $K_{ij}=\exp\{-L_{ij}/(2h^2)\}$, where $L_{ij}$ is defined in \eqref{eq:implementation-profile-distance}. While the asymptotic results in Section~\ref{sec:asymptotics} are established for fixed kernel parameters, we adopt the median heuristic \citep{chen2026projective} for bandwidth selection in practice, setting $2h^2=\operatorname{median}\{L_{ij}:i<j\}$. The sensitivity of the proposed test to bandwidth selection is investigated in Sections~\ref{sec:supp-gaussian-bandwidth} and~\ref{sec:supp-kernel-bandwidth} of the Supplementary Material.
We compare our method with Wasserstein regression inference (WRI) in \cite{Petersen2021WassersteinA}, which focuses on testing overall and partial effects with density responses, and inference for \fr regression (IFR) proposed by \cite{Song2026IFR}. WRI is calibrated by Satterthwaite's approximation as implemented in the \texttt{WRI} package, and $50$ randomizations are performed for IFR per test. We also include the conditional distance profile embedding test (DPE) of \cite{tan2026distance}, where we use Euclidean distances for the covariates and $2$-Wasserstein distances for the responses, with empirical reference measures and Gaussian profile kernels using median bandwidths. 
To accommodate the high-dimensional covariates of interest, we apply each comparison method to each of the $p_1$ covariates, controlling for the first three covariates. The $p$-values are combined by the Bonferroni calibration. We report empirical size and power based on $500$ repetitions at significance level $0.05$.

Tables~\ref{tab:simulation1-size-power} and~\ref{tab:simulation2-size-power} summarize the results of Simulations~1 and~2, respectively. 
The results show that the proposed test performs well under both linear and nonlinear dependence structures.
Its empirical size approaches the nominal level as $n$ and $p_1$ increase together, while its power increases with signal strength and consistently exceeds that of IFR and DPE. IFR generally controls size well but has limited power, particularly for non-sparse signals in high dimensions. DPE is markedly conservative  across different $(n,p_1)$ in both Simulations~1 and~2, and has almost no power with $(n,p_1)=(150,400)$.
WRI suffers substantial size inflation, which prevents a direct power comparison at the nominal level. A plausible explanation for its inflation is upper-tail error in Satterthwaite's approximation to the weighted chi-square distribution, compounded by finite-sample covariance estimation error. 

\begin{table}[!htbp]
\centering
\caption{Empirical size and power in Simulation~1.}
\label{tab:simulation1-size-power}
\footnotesize
\setlength{\tabcolsep}{1.3pt}
\renewcommand{\arraystretch}{1.15}
\makebox[\textwidth][c]{%
\begin{tabular*}{1.04\textwidth}{@{\extracolsep{\fill}}cc*{4}{c}@{\hspace{4pt}}*{4}{c}@{\hspace{8pt}}*{4}{c}@{\hspace{4pt}}*{4}{c}@{}}
\toprule
\multirow{3}{*}{$(n,p_1)$} & \multirow{3}{*}{$\|\bbeta\|_2$} & \multicolumn{8}{c}{Normal covariates} & \multicolumn{8}{c}{Uniform covariates} \\
\cmidrule(lr){3-10}\cmidrule(l){11-18}
 & & \multicolumn{4}{c}{Non-sparse} & \multicolumn{4}{c}{Sparse} & \multicolumn{4}{c}{Non-sparse} & \multicolumn{4}{c}{Sparse} \\
\cmidrule(lr){3-6}\cmidrule(lr){7-10}\cmidrule(lr){11-14}\cmidrule(l){15-18}
 & & Ours & WRI & IFR & DPE & Ours & WRI & IFR & DPE & Ours & WRI & IFR & DPE & Ours & WRI & IFR & DPE \\
\midrule
\multirow{5}{*}{$(50,20)$} & $0.0$ & .072 & .174 & .060 & .004 & .072 & .174 & .060 & .004 & .070 & .200 & .054 & .000 & .070 & .200 & .054 & .000 \\
 & $0.5$ & .134 & .390 & .066 & .066 & .134 & .394 & .066 & .044 & .120 & .356 & .054 & .064 & .112 & .430 & .060 & .046 \\
 & $1.0$ & .452 & .838 & .086 & .314 & .390 & .912 & .102 & .254 & .428 & .866 & .078 & .368 & .368 & .942 & .088 & .270 \\
 & $1.5$ & .714 & .978 & .152 & .552 & .626 & .988 & .214 & .448 & .690 & .980 & .168 & .606 & .634 & .996 & .210 & .512 \\
 & $2.0$ & .848 & .994 & .272 & .686 & .778 & .996 & .412 & .556 & .842 & .996 & .296 & .730 & .774 & 1.000 & .462 & .654 \\
\midrule
\multirow{5}{*}{$(100,80)$} & $0.0$ & .064 & .178 & .048 & .000 & .064 & .178 & .048 & .000 & .068 & .158 & .048 & .000 & .068 & .158 & .048 & .000 \\
 & $0.5$ & .136 & .246 & .060 & .002 & .134 & .432 & .080 & .000 & .154 & .268 & .058 & .000 & .126 & .532 & .046 & .000 \\
 & $1.0$ & .458 & .684 & .062 & .096 & .386 & .990 & .086 & .014 & .476 & .750 & .058 & .044 & .392 & .998 & .066 & .010 \\
 & $1.5$ & .776 & .904 & .092 & .292 & .708 & 1.000 & .186 & .076 & .768 & .940 & .086 & .180 & .730 & 1.000 & .208 & .088 \\
 & $2.0$ & .904 & .966 & .104 & .458 & .864 & 1.000 & .470 & .172 & .918 & .984 & .106 & .300 & .896 & 1.000 & .540 & .202 \\
\midrule
\multirow{5}{*}{$(150,400)$} & $0.0$ & .056 & .218 & .054 & .000 & .056 & .218 & .054 & .000 & .050 & .212 & .058 & .000 & .050 & .212 & .058 & .000 \\
 & $0.5$ & .098 & .242 & .052 & .000 & .078 & .492 & .060 & .000 & .100 & .198 & .056 & .000 & .056 & .588 & .050 & .000 \\
 & $1.0$ & .224 & .388 & .062 & .000 & .262 & 1.000 & .056 & .000 & .208 & .428 & .058 & .000 & .200 & 1.000 & .066 & .000 \\
 & $1.5$ & .422 & .580 & .054 & .000 & .486 & 1.000 & .118 & .000 & .372 & .568 & .058 & .000 & .442 & 1.000 & .164 & .000 \\
 & $2.0$ & .542 & .676 & .062 & .000 & .654 & 1.000 & .368 & .000 & .478 & .644 & .058 & .000 & .670 & 1.000 & .528 & .000 \\
\bottomrule
\end{tabular*}%
}
\end{table}
\begin{table}[!htbp]
\centering
\caption{Empirical size and power in Simulation~2.}
\label{tab:simulation2-size-power}
\footnotesize
\setlength{\tabcolsep}{1.3pt}
\renewcommand{\arraystretch}{1.15}
\makebox[\textwidth][c]{%
\begin{tabular*}{1.0\textwidth}{@{\extracolsep{\fill}}cc*{4}{c}@{\hspace{4pt}}*{4}{c}@{\hspace{8pt}}*{4}{c}@{\hspace{4pt}}*{4}{c}@{}}
\toprule
\multirow{3}{*}{$(n,p_1)$} & \multirow{3}{*}{$\|\bbeta\|_2$} & \multicolumn{8}{c}{Normal covariates} & \multicolumn{8}{c}{Uniform covariates} \\
\cmidrule(lr){3-10}\cmidrule(l){11-18}
 & & \multicolumn{4}{c}{Non-sparse} & \multicolumn{4}{c}{Sparse} & \multicolumn{4}{c}{Non-sparse} & \multicolumn{4}{c}{Sparse} \\
\cmidrule(lr){3-6}\cmidrule(lr){7-10}\cmidrule(lr){11-14}\cmidrule(l){15-18}
 & & Ours & WRI & IFR & DPE & Ours & WRI & IFR & DPE & Ours & WRI & IFR & DPE & Ours & WRI & IFR & DPE \\
\midrule
\multirow{5}{*}{$(50,20)$} & $0.0$ & .070 & .164 & .050 & .000 & .070 & .164 & .050 & .000 & .060 & .152 & .050 & .000 & .060 & .152 & .050 & .000 \\
 & $0.5$ & .648 & 1.000 & .086 & .490 & .572 & 1.000 & .110 & .422 & .610 & .998 & .128 & .594 & .522 & 1.000 & .138 & .512 \\
 & $1.0$ & .890 & 1.000 & .160 & .732 & .848 & 1.000 & .262 & .656 & .902 & 1.000 & .274 & .794 & .816 & 1.000 & .350 & .744 \\
 & $1.5$ & .944 & 1.000 & .222 & .780 & .902 & 1.000 & .340 & .690 & .936 & 1.000 & .302 & .832 & .912 & 1.000 & .434 & .788 \\
 & $2.0$ & .956 & 1.000 & .228 & .780 & .934 & 1.000 & .378 & .696 & .954 & 1.000 & .336 & .854 & .934 & 1.000 & .478 & .804 \\
\midrule
\multirow{5}{*}{$(100,80)$} & $0.0$ & .060 & .126 & .036 & .000 & .060 & .126 & .036 & .000 & .058 & .130 & .048 & .000 & .058 & .130 & .048 & .000 \\
 & $0.5$ & .728 & .998 & .064 & .246 & .608 & 1.000 & .064 & .118 & .738 & .994 & .072 & .250 & .616 & 1.000 & .106 & .134 \\
 & $1.0$ & .956 & .998 & .080 & .550 & .908 & 1.000 & .208 & .408 & .952 & .998 & .082 & .570 & .902 & 1.000 & .364 & .470 \\
 & $1.5$ & .984 & .998 & .078 & .626 & .944 & 1.000 & .328 & .502 & .980 & .998 & .106 & .688 & .956 & 1.000 & .508 & .578 \\
 & $2.0$ & .986 & .998 & .092 & .658 & .960 & 1.000 & .368 & .534 & .994 & .996 & .112 & .712 & .974 & 1.000 & .562 & .604 \\
\midrule
\multirow{5}{*}{$(150,400)$} & $0.0$ & .050 & .172 & .026 & .000 & .050 & .172 & .026 & .000 & .052 & .168 & .060 & .000 & .052 & .168 & .060 & .000 \\
 & $0.5$ & .518 & .856 & .032 & .000 & .386 & 1.000 & .038 & .000 & .468 & .826 & .052 & .000 & .338 & 1.000 & .080 & .000 \\
 & $1.0$ & .802 & .916 & .080 & .000 & .672 & 1.000 & .180 & .000 & .776 & .870 & .058 & .000 & .654 & 1.000 & .318 & .000 \\
 & $1.5$ & .882 & .916 & .064 & .002 & .778 & 1.000 & .280 & .002 & .852 & .842 & .060 & .000 & .734 & 1.000 & .472 & .000 \\
 & $2.0$ & .918 & .886 & .068 & .002 & .806 & 1.000 & .354 & .004 & .886 & .830 & .056 & .000 & .792 & 1.000 & .558 & .000 \\
\bottomrule
\end{tabular*} 
}
\end{table}

\subsection{Graph Laplacian}
We consider graph Laplacians in Example~\ref{ex:02} as a second type of metric-space-valued response. 
Denote by $\vech$ the half-vectorization operator that stacks the upper triangular elements of a symmetric and centered matrix, excluding the diagonal. For each observation $i = 1, \dots, n$, the random components $(l_{i1}, \dots, l_{id})$ are generated conditionally on $\bX_i$ according to
\begin{equation}\label{a:eq:16}
l_{ir} \overset{i.i.d.}{\sim} \text{Beta}(\alpha_{i1}, \alpha_{i2}), \quad r = 1, \dots, d.
\end{equation}
The corresponding graph Laplacian responses are obtained as $Y_i = \vech^{-1}(-l_{i1}, \dots, -l_{id})$. We perform the following simulation to investigate the performance with categorical covariates $\bX$

\noindent\textbf{Simulation 3 (Categorical Covariates).} 
Set $m=10$ and $d=m(m-1)/2=45$. Suppose that $\alpha_{i1}$ and $\alpha_{i2}$ in \eqref{a:eq:16} depend on the covariates through
\[
\alpha_{i1}=3.5+2.5\sin\bigg(\sum_{j=1}^p\beta_j(X_{ij}-0.5)\bigg),
\quad \alpha_{i2}=7-\alpha_{i1},
\]
where the covariates $X_{ij}$ are independently generated from $B(1,0.5)$. Here, $\mcA^c=\varnothing$ and $(n,p)\in\{(50,20),(100,80),(150,400)\}$. We use the same sparse and non-sparse coefficient patterns as in Simulation~1, with $p_1$ replaced by $p$ and $\|\bbeta\|_2\in\{0,0.05,0.1,0.2,0.4\}$. 
We additionally compare the proposed test with the \fr ANOVA of \cite{Dubey2019FrchetAO}. For \fr ANOVA, we divide the observations into two groups according to $X_{ij}=0$ or $1$, apply the two-sample test for equality of \fr means and variances, and repeat this for $j=1,\dots,p$. The resulting $p$-values are combined by the Bonferroni calibration. 
Since there are no conditioning covariates, we consider DPE, implemented as an independence test  as in Section~4 of \cite{tan2026distance}, for comparison. The remaining settings are unchanged from Simulation~1.

Table~\ref{tab:simulation3-size-power} reports empirical size and power for the proposed test, IFR, \fr ANOVA, and DPE. Generally, the conclusions are similar to those in Simulations~1--2. The proposed test maintains empirical size close to the nominal level across the settings, and its power increases with signal strength under both sparse and non-sparse alternatives, consistently exceeding that of IFR and DPE. IFR generally controls size well but has limited power, particularly for non-sparse signals in high dimensions. \fr ANOVA exhibits size inflation, which complicates power comparisons at the nominal level. DPE is conservative throughout and has almost no power when $p=400$.

\begin{table}[!htbp]
\centering
\caption{Empirical size and power in Simulation~3.}
\label{tab:simulation3-size-power}
\small
\setlength{\tabcolsep}{3pt}
\renewcommand{\arraystretch}{1}
\begin{tabular*}{0.9\textwidth}{@{\extracolsep{\fill}}cc*{8}{c}@{}}
\toprule
\multirow{2}{*}{$({n},p)$} & \multirow{2}{*}{$\|\bbeta\|_2$} & \multicolumn{4}{c}{Non-sparse} & \multicolumn{4}{c}{Sparse} \\
\cmidrule(lr){3-6}\cmidrule(l){7-10}
 & & Ours & IFR & ANOVA & DPE & Ours & IFR & ANOVA & DPE \\
\midrule
\multirow{5}{*}{$(50,20)$} & $0$ & .058 & .062 & .192 & .006 & .058 & .062 & .192 & .006 \\
 & $0.05$ & .132 & .072 & .184 & .032 & .118 & .070 & .172 & .020 \\
 & $0.1$ & .382 & .064 & .162 & .176 & .396 & .066 & .250 & .190 \\
 & $0.2$ & .854 & .078 & .316 & .630 & .888 & .090 & .480 & .650 \\
 & $0.4$ & .958 & .274 & .464 & .824 & .972 & .472 & .786 & .848 \\
\midrule
\multirow{5}{*}{$(100,80)$} & $0$ & .042 & .052 & .106 & .008 & .042 & .052 & .106 & .008 \\
 & $0.05$ & .102 & .052 & .104 & .010 & .106 & .060 & .106 & .018 \\
 & $0.1$ & .428 & .046 & .088 & .128 & .408 & .054 & .128 & .132 \\
 & $0.2$ & .918 & .052 & .088 & .582 & .912 & .050 & .328 & .600 \\
 & $0.4$ & .968 & .076 & .090 & .764 & .976 & .384 & .828 & .848 \\
\midrule
\multirow{5}{*}{$(150,400)$} & $0$ & .050 & .054 & .076 & .000 & .050 & .054 & .076 & .000 \\
 & $0.05$ & .086 & .058 & .092 & .000 & .074 & .062 & .092 & .000 \\
 & $0.1$ & .270 & .066 & .080 & .000 & .270 & .068 & .084 & .002 \\
 & $0.2$ & .678 & .062 & .070 & .012 & .724 & .054 & .252 & .024 \\
 & $0.4$ & .818 & .072 & .040 & .030 & .848 & .330 & .832 & .046 \\
\bottomrule
\end{tabular*}
\end{table}

\subsection{Two-dimensional Sphere}
We consider random objects taking values on the two-dimensional sphere in Example~\ref{ex:03}, equipped with the geodesic distance $d_G(y,y')=\arccos(y^Ty')$. We investigate the difference among four reference measures through the following simulation. 

\noindent\textbf{Simulation 4 (Choice of Reference Measure).}
For each observation, generate
\[
V_i=(1,0.5X_{i1}+X_{i2}+2\sum_{r=4}^p\beta_{r-3}X_{ir},0.5X_{i3})^T+0.5\varepsilon_i,\quad
 Y_i=V_i/\|V_i\|_2,
\]
where $\varepsilon_i\overset{i.i.d.}{\sim} N_3(0,\mathbf I_3)$ is independent of the covariates. Generate the covariates from the Gaussian distribution in Simulation~1, with $p_2=3$, $\mcA^c=\{1,2,3\}$, and $(n,p_1)\in\{(50,20),(100,80),(150,400)\}$. Retain the sparse and non-sparse coefficient patterns of Simulation~1, with $\|\bbeta\|_2\in\{0,0.1,0.2,0.3,0.4\}$. 

We compare the empirical reference $\lambda_n$, the normalized uniform surface measure $\lambda_U$, and two non-uniform probability measures
\[
 \frac{\dd\lambda_a}{\dd\lambda_U}(u)
 =0.2+0.8\frac{5\exp(5a^Tu)}{\sinh(5)},
 \quad a\in\{e_1,e_2\},
\]
where $e_1=(1,0,0)^T$ and $e_2=(0,1,0)^T$. These measures have full support, but emphasize different regions of the sphere. For the uniform reference $\lambda_U$, we truncate the series in \eqref{eq:sphere-harmonic-distance} at $128$ terms (Section~\ref{sec_discussion_imple}). For each non-uniform reference $\lambda_{e_1},\lambda_{e_2}$, we approximate the integral by weighted quadrature on a $32\times128$ grid. The median rule determines the bandwidth separately for each reference measure. We compare the four reference-measure versions of our test with IFR and DPE. The other settings remain the same as Simulation~1. 

\begin{figure}[!htbp]
    \centering
    \includegraphics[width=0.9\linewidth]{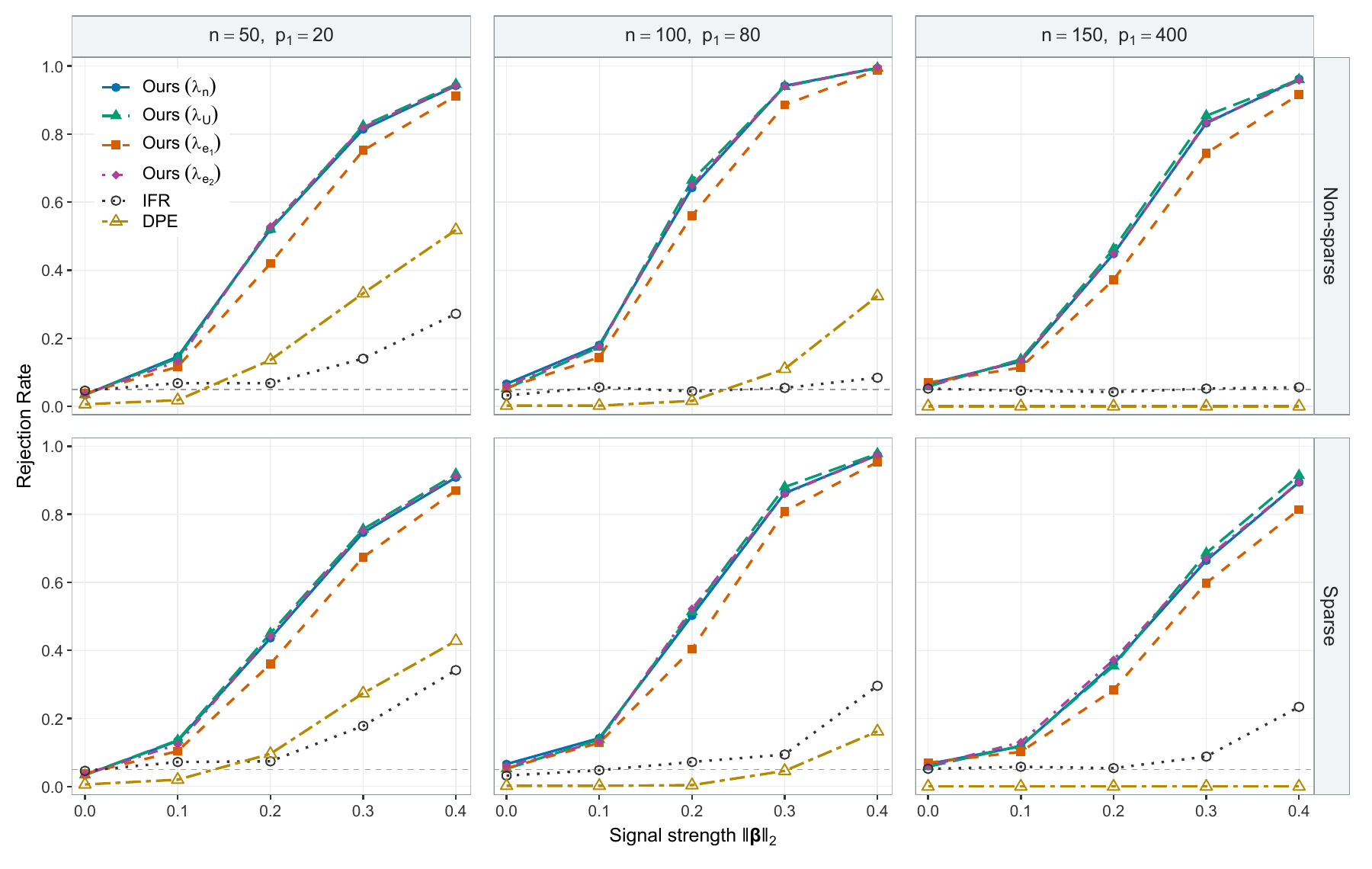}
    \caption{Empirical size and power in Simulation~4 under different reference measures.}
    \label{fig_02}
\end{figure}

Figure~\ref{fig_02} compares empirical size and power under the four reference measures. Generally, the proposed tests and IFR control the type I error rate well, whereas DPE is conservative. All four reference measures yield good power overall, although the differences among them show that the choice of reference measure affects power. The empirical reference $\lambda_n$ is consistently among the best-performing choices across the sample sizes, dimensions, and sparse and non-sparse alternatives considered, with power close to that of $\lambda_U$ and $\lambda_{e_2}$ and generally higher than that of $\lambda_{e_1}$. In addition to its strong power performance, the empirical reference entails less computation than the fixed-reference implementations considered here; see the analysis of computational complexity in Section~\ref{sec_discussion_imple}. The empirical reference is also flexible and readily applicable across response spaces, without requiring a prescribed population reference measure or integration over the response space. Taken together, these advantages lead us to recommend the empirical reference measure as the default choice in practice.

\begin{figure}
    \centering
    \includegraphics[width=1\linewidth]{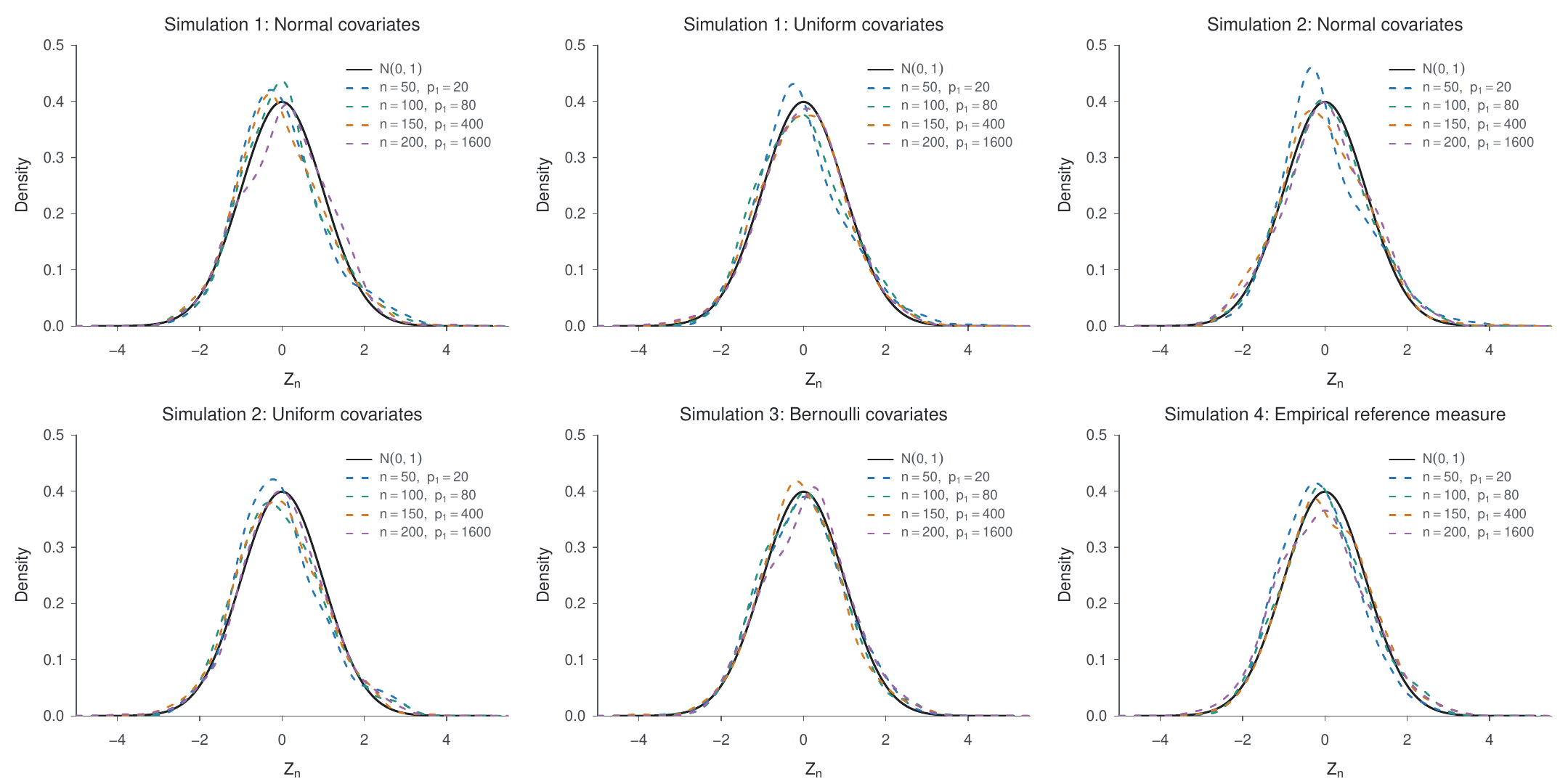}
    \caption{Empirical null densities of the standardized test statistic in Simulations~1--4. }
    \label{fig_01}
\end{figure}

We finally examine the finite-sample accuracy of the Gaussian approximation under the null hypothesis in Simulations~1--4, additionally considering $(n,p_1)=(200,1600)$. Figure~\ref{fig_01} compares kernel density estimates of the standardized statistic with the standard Gaussian density. The close agreement at the larger sample sizes indicates that the normal approximation is reasonable in these settings. 

Additional simulations in the Supplementary Material (Sections~\ref{sec_simu_spd}--\ref{sec:supp-reference-points}) show that the proposed test has higher power than IFR and DPE for detecting interaction and dispersion effects in positive definite matrix responses.
On the sphere, the empirical and oracle tests have similar local power, and both power curves approach the theoretical curve as $n$ and $p_1$ increase.
Sensitivity analyses indicate that the Gaussian kernel performs well overall, particularly at larger bandwidths, and that power stabilizes with a moderate number of reference points.

\section{Real Data Analysis}
\label{sec_realdata}

The Alzheimer's Disease Neuroimaging Initiative (ADNI) collects longitudinal brain imaging, genetic data and clinical assessments. These data are available to approved researchers through the LONI Image and Data Archive at \url{https://ida.loni.usc.edu/}, and are also analyzed in \cite{tian2025screening} and \cite{xu2026multicollinearity}. 
We examine whether genome-wide single-nucleotide polymorphisms (SNPs) are jointly associated with regional positron emission tomography (PET) intensity distributions and whether association remains after adjustment for a small screened set.

We analyze PET images from 42 regions defined by the automated anatomical labeling atlas at baseline, month 6 and month 12. Matching imaging and clinical records across visits and linking them to autosomal genotype records yields 235 participants, comprising 49 with Alzheimer's disease, 117 with mild cognitive impairment and 69 cognitively normal participants. For each participant, region and visit, the response is the empirical distribution of finite voxel intensities, represented by 201 midpoint quantiles. Using the same sample of $n=235$ participants, we conduct 126 separate analyses, one for each region--visit pair.

For the genetic predictors, we retain SNPs with at most $5\%$ missing genotypes and a minor allele count of at least 10, leaving 547,603 of the 582,591 autosomal SNPs. Missing genotypes are imputed by the observed mean dosage at each SNP, and the genotype columns are standardized. 
In all tests, $\bW$ includes an intercept and five clinical covariates (age, sex, weight, NPISCORE and FAQSCORE). We impute missing clinical values using visit-specific means before standardizing the covariates.

We first apply the proposed global test to all eligible SNPs for each response, using the empirical reference measure and the Gaussian kernel with the median bandwidth rule described in Section~\ref{sec_simu}. 24 responses have $p<0.05$, and 11 remain below 0.05 after Benjamini--Hochberg (BH) adjustment across all 126 responses \citep{benjamini1995controlling}. These 11 responses involve six temporal regions, including the right superior temporal region at all three visits, and are carried forward for screening. Table~\ref{tab:adni-results} reports the global $p$-values and BH-adjusted $p$-values.
For each retained response, we follow the Fr\'echet-SIS procedure of \cite{tian2025screening} and rank SNPs by increasing marginal general residual sum of squares. For the fixed range $d=1,\ldots,30$, we add the first $d$ SNPs to the clinical controls and jointly test the other $547603-d$ SNPs. To summarize each path, let $d_*$ be the smallest evaluated size for which all remaining-group $p$-values from $d_*$ through $30$ exceed $0.05$.

\begin{table}[!htbp]
\centering
\begin{threeparttable}
\small
\caption{Global and remaining-group tests controlling $30$ SNPs for the 11 ADNI responses retained. L and R denote left and right. A dash indicates that no $d_*$ exists among the 30 evaluated sizes.}\label{tab:adni-results}
\setlength{\tabcolsep}{5pt}
\begin{tabular}{@{}llrrrr@{}}
\toprule
Region & Visit & Global $p$ & Global BH $p$ & $d_*$ & Remaining $p_{30}$ \\
\midrule
Fusiform, R & Baseline & 0.0015 & 0.0240 & 16 & 0.7368 \\
Superior temporal, R & Baseline & $1.31\times10^{-5}$ & $8.25\times10^{-4}$ & 1 & 0.8933 \\
Middle temporal pole, R & Baseline & $3.28\times10^{-4}$ & 0.0088 & 15 & 0.2953 \\
\midrule
Hippocampus, R & Month 6 & 0.0042 & 0.0485 & 25 & 0.0752 \\
Superior temporal, L & Month 6 & $6.09\times10^{-5}$ & 0.0026 & --- & 0.0102 \\
Superior temporal, R & Month 6 & $7.25\times10^{-6}$ & $8.25\times10^{-4}$ & --- & 0.0010 \\
Middle temporal pole, L & Month 6 & $5.43\times10^{-4}$ & 0.0114 & 2 & 0.7178 \\
Middle temporal pole, R & Month 6 & $3.50\times10^{-4}$ & 0.0088 & 4 & 0.5990 \\
\midrule
Superior temporal, R & Month 12 & $7.47\times10^{-4}$ & 0.0134 & 18 & 0.2817 \\
Middle temporal pole, L & Month 12 & 0.0017 & 0.0240 & 2 & 0.3471 \\
Middle temporal pole, R & Month 12 & 0.0040 & 0.0485 & 16 & 0.9207 \\
\bottomrule
\end{tabular}
\end{threeparttable}
\end{table}

Nine responses have $d_*$ between $1$ and $25$. For the right superior temporal region at baseline, the leading screened SNPs are rs7658290 and rs2556097. The remaining-group $p$-value increases from $0.0622$ after adjustment for the first SNP to $0.4541$ after both are included, and stays above $0.05$ thereafter. At month 12, no remaining association is detected for this region from $d=18$ onward. At month 6, however, both superior temporal regions retain evidence of association after adjustment for the first $30$ screened SNPs.

The remaining-group tests supplement Fr\'echet-SIS by testing whether SNPs outside the screened set retain association with regional PET intensity distributions. For nine responses, no remaining association is detected after adjustment for a small screened set. For the other two, association remains after adjustment for the first $30$ SNPs. \cite{tian2025screening} retained the top $10$ SNPs for each region and visit in their ADNI analysis. Our tests additionally examine whether association remains among the unselected SNPs. 

Appendix~\ref{sec:mortality} applies the same screening and testing procedure to country-level indicators and female age-at-death distributions. Appendix~\ref{sec:taxi} illustrates global and partial testing for daily Manhattan taxi networks with noise predictors added to the observed covariates.

\section{Conclusion}
We develop a model-free test for the group significance of high-dimensional predictors given low-dimensional covariates, with responses taking values in general metric spaces. The test combines sufficient dimension reduction with an RKHS representation of response distance profiles. For both fixed and empirical reference measures, we establish asymptotic normality, prove consistency of the variance estimator and derive the asymptotic local power. Under suitable conditions, the empirical-reference test attains the same asymptotic local power as the oracle test with the true marginal response distribution as its reference measure. Simulations and real-data analyses illustrate the performance of the procedure across response spaces, with particular emphasis on the empirical reference measure. Directions for future research include relaxing the linearity and coverage conditions, accommodating high-dimensional adjustment covariates, and developing formal inference following predictor screening.

\bibliographystyle{apalike}
\bibliography{reference}

@article{xu2026multicollinearity,
  title={Multicollinearity-agnostic feature screening for non-{Euclidean} responses: {A} factor adjusted approach},
  author={Xu, Moshu and Cai, Leheng and Shi, Yanmei and Guo, Xu and Hu, Qirui},
  journal={arXiv preprint arXiv:2609.08178},
  year={2026}
}

@article{chen2026projective,
  title={Projective kernel two-sample test in high dimensions},
  author={Chen, Yuexin and Marron, J. S. and Xu, Wangli and Zhang, Jin-Ting},
  journal={Journal of the American Statistical Association},
  year={2026},
  note = {To appear}
}

@article{zhang2026conditional,
  title={Conditional Independence Testing for Random Objects via Generative Models},
  author={Zhang, Yi and Yang, Yun and Shao, Xiaofeng},
  year={2026},
  journal={arXiv preprint arXiv:2611.28222}
}

@article{szekely2014partial,
  title={Partial Distance Correlation with Methods for Dissimilarities},
  author={Sz{\'e}kely, G{\'a}bor J. and Rizzo, Maria L.},
  journal={The Annals of Statistics},
  volume={42},
  pages={2382--2412},
  year={2014}
}

@article{liu2026fr,
  title   = {Conditional Mean Dependence Testing and Measure for Random Objects},
  author  = {Liu, Xingwei and Xu, Wangli and Zhang Jin-Ting},
  journal = {Journal of the American Statistical Association},
  year    = {2026},
  note    = {To appear}
}

@article{zhou2026association,
  title={Association and Independence Test for Random Objects},
  author={Zhou, Hang and M{\"u}ller, Hans-Georg},
  journal={The Annals of Statistics},
  volume={54},
  pages={1923--1949},
  year={2026}
}

@article{chen2026dipmind,
  title={{DiPMInd}: Distance Profile Based Mutual Independence Testing for Random Objects},
  author={Chen, Yaqing and Dubey, Paromita},
  journal={The Annals of Statistics},
  volume={54},
  pages={1768--1792},
  year={2026}
}

@article{wang2024metricdistribution,
  title={Nonparametric Statistical Inference via Metric Distribution Function in Metric Spaces},
  author={Wang, Xueqin and Zhu, Jin and Pan, Wenliang and Zhu, Junhao and Zhang, Heping},
  journal={Journal of the American Statistical Association},
  volume={119},
  pages={2772--2784},
  year={2024}
}

@article{wang2026varying,
  title   = {Varying-coefficient {Fr\'echet} regression},
  author  = {Wang, Yanzhao and Zhang, Jianqiang and Xu, Wangli},
  journal = {Statistica Sinica},
  year    = {2026},
  note    = {To appear}
}

@article{Bhattacharjee2023,
author = {Satarupa Bhattacharjee and Hans-Georg M{\"u}ller},
title = {{Single index {Fr{\'e}}chet regression}},
volume = {51},
journal = {The Annals of Statistics},
pages = {1770--1798},
year = {2023}
}

@article{Ying2022sdr,
  title={{F}r{\'e}chet sufficient dimension reduction for random objects},
  author={Chao Ying and Zhou Yu},
  journal={Biometrika},
  year={2022},
  volume={109},
  pages={975--992}
}

@article{Qiu2024,
  author  = {Rui Qiu and Zhou Yu and Ruoqing Zhu},
  title   = {Random Forest Weighted Local {Fr{\'e}}chet Regression with Random Objects},
  journal = {Journal of Machine Learning Research},
  year    = {2024},
  volume  = {25},
  pages   = {1--69}
}

@article{benjamini1995controlling,
  title={Controlling the False Discovery Rate: A Practical and Powerful Approach to Multiple Testing},
  author={Benjamini, Yoav and Hochberg, Yosef},
  journal={Journal of the Royal Statistical Society: Series B (Methodological)},
  volume={57},
  pages={289--300},
  year={1995}
}

@article{tian2025screening,
  title={Feature screening for metric space-valued responses based on {Fr{\'e}chet} regression with its applications},
  author={Tian, Bing and Kang, Jian and Zhong, Wei},
  journal={Biometrics},
  volume={81},
  pages={ujaf007},
  year={2025}
}

@article{petersen2019frechet,
  title={Fr{\'e}chet Regression for Random Objects with {Euclidean} Predictors},
  author={Petersen, Alexander and M{\"u}ller, Hans-Georg},
  journal={The Annals of Statistics},
  volume={47},
  pages={691--719},
  year={2019}
}

@book{atkinson2012spherical,
  title={Spherical Harmonics and Approximations on the Unit Sphere: An Introduction},
  author={Atkinson, Kendall and Han, Weimin},
  year={2012},
  series={Lecture Notes in Mathematics},
  volume={2044},
  publisher={Springer}
}

@article{Dubey2019FrchetAO,
  title={{F}r{\'e}chet analysis of variance for random objects},
  author={Paromita Dubey and Hans-Georg M{\"u}ller},
  journal={Biometrika},
  year={2019},
  volume={106},
  pages={803--821}
}

@article{Zhou2022NetworkRW,
  title={Network Regression with Graph Laplacians},
  author={Yidong Zhou and Hans-Georg M{\"u}ller},
  journal={Journal of  Machine Learning Research},
  year={2022},
  volume={23},
  pages={1--41}
}

@article{Song2026IFR,
  title={Inference for Fr{\'e}chet Regression},
  author={Song, Wookyeong and Dubey, Paromita and M{\"u}ller, Hans-Georg and Petersen, Alexander},
  journal={arXiv preprint arXiv:2605.19519},
  year={2026}
}

@article{Petersen2021WassersteinA,
  title={Wasserstein {$F$}-tests and confidence bands for the {F}r{\'e}chet regression of density response curves},
  author={Alexander Petersen and Xi Liu and Afshin A. Divani},
  journal={The Annals of Statistics},
  year={2021},
  volume={49},
  pages={590--611}
}

@article{liu2026ensemble,
  title={Ensemble Testing for High-Dimensional Multiple Response Models},
  author={Liu, Xingwei and Xu, Wangli and Guo, Xu},
  journal={Science China Mathematics},
  volume={69},
  pages={1657--1688},
  year={2026}
}

@article{zhong2011tests,
  title={Tests for High-Dimensional Regression Coefficients with Factorial Designs},
  author={Zhong, Ping-Shou and Chen, Song Xi},
  journal={Journal of the American Statistical Association},
  volume={106},
  pages={260--274},
  year={2011}
}

@article{cui2018test,
  title={Test for High-Dimensional Regression Coefficients Using Refitted Cross-Validation Variance Estimation},
  author={Cui, Hengjian and Guo, Wenwen and Zhong, Wei},
  journal={The Annals of Statistics},
  volume={46},
  pages={958--988},
  year={2018}
}

@book{li2018sufficient,
  title={Sufficient Dimension Reduction: Methods and Applications with {R}},
  author={Li, Bing},
  publisher={Chapman and Hall/CRC},
  year={2018},
  doi={10.1201/9781315119427}
}

@article{li1991sliced,
  title={Sliced Inverse Regression for Dimension Reduction},
  author={Li, Ker-Chau},
  journal={Journal of the American Statistical Association},
  volume={86},
  pages={316--327},
  year={1991}
}

@article{ding2016conditional,
  title={On the Conditional Distribution of the Multivariate {$t$} Distribution},
  author={Ding, Peng},
  journal={The American Statistician},
  volume={70},
  pages={293--295},
  year={2016}
}

@article{zhu2010cumulative,
  title={Dimension Reduction in Regressions Through Cumulative Slicing Estimation},
  author={Zhu, Li-Ping and Zhu, Li-Xing and Feng, Zheng-Hui},
  journal={Journal of the American Statistical Association},
  volume={105},
  pages={1455--1466},
  year={2010}
}

@article{li2007save,
  title={Asymptotics for Sliced Average Variance Estimation},
  author={Li, Yingxing and Zhu, Li-Xing},
  journal={The Annals of Statistics},
  volume={35},
  pages={41--69},
  year={2007}
}

@book{hall1980martingale,
  title={Martingale Limit Theory and Its Application},
  author={Hall, Peter and Heyde, Christopher C.},
  year={1980},
  publisher={Academic Press},
  address={New York}
}

@article{tan2026distance,
  title={Distance Profile Embedding for Independence and Conditional Independence Testing of Random Objects},
  author={Tan, Wenxi and Li, Bing and Xue, Lingzhou},
  year={2026},
  journal={arXiv preprint arXiv:2607.28981}
}

@article{guo2025modelfree,
  title={Model-Free Statistical Inference on High-Dimensional Data},
  author={Guo, Xu and Li, Runze and Zhang, Zhe and Zou, Changliang},
  journal={Journal of the American Statistical Association},
  volume={120},
  pages={186--197},
  year={2025}
}

@article{dubey2024metric,
  title={Metric Statistics: Exploration and Inference for Random Objects with Distance Profiles},
  author={Dubey, Paromita and Chen, Yaqing and M{\"u}ller, Hans-Georg},
  journal={The Annals of Statistics},
  volume={52},
  pages={757--792},
  year={2024}
  }

@article{Mendelson2020RobustCE,
  title={Robust covariance estimation under ${L_4}$--${L_2}$ norm equivalence},
  author={Shahar Mendelson and Nikita Zhivotovskiy},
  journal={The Annals of Statistics},
  year={2020},
  volume = {48},
  pages={1648--1664}
}

@book{kechris1995classical,
  title     = {Classical Descriptive Set Theory},
  author    = {Kechris, Alexander S.},
  year      = {1995},
  publisher = {Springer-Verlag},
  address   = {New York},
  series    = {Graduate Texts in Mathematics},
  volume    = {156}
}

@article{chen2026marginal,
  title={Marginal Coordinate Test for {Fr{\'e}chet} Regression with Random Objects},
  author={Chen, Jiaye and Qiu, Rui and Wang, Roulin and Yu, Zhou},
  journal={arXiv preprint arXiv:2608.30644},
  year={2026}
}

\newpage
\begin{appendices}
\label{app}
\allowdisplaybreaks[3]

\renewcommand{\theequation}{\thesection.\arabic{equation}}

\setcounter{table}{0}
\renewcommand{\thetable}{\thesection\arabic{table}}
\setcounter{figure}{0}
\renewcommand{\thefigure}{\thesection\arabic{figure}}
\setcounter{algorithm}{0}
\renewcommand{\thealgorithm}{\thesection\arabic{algorithm}}

\section{Overview}
The appendices provide proofs, implementation details and additional numerical results omitted from the main text. They are organized as follows.
\begin{itemize}[itemsep=5pt,parsep=0pt]
    \item In Appendix~\ref{sec:technical-proofs}, we prove the main results, including
    \begin{enumerate}[label=(\roman*),leftmargin=2.5em,topsep=3pt,itemsep=2pt,parsep=0pt]
        \item the reformulation of the testing problem (Appendices~\ref{sec:proof-lemma1}--\ref{sec:proof-lemma2}),
        \item the results for a fixed reference measure (Appendices~\ref{sec:auxiliary-statistics}--\ref{sec:proof-fixed-local}), and
        \item the results for the empirical reference measure (Appendix~\ref{sec:auxiliary-empirical}).
    \end{enumerate}
    \item In Appendix~\ref{sec:technical-lemmas}, we collect the auxiliary lemmas for these proofs.
    \item In Appendix~\ref{sec_discussion_imple}, we verify the formulas in Algorithm~\ref{alg:distance-profile-test}, describe numerical integration for fixed reference measures and discuss computational complexity.
    \item In Appendix~\ref{sec:supplementary-simulations}, we present additional simulations and data analyses covering
    \begin{enumerate}[label=(\roman*),leftmargin=2.5em,topsep=3pt,itemsep=2pt,parsep=0pt]
        \item interaction effects for positive definite matrix responses (Appendix~\ref{sec_simu_spd}),
        \item local power on the two-dimensional sphere (Appendix~\ref{sec:sim6}),
        \item changes in dispersion with a constant conditional \fr mean (Appendix~\ref{sec:sim7}),
        \item bandwidth sensitivity for the Gaussian kernel (Appendix~\ref{sec:supp-gaussian-bandwidth}),
        \item comparisons of kernels and bandwidths (Appendix~\ref{sec:supp-kernel-bandwidth}),
        \item sensitivity to the number of reference points (Appendix~\ref{sec:supp-reference-points}),
        \item female age-at-death distributions (Appendix~\ref{sec:mortality}), and
        \item daily taxi-network Laplacians (Appendix~\ref{sec:taxi}).
    \end{enumerate}
\end{itemize}

\noindent{\textbf{Additional Notation.}}\quad We adopt the following conventions for norms. For $x\in\mbR^d$, $\|x\|_2=(\sum_{j=1}^d x_j^2)^{1/2}$ is the Euclidean norm; $\|h\|_{\mcH_k}$ is the RKHS norm; and $\|f\|_{\mathcal K_n}$ is the canonical tensor-product Hilbert norm, with $\|u\otimes h\|_{\mathcal K_n}=\|u\|_2\|h\|_{\mcH_k}$. For a bounded operator $T$, $\|T\|_{\mathrm{op}}$ is its operator norm. For a matrix $M$, $\|M\|_F^2=\tr(M^TM)$. For a Hilbert--Schmidt operator $T:\mathcal H_1\to\mathcal H_2$ between separable Hilbert spaces and any orthonormal basis $e_j$ of $\mathcal H_1$, define
\[
 \begin{aligned}
 \|T\|_{\mathrm{HS}}^2
 &=\sum_j\|Te_j\|_{\mathcal H_2}^2=\tr(T^*T),\\
 \langle T_1,T_2\rangle_{\mathrm{HS}}
 &=\sum_j\langle T_1e_j,T_2e_j\rangle_{\mathcal H_2}
   =\tr(T_1^*T_2).
 \end{aligned}
\]
These quantities are basis-independent; $T^*$ denotes the adjoint.
For matrices, $\|\bM\|_{\mathrm{HS}}=\|\bM\|_F$.
If $h\in\mcH_k$ and $w\in\mbR^r$, the rank-one map
$hw^T:x\mapsto h(w^Tx)$ satisfies
\[
 \|hw^T\|_{\mathrm{HS}}^2
 =\|h\|_{\mcH_k}^2\|w\|_2^2.
\]
When a tensor inner product is written without a subscript, it is the inner product of $\mathcal K_n$. For RKHS inner products, the subscript identifies the feature space, $\mcH_k$ for population features and $\mcH_{k_n}$ for empirical features. Constants denoted by $C,C_1,C_2,\dots$ may change from line to line but do not depend on $n$ or $p_1$.
\section{Technical Proofs}\label{sec:technical-proofs}
\subsection{Proof of Lemma~\ref{lemma_01}}\label{sec:proof-lemma1}
As in Section~\ref{sec:reformulation}, we take the predictors to have mean zero without loss of generality. Sections~\ref{sec:auxiliary-statistics}--\ref{sec:auxiliary-empirical} first establish the limits for auxiliary statistics without U-centering. Lemma~\ref{lem:location-u-centering} completes the proofs of all six theorems by showing asymptotic equivalence to the proposed statistics.

\begin{proof}
    First, we show that $Y\indep \bX_\mcA| \bX_{\mcA^c}$ if and only if $\tY\indep \bX_\mcA| \bX_{\mcA^c}$. It is sufficient to show that $\sigma(\tY)=\sigma(Y)$. For any $y_1,y_2\in\Omega$, the reverse triangle inequality gives 
    $$|d(u,y_1)-d(u,y_2)|\leq d(y_1,y_2),$$
    and hence
\begin{equation}\label{app_eq_01}
    \|\Phi_Y(y_1)-\Phi_Y(y_2)\|_{\lambda}\leq\lambda(\Omega)^{1/2}d(y_1,y_2).
\end{equation}
Thus $\Phi_Y$ is continuous, and therefore Borel measurable. Suppose that $\Phi_Y(y_1)=\Phi_Y(y_2)$ in $L_2(\Omega,\lambda)$, that is,  
$$d(u,y_1)=d(u,y_2)\quad \lambda\text{-a.e. }u\in\Omega.$$
Since $u\mapsto d(u,y_1)-d(u,y_2)$ is continuous and $\lambda$ has full support, $d(u,y_1)=d(u,y_2)$ holds for every $u\in\Omega$. Taking $u=y_1$ yields $y_1=y_2$. Hence $\Phi_Y$ is injective. Since $\Omega$ is complete and separable and $L_2(\Omega,\lambda)$ is a separable Hilbert space, the Lusin--Souslin theorem \citep[Corollary~15.2]{kechris1995classical} implies that $\Phi_Y(\Omega)$ is Borel and that $\Phi_Y^{-1}:\Phi_Y(\Omega)\to\Omega$ is Borel measurable. Consequently, it holds that $\tY=\Phi_Y(Y)$ and $Y=\Phi_Y^{-1}(\tY)$, which leads to $\sigma(\tY)=\sigma(Y)$.
 
    Next, we prove that
    $$
    \operatorname{span}(\bB_0)\subseteq\mathcal{S}_{\tY|\bX}.
    $$
    Let $\bB$ be a basis matrix of $\mathcal{S}_{\tY|\bX}$. For any $h\in\mcH_k$, since $\tY\indep\bX|\bB^T\bX$, and $\langle k(\tY,\cdot),h\rangle_{\mcH_k}$ is a measurable function of $\tY$, we have
    $$E\{\bX\langle k(\tY,\cdot),h\rangle_{\mcH_k}|\bB^T\bX\} =
    E(\bX|\bB^T\bX)E\{\langle k(\tY,\cdot),h\rangle_{\mcH_k}|\bB^T\bX\}.$$
    Under Assumption~\ref{ass_01}, an elementary calculation shows that $E(\bX|\bB^T \bX)=\bSigma \bB(\bB^T\bSigma \bB)^{-1}\bB^T\bX$.
    It follows that
    $$
    \begin{aligned}
    \mcC_{k}h
    &=\Cov\{\bX,\langle k(\tY,\cdot),h\rangle_{\mcH_k}\} \\
    &=\bSigma\bB(\bB^T\bSigma\bB)^{-1}\Cov\{\bB^T\bX,\langle k(\tY,\cdot),h\rangle_{\mcH_k}\}.
    \end{aligned}
    $$
    Consequently,
    $$
    \bSigma^{-1}\mcC_{k}h=\bB(\bB^T\bSigma\bB)^{-1}\Cov\{\bB^T\bX,\langle k(\tY,\cdot),h\rangle_{\mcH_k}\}\in\operatorname{span}(\bB).
    $$
    Since $h\in\mcH_k$ is arbitrary,
    $$
    \operatorname{ran}(\bSigma^{-1}\mcC_{k})\subseteq\operatorname{span}(\bB)=\mathcal{S}_{\tY|\bX},
    $$
    which implies
    \begin{equation}\label{app_eq_09}
        \operatorname{span}(\bB_0)\subseteq\mathcal{S}_{\tY|\bX}.
    \end{equation}

    Finally, we show the equivalence between the two hypotheses. Let
$$
\mathcal{E}_{\mcA^c}=\operatorname{span}\{e_j:j\in\mcA^c\},
$$
where $e_j$ is the $j$th canonical basis vector. 
Suppose first that $H_{0,\mcA}$ holds. For every $A\in\mcB(\Omega)$, it holds that
$$
P(Y\in A|\bX)=P(Y\in A| \bX_{\mcA^c})\quad\text{a.e.}
$$
Hence $\mathcal{E}_{\mcA^c}$ is a dimension reduction subspace. By the minimality of the central subspace,
$$
\mathcal{S}_{\tY|\bX}\subseteq\mathcal{E}_{\mcA^c}.
$$
Then \eqref{app_eq_09} implies
$$
\operatorname{span}(\bB_0)\subseteq\mathcal{S}_{\tY|\bX}\subseteq\mathcal{E}_{\mcA^c},
$$
which is equivalent to $(\bB_0)_\mcA=\mathbf0$.

Conversely, suppose that $(\bB_0)_\mcA=\mathbf0$. By the assumption that $\operatorname{span}(\bB_0)=\mathcal{S}_{\tY|\bX}$, 
$$
\mathcal{S}_{\tY|\bX}=
\operatorname{span}(\bB_0)
\subseteq\mathcal{E}_{\mcA^c}.
$$
Then $\bB_0^T \bX$ is measurable with respect to $\sigma(\bX_{\mcA^c})$. Since $Y\indep \bX| \bB_0^T\bX$, for every $A\in\mcB(\Omega)$ there exists a measurable function
$m$ such that
$$
P(Y\in A| \bX)=m(\bB_0^T \bX),
$$
where the right-hand side is $\sigma(\bX_{\mcA^c})$-measurable. Therefore, by the tower property,
$$
P(Y\in A|\bX_{\mcA^c})=E[P(Y\in A|\bX)|\bX_{\mcA^c}]=m(\bB_0^T \bX).
$$
Consequently, 
$$
P(Y\in A|\bX)=P(Y\in A| \bX_{\mcA^c})\quad\text{a.e.},
$$
which yields that
$Y\indep \bX_\mcA| \bX_{\mcA^c}$.
\end{proof}

\subsection{Proof of Lemma~\ref{lemma_02}}\label{sec:proof-lemma2}
\begin{proof}
Write $\phi=k(\tY,\cdot)\in\mcH_k$. Assume that $\phi$ is strongly measurable and $E\|\phi\|_{\mcH_k}^2<\infty$. Define
$$ \mu_\phi=E\phi,\quad L=E\{(\phi-\mu_\phi)\bX_{\mcA^c}^T\}\bSigma_{\mcA^c,\mcA^c}^{-1},\quad
 \psi=\phi-\mu_\phi-L\bX_{\mcA^c}.$$
By the continuity of $k$ and the separability of $\mcH_k$, $\phi$ is strongly measurable. The reproducing property gives $E\|\phi\|_{\mcH_k}^2=E\{k(\tY,\tY)\}<\infty$. Since $\psi$ is the residual from the best linear prediction of $\phi$ given $\bX_{\mcA^c}$, we have $E\|\psi\|_{\mcH_k}^2\leq E\|\phi\|_{\mcH_k}^2$. Consequently, by the Cauchy--Schwarz inequality,
\[
E\|\bX_{\mcA}\otimes\psi\|_{\mbR^{p_1}\otimes\mcH_k}
\leq
\{E\|\bX_{\mcA}\|_2^2\}^{1/2}
\{E\|\psi\|_{\mcH_k}^2\}^{1/2}<\infty.
\]
Hence $E(\bX_{\mcA}\otimes\psi)$ exists as a Bochner integral.
Denote $\mcT_{\mcA}:=E(\bX_{\mcA}\otimes \psi)\in\mbR^{p_1}\otimes\mcH_k$. Note that $\|\mcT_{\mcA}\|_{\mbR^{p_1}\otimes\mcH_k}=0$ if and only if $\mcT_{\mcA}=\mathbf0$, where $\mathbf0$ denotes the zero operator here. For every $h\in\mcH_k$,
\begin{equation}\label{app_eq_02}
\mcT_{\mcA}h=E(\bX_{\mcA}\langle \phi-\mu_\phi-L\bX_{\mcA^c},h\rangle_{\mcH_k})=\Cov\{\bX,h(\tY)\}_{\mcA}-\bSigma_{\mcA,\mcA^c}\bSigma_{\mcA^c,\mcA^c}^{-1}\Cov\{\bX,h(\tY)\}_{\mcA^c}.
\end{equation}
Let $\bv_h:= \bSigma^{-1}\Cov\{\bX,h(\tY)\}$. Then $\Cov\{\bX,h(\tY)\}= \bSigma\bv_h$. It follows that 
$$
\Cov\{\bX,h(\tY)\}_{\mcA}=\bSigma_{\mcA,\mcA}(\bv_h)_{\mcA}+\bSigma_{\mcA,\mcA^c}(\bv_h)_{\mcA^c},
$$
and 
$$
\Cov\{\bX,h(\tY)\}_{\mcA^c}=\bSigma_{\mcA^c,\mcA}(\bv_h)_{\mcA}+\bSigma_{\mcA^c,\mcA^c}(\bv_h)_{\mcA^c}.
$$
Combining them with \eqref{app_eq_02} yields that
$$
\mcT_{\mcA}h=\{\bSigma_{\mcA,\mcA}-\bSigma_{\mcA,\mcA^c}\bSigma_{\mcA^c,\mcA^c}^{-1}\bSigma_{\mcA^c,\mcA}\}(\bv_h)_{\mcA}.
$$
Since $\{\bSigma_{\mcA,\mcA}-\bSigma_{\mcA,\mcA^c}\bSigma_{\mcA^c,\mcA^c}^{-1}\bSigma_{\mcA^c,\mcA}\}$ is non-singular, it follows that $[\bSigma^{-1}\Cov\{\bX,h(\tY)\}]_{\mcA}=\mathbf0$ if and only if $\mcT_{\mcA}h=\mathbf0$. 

Recall that the columns of $\bB_0$ form a basis of $\operatorname{ran}(\bSigma^{-1}\mcC_k)$. Consequently, $[\bSigma^{-1}\Cov\{\bX,h(\tY)\}]_{\mcA}=\mathbf0$ for every $h\in\mcH_k$ if and only if every element of $\operatorname{ran}(\bSigma^{-1}\mcC_k)$ has zero coordinates indexed by $\mcA$, which is equivalent to $(\bB_0)_{\mcA}=\mathbf0.$
Combining the above equivalences completes the proof.
\end{proof}

\subsection{Proof of Theorem~\ref{th_01}}\label{sec:auxiliary-statistics}
In this appendix, the subscript $0$ denotes an auxiliary statistic without U-centering. For the fixed reference measure, these statistics are
\[
 \begin{aligned}
 T_{n,0}^{f}&=\frac1{n(n-1)}\sum_{i\ne j}(\bU_i^T\bU_j)\langle\hat\psi_i,\hat\psi_j\rangle_{\mcH_k},\\
 \hat\nu_{n,0}^f{}^2&=\frac1{n(n-1)}\sum_{i\ne j}(\bU_i^T\bU_j)^2\langle\hat\psi_i,\hat\psi_j\rangle_{\mcH_k}^2.
 \end{aligned}
\]
Their empirical-reference versions $T_{n,0}^e$ and $\hat\nu_{n,0}^e$ replace the fitted features and RKHS by their empirical-reference counterparts. We first prove the asserted limit for $T_{n,0}^{f}$.

\begin{proof}
Define the auxiliary scales by
\begin{equation*}
 u_n^2=\tr(\bSigma_U^2),\quad
 \ell_n=\|\bSigma_U\|_{\mathrm{op}},\quad
 \bSigma_{UW}=E(\bU\bW^T),\quad
 \rho_n=\|\bSigma_{UW}\|_F.
\end{equation*}
By the proof of Lemma~\ref{lemma_01}, $Y\indep \bX_\mcA| \bX_{\mcA^c}$ indicates that $(\bB_0)_\mcA=\mathbf{0}$. By Lemma~\ref{lemma_02}, it also yields that $E(S_i)=\mathbf0$. 

A direct calculation shows that 
$$
\psi_i-\hat\psi_i = \bigg\{\bigg(\sum_{\ell=1}^n\phi_\ell\bW_\ell^T\bigg) \bigg(\sum_{\ell=1}^n\bW_\ell\bW_\ell^T\bigg)^{-1}-E(\phi\bW^T)E(\bW\bW^T)^{-1}\bigg\} \bW_i=:\Delta \bW_i.
$$
We next bound $\Delta$, establish the central limit theorem for the oracle test statistic, and control the effect of estimating the projection matrix from the same observations.

\paragraph{Step 1. Bounding the estimation errors.} 
Let $c=1/C$, where $C$ is the constant in Assumption~\ref{ass_04}. The reproducing property, the uniform kernel moment bound in Section~\ref{sec:reformulation}, and Assumption~\ref{ass_04} imply $\|\phi\|_{\mcH_k}^2=k(\tY,\tY)$, $E\|\phi\|_{\mcH_k}^4<\infty$, and $E\|\bW\|_2^4<\infty$, and the Cauchy--Schwarz inequality along with $\|\bSigma_W^{-1}\|_{\mathrm{op}}\le c^{-1}$ gives that 
$$
 \|E(\phi\bW^T)E(\bW\bW^T)^{-1}\|_{\mathrm{HS}}\le\|E(\phi\bW^T)\|_{\mathrm{HS}}
      \|\bSigma_W^{-1}\|_{\mathrm{op}}\le c^{-1}E\{\|\phi\|_{\mcH_k}\|\bW\|_2\}<\infty.
      $$
The inequality  $\|E(\phi\bW^T)E(\bW\bW^T)^{-1}\bW\|_{\mcH_k}\le\|E(\phi\bW^T)E(\bW\bW^T)^{-1}\|_{\mathrm{HS}}\|\bW\|_2$ with the fact that $(x+y)^4\le8(x^4+y^4)$ for $x,y\ge0$ yields that 
$$
    E\|\psi\|_{\mcH_k}^4\le8E\|\phi\|_{\mcH_k}^4+8\|E(\phi\bW^T)E(\bW\bW^T)^{-1}\|_{\mathrm{HS}}^4 E\|\bW\|_2^4<\infty,
$$
and 
$$
    E\|\psi\bW^T\|_{\mathrm{HS}}^2=E\{\|\psi\|_{\mcH_k}^2\|\bW\|_2^2\}\le \{E\|\psi\|_{\mcH_k}^4\}^{1/2}\{E\|\bW\|_2^4\}^{1/2}<\infty.
$$
Moreover, the normal equation follows directly as
\[
 E(\psi\bW^T)=E(\phi\bW^T)-E(\phi\bW^T)E(\bW\bW^T)^{-1}\bSigma_W=0.
\]
A direct calculation leads to 
\begin{equation}\label{app_eq_03}
    E\bigg\|\frac1n\sum_{i=1}^n\psi_i\bW_i^T\bigg\|_{\mathrm{HS}}^2=\frac1nE\|\psi\bW^T\|_{\mathrm{HS}}^2\le\frac {C_1}{n}.
\end{equation}

Denote $\widehat{\bSigma}_W=n^{-1}\sum_{i=1}^n\bW_i\bW_i^T$.
We have 
$$
E\|\widehat{\bSigma}_W-\bSigma_W\|_F^2=\frac1n E\|\bW\bW^T-\bSigma_W\|_F^2\le \frac1n E\|\bW\|_2^4\le\frac {C_2}{n},
$$
and then
$$
\|\widehat{\bSigma}_W-\bSigma_W\|_{\mathrm{op}}\le\|\widehat{\bSigma}_W-\bSigma_W\|_F=O_p(n^{-1/2}).
$$
Weyl's inequality gives $\lambda_{\min}(\widehat{\bSigma}_W)\geq\lambda_{\min}({\bSigma}_W)-\|\widehat{\bSigma}_W-\bSigma_W\|_{\mathrm{op}}$. It follows that 
\begin{equation}\label{app_eq_05}
    P\{\lambda_{\min}(\widehat{\bSigma}_W)\ge c/2\}\to1.
\end{equation}
Note that 
$$\Delta=\bigg\{\frac1n\sum_{i=1}^n\phi_i\bW_i^T
        -E(\phi\bW^T)E(\bW\bW^T)^{-1}\widehat{\bSigma}_W\bigg\}
          \widehat{\bSigma}_W^{-1}=\bigg(\frac1n\sum_{i=1}^n\psi_i\bW_i^T\bigg)
          \widehat{\bSigma}_W^{-1}.$$
Combining \eqref{app_eq_03}--\eqref{app_eq_05} and the inequality
$$
\bigg\|\bigg(\frac1n\sum_{i=1}^n\psi_i\bW_i^T\bigg)\widehat{\bSigma}_W^{-1}\bigg\|_{\mathrm{HS}}\leq 
\bigg\|\bigg(\frac1n\sum_{i=1}^n\psi_i\bW_i^T\bigg)\bigg\|_{\mathrm{HS}}\bigg\|\widehat{\bSigma}_W^{-1}\bigg\|_{\mathrm{op}}
$$
implies that 
\begin{equation}\label{app_eq_04}
\|\Delta\|_{\mathrm{HS}}=O_p(n^{-1/2}). 
\end{equation}

\paragraph{Step 2. Score moments and spectral control.}
Set $S_i=\bU_i\otimes\psi_i$ and $s_{ij}=\langle S_i,S_j\rangle_{\mathcal K_n}$ for $i\ne j$.
The two bounds required for the martingale argument,
\begin{equation}\label{eq:response-step2-goals}
 E(s_{12}^4)=o(n\nu_n^4),\quad \tr(\mathcal V_n^4)=o(\nu_n^4),
\end{equation}
are assumed directly in Assumption~\ref{ass_06}. We first justify the moment and covariance operations and then retain the auxiliary fourth-moment bounds needed in Step~4.

Denote $\bU=(U_1,\cdots,U_{p_1})^T$. By Assumption~\ref{ass_05}, for each standard basis vector $e_j$, $E(U_j^4)\lesssim(\bSigma_U)_{jj}^2$. The
Cauchy--Schwarz inequality gives that 
\[
 \begin{aligned}
 E\|\bU\|_2^4&=\sum_{j,l=1}^{p_1}E(U_j^2U_l^2)\le\sum_{j,l=1}^{p_1}\{E(U_j^4)E(U_l^4)\}^{1/2}\\
 &\lesssim\sum_{j,l=1}^{p_1}(\bSigma_U)_{jj}(\bSigma_U)_{ll}=\{\tr(\bSigma_U)\}^2.
 \end{aligned}
\]
It follows that, for every finite $n$,
\begin{equation*}
 E\|S\|_{\mathcal K_n}^2=E\{\|\bU\|_2^2\|\psi\|_{\mcH_k}^2\}\le\{E\|\bU\|_2^4\}^{1/2}\{E\|\psi\|_{\mcH_k}^4\}^{1/2}\lesssim\tr(\bSigma_U)<\infty.
\end{equation*}
Thus the Bochner expectation exists in $\mathcal K_n$ and the null identity $ES=0$ is meaningful for each fixed $n,p$. Moreover, $\mathcal V_n=E(S\otimes S)$ is positive, self-adjoint and trace class, with $\tr(\mathcal V_n)=E\|S\|^2<\infty$, and $\|\mathcal V_n\|_{\mathrm{HS}}^2=\tr(\mathcal V_n^2)=\nu_n^2$. 

Next, conditioning on $\bU_1$ and applying Assumption~\ref{ass_05} to the independent $\bU_2$, we have 
\[
 E\{(\bU_1^T\bU_2)^4|\bU_1\}\le C_3(\bU_1^T\bSigma_U\bU_1)^2.
\]
Let $\bSigma_U=\sum_{m=1}^{p_1}\lambda_mq_mq_m^T$ be its spectral decomposition, where $\lambda_m\ge0$ and the $q_m$ are orthonormal. For all $m,l$, the Cauchy--Schwarz inequality and the directional fourth-moment bound imply
\[
 E\{(q_m^T\bU)^2(q_l^T\bU)^2\}\le\{E(q_m^T\bU)^4E(q_l^T\bU)^4\}^{1/2}\lesssim\lambda_m\lambda_l.
\]
Since $\lambda_m\ge0$, it follows that
\[
 \begin{aligned}
 E(\bU^T\bSigma_U\bU)^2=\sum_{m,l}\lambda_m\lambda_lE\{(q_m^T\bU)^2(q_l^T\bU)^2\}\lesssim \sum_{m,l}\lambda_m^2\lambda_l^2=\{\tr(\bSigma_U^2)\}^2=u_n^4.
 \end{aligned}
\]
Taking the expectation of the conditional fourth-moment bound,
\begin{equation}\label{eq:response-inner-fourth}
 E(\bU_1^T\bU_2)^4\lesssim u_n^4.
\end{equation}

\paragraph{Step 3. Limiting distribution of the oracle statistic.}
For the oracle statistic defined below,
\[
 T_n^0=\frac{1}{n(n-1)}\sum_{i\ne j}\bU_i^T\bU_j\langle\psi_i,\psi_j\rangle_{\mcH_k},
\]
we have 
\[
 \frac{\sqrt{n(n-1)}T_n^0}{\sqrt{2}\nu_n}=\sum_{j=2}^n\eta_{nj},
\]
where 
\begin{equation}\label{eq:response-martingale}
 \eta_{nj}=\sqrt{\frac{2}{n(n-1)\nu_n^2}}\sum_{i<j}s_{ij},\quad j=2,\ldots,n.
\end{equation}
Let $\mathscr F_j=\sigma\{(Y_i,\bX_i),i=1,\dots,j\}$. Under the null, $S_j$ is independent of $\mathscr F_{j-1}$ and $ES_j=0$. Therefore
\[
 E(\eta_{nj}|\mathscr F_{j-1})=\sqrt{\frac{2}{n(n-1)\nu_n^2}}\sum_{i<j}\langle S_i,ES_j\rangle=0.
\]
The $\eta_{nj}$ form a real-valued triangular array of square-integrable martingale differences. The conditional variance is
\[
 E(\eta_{nj}^2|\mathscr F_{j-1})
 =\frac{2}{n(n-1)\nu_n^2}\sum_{i,l<j}\langle S_i,\mathcal V_n S_l\rangle.
\]
Consider the quadratic variation
\begin{equation}\label{app_eq_06}
 \sum_{j=2}^nE(\eta_{nj}^2|\mathscr F_{j-1})
 =\frac{2}{n(n-1)\nu_n^2}\sum_{j=2}^n\sum_{i<j}
  \langle S_i,\mathcal V_nS_i\rangle+\frac{2}{n(n-1)\nu_n^2}\sum_{j=2}^n\sum_{1\leq i\neq l<j}
  \langle S_i,\mathcal V_nS_l\rangle=:Q_1+Q_2.
\end{equation}
A direct calculation shows that $E(Q_1)=1$, and the covariance identity and conditional Jensen's inequality yield that 
\begin{equation}\label{app_eq_07}
    \Var(Q_1)\lesssim n^{-1}\nu_n^{-4}E\{\langle S_1,\mathcal V_nS_1\rangle^2\}\leq n^{-1}\nu_n^{-4}E(s_{12}^4). 
\end{equation}
Similarly, we have $E(Q_2)=0$, and 
$$
    \Var(Q_2)= \frac{16}{n^2(n-1)^2\nu_n^4}\sum_{1\le i<l\le n-1}(n-l)^2E\langle S_i,\mathcal V_nS_l\rangle^2. 
$$
It is noted that 
$$
E\langle S_i,\mathcal V_nS_l\rangle^2=E\{\langle S_1,\mathcal V_nS_2\rangle^2\}=E\langle S_1,\mathcal V_n^3S_1\rangle=\tr(\mathcal V_n^4), 
$$
which implies that 
\begin{equation}\label{app_eq_08}
\Var(Q_2)\lesssim \frac{\tr(\mathcal V_n^4)}{\nu_n^4}. 
\end{equation}
Combining the Cauchy--Schwarz inequality with \eqref{app_eq_06}--\eqref{app_eq_08} yields that 
$$
E\bigg(\sum_{j=2}^nE(\eta_{nj}^2|\mathscr F_{j-1})-1\bigg)^2\lesssim \frac{E(s_{12}^4)}{n\nu_n^4}
+\frac{\tr(\mathcal V_n^4)}{\nu_n^4},
$$
which tends to $0$. Therefore the quantity $\sum_{j=2}^nE(\eta_{nj}^2|\mathscr F_{j-1})$ converges to $1$ in probability. 

We next verify the conditional Lindeberg condition. A calculation yields that 
\[
 \begin{aligned}
 E\bigg[\bigg(\sum_{i<j}s_{ij}\bigg)^4\Bigm|S_j\bigg]=(j-1)E(s_{1j}^4| S_j)+3(j-1)(j-2)E(s_{1j}^2|S_j)^2.
 \end{aligned}
\]
Integrating and summing in $j$,
\[
 \sum_{j=2}^nE\eta_{nj}^4\lesssim \frac{1}{n^4\nu_n^4}[n^2E(s_{12}^4)+n^3E\{E(s_{12}^2|S_j)^2\}]\lesssim \frac{E(s_{12}^4)}{n\nu_n^4}\to0.
\]
For every $\varepsilon>0$, it holds that 
\[
 E\bigg[\sum_{j=2}^nE\bigg\{
 \eta_{nj}^2\mathbbm1(|\eta_{nj}|>\varepsilon)
 |\mathscr F_{j-1}\bigg\}\bigg]\le\varepsilon^{-2}\sum_{j=2}^nE\eta_{nj}^4\to0.
\]
Since the conditional Lindeberg sum is nonnegative, Markov's inequality shows that it converges to zero in probability. With the conditional variance convergence established above, the two conditions of the martingale central limit theorem are verified \citep{hall1980martingale}. Thus
\begin{equation}\label{eq:response-oracle-null-clt}
 \frac{\sqrt{n(n-1)}T_n^0}{\sqrt{2}\nu_n}=\sum_{j=2}^n\eta_{nj}
 =\frac{\sum_{i\ne j}s_{ij}}
        {\sqrt{2n(n-1)}\nu_n}
 \overset{d}{\to}N(0,1).
\end{equation}

\paragraph{Step 4. The discrepancy between $T_{n,0}^{f}$ and $T_n^0$.}
By \eqref{app_eq_04} in Step~1, $\hat\psi_i=\psi_i-\Delta\bW_i$ with  $\|\Delta\|_{\mathrm{HS}}=O_p(n^{-1/2})$. Define the Hilbert--Schmidt map and symmetric $(p_2+1)\times (p_2+1)$ matrix
\[
 \begin{aligned}
 G_n&=\frac{1}{n(n-1)}\sum_{i\ne j}
  (\bU_i^T\bU_j)\psi_i\bW_j^T,\\
 H_n&=\frac{1}{n(n-1)}\sum_{i\ne j}
  (\bU_i^T\bU_j)\bW_i\bW_j^T.
 \end{aligned}
\]
Expanding the two estimated residuals in $T_{n,0}^{f}$ gives that
\begin{equation}\label{eq:response-plugin-exact}
 T_{n,0}^{f}-T_n^0=-2\langle\Delta,G_n\rangle_{\mathrm{HS}}+\tr(\Delta^*\Delta H_n).
\end{equation}
Since $\Delta^*\Delta$ is a $(p_2+1)\times (p_2+1)$ matrix and $\|\Delta^*\Delta\|_F\le\|\Delta\|_{\mathrm{HS}}^2$, the inequality $|\tr(AB)|\le\|A\|_F\|B\|_F$ and the Cauchy--Schwarz inequality for Hilbert--Schmidt operators imply, 
\begin{equation}\label{eq:response-plugin-deterministic}
 |T_{n,0}^{f}-T_n^0|
 \le 2\|\Delta\|_{\mathrm{HS}}\|G_n\|_{\mathrm{HS}}+\|\Delta\|_{\mathrm{HS}}^2\|H_n\|_F.
\end{equation}

We next bound $G_n$ by the Hoeffding decomposition in the Hilbert space. Its symmetric kernel is
\[
 g_{i,j}=\frac12(\bU_i^T\bU_j)(\psi_i\bW_j^T+\psi_j\bW_i^T).
\]
Independence across observations and the null moment $ES_j=0$ yield $Eg_{1,2}=0$ and 
\[
 E\{g_{i,j}|\bU_i,\bW_i,\psi_i\}=\frac12\big\{\psi_i\bU_i^T\bSigma_{UW}+E(\psi_j\bU_j^T)\bU_i\bW_i^T\big\}=\frac12\psi_i\bU_i^T\bSigma_{UW}.
\]
By the Cauchy--Schwarz inequality, Step~1, and Lemma~\ref{a_le_01} with $T=\bSigma_{UW}^T$,
\[
 \begin{aligned}
 E\|E\{g_{i,j}| \bU_i,\bW_i,\psi_i\}\|_{\mathrm{HS}}^2
 &\lesssim E\{\|\psi_i\|_{\mcH_k}^2
                  \|\bSigma_{UW}^T\bU_i\|_2^2\}\\
 &\lesssim \{E\|\bSigma_{UW}^T\bU\|_2^4\}^{1/2}\\
 &\lesssim \tr(\bSigma_{UW}^T\bSigma_U\bSigma_{UW})\le \ell_n\rho_n^2.
 \end{aligned}
\]
For the full kernel, the inequality $\|a+b\|^2\le2\|a\|^2+2\|b\|^2$, \eqref{eq:response-inner-fourth}, and the Cauchy--Schwarz inequality yield
\[
 \begin{aligned}
 E\|g_{1,2}\|_{\mathrm{HS}}^2
 &\lesssim  E\{(\bU_1^T\bU_2)^2\|\psi_1\|_{\mcH_k}^2\|\bW_2\|_2^2\}\\
 &\lesssim \{E(\bU_1^T\bU_2)^4\}^{1/2}\{E(\|\psi_1\|_{\mcH_k}^4\|\bW_2\|_2^4)\}^{1/2}
 \lesssim u_n^2. 
 \end{aligned}
\]
Applying Hoeffding decomposition to $g$ with some calculations gives
\[
 E\|G_n\|_{\mathrm{HS}}^2\lesssim\bigg\{\frac{\ell_n\rho_n^2}{n}+\frac{u_n^2}{n(n-1)}\bigg\}.
\]
Markov's inequality then implies
\begin{equation}\label{eq:response-G-rate}
 \|G_n\|_{\mathrm{HS}}=O_p\bigg(\frac{\sqrt{\ell_n}\rho_n}{\sqrt n}+\frac{u_n}{n}\bigg).
\end{equation}

For $H_n$, the symmetric matrix-valued kernel is
\[
 h_{ij}=\frac12(\bU_i^T\bU_j)
   (\bW_i\bW_j^T+\bW_j\bW_i^T).
\]
A calculation gives that 
\[
 E(h_{12})=\bSigma_{UW}^T\bSigma_{UW},\quad\|E(h_{12})\|_F\le\rho_n^2,
\]
and
\[
 E\{h_{ij}|\bU_i,\bW_i\}
 =\frac12\{\bW_i\bU_i^T\bSigma_{UW}
                 +\bSigma_{UW}^T\bU_i\bW_i^T\}.
\]
By the Cauchy--Schwarz inequality and Lemma~\ref{a_le_01}, we have 
\[
 \begin{aligned}
 E\|E\{h_{ij}| \bU_i,\bW_i\}\|_F^2&\lesssim E\{\|\bW_i\|_2^2\|\bSigma_{UW}^T\bU_i\|_2^2\}\\
 &\leq \{E\|\bW\|_2^4\}^{1/2}\{E\|\bSigma_{UW}^T\bU\|_2^4\}^{1/2}\\
 &\lesssim \ell_n\rho_n^2.
 \end{aligned}
\]
Furthermore, \eqref{eq:response-inner-fourth}, and the Cauchy--Schwarz inequality yield that 
\[
 \begin{aligned}
 E(\|h_{12}\|_F^2)
 &\lesssim  E\{(\bU_1^T\bU_2)^2
                \|\bW_1\|_2^2\|\bW_2\|_2^2\}\\
 &\leq \{E(\bU_1^T\bU_2)^4\}^{1/2}
   \{E(\|\bW_1\|_2^4\|\bW_2\|_2^4)\}^{1/2}\\
 &\lesssim u_n^2.
 \end{aligned}
\]
Applying Hoeffding decomposition to $h$ with some calculations gives
\begin{equation}\label{eq:response-H-rate}
 \|H_n\|_F=O_p\bigg(\rho_n^2
      +\frac{\sqrt{\ell_n}\rho_n}{\sqrt n}
      +\frac{u_n}{n}\bigg).
\end{equation}

Since the Schur complement $\bSigma_U-\bSigma_{UW}\bSigma_W^{-1}\bSigma_{UW}^T$ is positive definite and the rank of $\bSigma_{UW}\bSigma_W^{-1}\bSigma_{UW}^T$ is at most $p_2+1$, it holds that 
\begin{equation}\label{app_eq_10}
    \rho_n^2=\tr(\bSigma_{UW}^T\bSigma_{UW})\leq\lambda_{\max}(\bSigma_W)\tr(\bSigma_{UW}\bSigma_W^{-1}\bSigma_{UW}^T)\lesssim\ell_n
\end{equation}
Combining the bound in \eqref{app_eq_04} and \eqref{eq:response-plugin-deterministic}--\eqref{eq:response-H-rate} yields
\[
 \begin{aligned}
 n|T_{n,0}^{f}-T_n^0|=O_p\bigg\{\sqrt{\ell_n}\rho_n+\frac{u_n}{\sqrt n}+\rho_n^2+\frac{\sqrt{\ell_n}\rho_n}{\sqrt n}+\frac{u_n}{n}\bigg\}=O_p\bigg(\sqrt{\ell_n}\rho_n+\frac{u_n}{\sqrt n}\bigg).
 \end{aligned}
\]
By the last rate in Assumption~\ref{ass_06}, 
\begin{equation}\label{eq:response-plugin-rate}
 \frac{n|T_{n,0}^{f}-T_n^0|}{{\nu_n}}=O_p\bigg(\frac{\sqrt{\ell_n}\rho_n}{{\nu_n}}+\frac{u_n}{\sqrt n\nu_n}\bigg)=o_p(1).
\end{equation}
In particular, $T_{n,0}^{f}-T_n^0=o_p({\nu_n}/n)$. Combining \eqref{eq:response-oracle-null-clt} with \eqref{eq:response-plugin-rate} and applying Slutsky's theorem proves the auxiliary null limit, and Lemma~\ref{lem:location-u-centering} completes the proof for $T_n^{f}$.
\end{proof}

\subsection{Proof of Theorem~\ref{th_02}}
\begin{proof}
    We consider the oracle quantity
$$
 \tilde\nu_n^2=\frac{1}{n(n-1)}\sum_{i\ne j}s_{ij}^2,\quad s_{ij}=(\bU_i^T\bU_j)\langle\psi_i,\psi_j\rangle_{\mcH_k}.
$$
We first establish consistency of $\tilde\nu_n^2$, then control the effect of replacing $\psi_i$ by $\widehat\psi_i$.

Since $E(s_{12}^2)=\nu_n^2$ and $s_{ij}^2\ge0$, a calculation with the Cauchy--Schwarz inequality shows that 
$$
 \Var(\tilde\nu_n^2)=\frac{2}{n(n-1)}\Var(s_{12}^2)
 +\frac{4(n-2)}{n(n-1)}\Cov(s_{12}^2,s_{13}^2)\lesssim\frac1n E(s_{12}^4)=o(\nu_n^4).
$$
Chebyshev's inequality yields
\begin{equation}\label{eq:variance-oracle-ratio}
 \frac{\tilde\nu_n^2}{\nu_n^2}\overset{p}{\to}1.
\end{equation}
Denote $\hat s_{ij}=(\bU_i^T\bU_j)\langle\hat\psi_i,\hat\psi_j\rangle_{\mcH_k}$. Since
$\hat\psi_i=\psi_i-\Delta\bW_i$, it holds that 
$$
\hat s_{ij}-s_{ij}=(\bU_i^T\bU_j)\big\{-\langle\psi_i,\Delta\bW_j\rangle_{\mcH_k}-\langle\Delta\bW_i,\psi_j\rangle_{\mcH_k}
 +\langle\Delta\bW_i,\Delta\bW_j\rangle_{\mcH_k}
 \big\}.
$$
The elementary inequality $(a+b+c)^2\le3(a^2+b^2+c^2)$ with the Cauchy--Schwarz inequality implies
\begin{align*}
 \frac{1}{n(n-1)}\sum_{i\ne j}(\hat s_{ij}-s_{ij})^2
 &\le\|\Delta\|_{\mathrm{HS}}^2\frac{6}{n(n-1)}\sum_{i\ne j}(\bU_i^T\bU_j)^2
 \|\psi_i\|_{\mcH_k}^2\|\bW_j\|_2^2\\
 &\ \quad  +\|\Delta\|_{\mathrm{HS}}^4\frac{3}{n(n-1)}\sum_{i\ne j}(\bU_i^T\bU_j)^2
 \|\bW_i\|_2^2\|\bW_j\|_2^2.
\end{align*}
By the Cauchy--Schwarz inequality, the finite fourth moments of $\psi$ and $\bW$, and
\eqref{eq:response-inner-fourth}, we have 
\begin{align*}
 E \bigg\{\frac{1}{n(n-1)}\sum_{i\ne j}(\bU_i^T\bU_j)^2\|\psi_i\|_{\mcH_k}^2\|\bW_j\|_2^2\bigg\}
 &\le \{E(\bU_1^T\bU_2)^4\}^{1/2} \{E\|\psi\|_{\mcH_k}^4 E\|\bW\|_2^4\}^{1/2}=O\{\tr(\bSigma_U^2)\},\\
 E \bigg\{\frac{1}{n(n-1)}\sum_{i\ne j}(\bU_i^T\bU_j)^2
 \|\bW_i\|_2^2\|\bW_j\|_2^2\bigg\}&\le \{E(\bU_1^T\bU_2)^4\}^{1/2}E\|\bW\|_2^4=O\{\tr(\bSigma_U^2)\}.
\end{align*}
By Markov's inequality, the bound $\|\Delta\|_{\mathrm{HS}}=O_p(n^{-1/2})$ in \eqref{app_eq_04} and Assumption~\ref{ass_06}, we have 
$$
\frac{1}{n(n-1)}\sum_{i\ne j}(\hat s_{ij}-s_{ij})^2=O_p\bigg(\frac{\tr(\bSigma_U^2)}{n}\bigg)
 =o_p(\nu_n^2).
$$
Finally, the reverse triangle inequality for the Euclidean norm of the off-diagonal arrays $\{\widehat s_{ij}\}_{i\ne j}$ and $\{s_{ij}\}_{i\ne j}$ gives
\begin{equation}\label{eq:variance-final-bound}
 \bigg|\sqrt{\hat\nu_{n,0}^f{}^2}-\sqrt{\tilde\nu_n^2}\bigg|\le\bigg(\frac{1}{n(n-1)}\sum_{i\ne j}(\hat s_{ij}-s_{ij})^2\bigg)^{1/2}=o_p(\nu_n).
\end{equation}
Together with \eqref{eq:variance-oracle-ratio}, this proves $\hat\nu_{n,0}^f/\nu_n\overset{p}{\to}1$, and hence $\hat\nu_{n,0}^f{}^2/\nu_n^2\overset{p}{\to}1$ by Slutsky's theorem. Under Assumption~\ref{ass_06}, Lemma~\ref{lem:location-u-centering} transfers this consistency to $\hat\nu_n^f$.
\end{proof}

\subsection{Proof of Theorem~\ref{th_03}}\label{sec:proof-fixed-local}
\begin{proof}
The proof includes two steps, where the first step is establishing the limiting distribution of the oracle statistic, and the second one is controlling the discrepancy between $T_{n,0}^f$ and $T_n^0$. Before proceeding, we show that the scores and covariance operators are well defined under the local alternatives.

As shown in the proof of Theorem~\ref{th_01}, Assumption~\ref{ass_05} combined with the Cauchy--Schwarz inequality gives that, for each finite $n$,
\[
 E\|\bU\|_2^4\lesssim \{\tr(\bSigma_U)\}^2<\infty.
\]
It follows that, for each finite $n$,
\begin{equation*}
    E\|S\|_{\mathcal K_n}^2\le \{E\|\bU_i\|_2^4\}^{1/2}\{E\|\psi\|_{\mcH_k}^4\}^{1/2}<\infty.
\end{equation*}
Consequently, $E(S)$ is a well-defined Bochner integral, and the operator $E(S)\otimes E(S)$ is Hilbert--Schmidt. Moreover, $\mathcal V_n=E(S\otimes S)$ is positive, self-adjoint and trace class. In particular, by the Cauchy--Schwarz inequality,
\begin{equation*}
 0\le\nu_n^2=\tr(\mathcal V_n^2)=E\langle S_1,S_2\rangle_{\mathcal K_n}^2<\infty.
\end{equation*}

\paragraph{Step 1. Limiting distribution of the oracle statistic.} 
Recall $m_n=E(S_i)$ and 
\[
S_i^c=S_i-m_n,\quad
 \mathcal V_n^{c}=E(S_i^c\otimes S_i^c)=\mathcal V_n-m_n\otimes m_n.
\]
The operator $\mathcal V_n^{c}$ is the genuine covariance
under the alternative. It is positive and trace class satisfying $0\preceq\mathcal V_n^{c}\preceq\mathcal V_n$, and
\[
 \|\mathcal V_n-\mathcal V_n^{c}\|_{\mathrm{HS}}=\|m_n\|_{\mathcal K_n}^2 =o(\nu_n),
\]
where the last inequality holds since $m_n\otimes m_n$ is a rank-one operator such that $0\preceq m_n\otimes m_n\preceq\mathcal V_n$, which combined with Assumption~\ref{ass_06} implies
\[
 \|m_n\|_{\mathcal K_n}^2=\|m_n\otimes m_n\|_{\mathrm{op}}\le \|\mathcal V_n\|_{\mathrm{op}}
 \le\{\tr(\mathcal V_n^4)\}^{1/4}=o(\nu_n).
\]
Then the reverse triangle inequality gives
\begin{equation}\label{eq:local-corrected-operator}
 \frac{\{\tr[(\mathcal V_n^{c})^2]\}^{1/2}}
      {\nu_n}\to 1.
\end{equation}
Moreover, eigenvalue monotonicity and Assumption~\ref{ass_06} imply
\begin{equation}\label{eq:local-corrected-spectrum}
 \tr[(\mathcal V_n^{c})^4]\le \tr(\mathcal V_n^4)=o(\nu_n^4),
 \quad\|\mathcal V_n^{c}\|_{\mathrm{op}}\le\{\tr(\mathcal V_n^4)\}^{1/4}=o(\nu_n).
\end{equation}
Conditional Jensen's inequality and the triangle inequality with some calculations give
\begin{equation}\label{eq:local-corrected-fourth}
 E|\langle S_1^c,S_2^c\rangle|^4
 \lesssim E|\langle S_1,S_2\rangle|^4
 =o(n\nu_n^4).
\end{equation}
Equations \eqref{eq:local-corrected-operator}--\eqref{eq:local-corrected-fourth} are  the centered fourth-moment and spectral conditions in the martingale central limit argument for the null statistic. Since $ES_i^c=0$, the same argument yields
\begin{equation*}
 \frac{\sqrt{n(n-1)}}{\sqrt2\nu_n}\frac{1}{n(n-1)}\sum_{i\ne j}\langle S_i^c,S_j^c\rangle\overset{d}{\to}N(0,1).
\end{equation*}
This is a reduction to the zero-mean score argument, not an assertion that the centered scores arise from a distribution satisfying conditional independence.

Write the population-residual version of the statistic as
\[
 T_n^{0}=\frac{1}{n(n-1)}\sum_{i\ne j}\langle S_i,S_j\rangle_{\mathcal K_n}.
\]
The following decomposition is exact:
\begin{equation*}
 T_n^{0}-\|m_n\|^2
 =\frac{1}{n(n-1)}\sum_{i\ne j}\langle S_i^c,S_j^c\rangle
     +\frac{2}{n}\sum_{i=1}^n\langle S_i^c,m_n\rangle.
\end{equation*}
The last term has mean zero, and its normalized variance is
\begin{align*}
 &\operatorname{Var}\bigg\{
 \frac{\sqrt{n(n-1)}}{\sqrt2\nu_n}
 \frac2n\sum_{i=1}^n\langle S_i^c,m_n\rangle\bigg\}=\frac{2(n-1)}{\nu_n^2}
     \langle\mathcal V_n^{c}m_n,m_n\rangle
 \le\frac{2(n-1)}{\nu_n^2}
     \|\mathcal V_n^{c}\|_{\mathrm{op}}\|m_n\|^2=o(1),
\end{align*}
under the local alternatives. Hence
\begin{equation}\label{eq:local-corrected-oracle}
 \frac{\sqrt{n(n-1)}}{\sqrt2\nu_n}
 \{T_n^{0}-\|m_n\|^2\}\overset{d}{\to}N(0,1).
\end{equation}

\paragraph{Step 2. The discrepancy between $T_{n,0}^f$ and $T_n^0$.} 
Recall $\hat\psi_i=\psi_i-\Delta\bW_i$. The population residual has the equivalent representation $E(\psi_i\bW_i^T)=0$ under either hypothesis. Thus the argument in Step~1 of the null proof gives $\|\Delta\|_{\mathrm{HS}}=O_p(n^{-1/2})$. Following the notation under the null,
\[
\begin{aligned}
G_n&=\frac{1}{n(n-1)}\sum_{i\ne j}(\bU_i^T\bU_j)\psi_i\bW_j^T,\\
H_n&=\frac{1}{n(n-1)}\sum_{i\ne j}(\bU_i^T\bU_j)\bW_i\bW_j^T.
\end{aligned}
\]
The same algebra gives
$$
 T_{n,0}^f-T_n^0=-2\langle\Delta,G_n\rangle_{\mathrm{HS}}+\tr(\Delta^*\Delta H_n),
$$
and hence
\begin{equation}\label{eq:local-step4-deterministic}
 |T_{n,0}^f-T_n^0|\le 2\|\Delta\|_{\mathrm{HS}}\|G_n\|_{\mathrm{HS}}+\|\Delta\|_{\mathrm{HS}}^2\|H_n\|_F.
\end{equation}
The argument for $H_n$ under the null depends only on covariate moments. Consequently, the bound
\begin{equation}\label{eq:local-step4-H}
\|H_n\|_F=O_p\bigg(\rho_n^2+\frac{\sqrt{\ell_n}\rho_n}{\sqrt n}+\frac{u_n}{n}\bigg)
\end{equation}
also holds under the local alternatives. To bound $G_n$, consider the same symmetric kernel as under the null,
\[
 g_{ij}=\frac12(\bU_i^T\bU_j)
 (\psi_i\bW_j^T+\psi_j\bW_i^T).
\]
Under the local alternative, its mean and first-order projection are
\begin{equation}\label{eq:local-step4-bias}
\begin{aligned}
 E(g_{12})&=E(\psi\bU^T)\bSigma_{UW},\\
 E(g_{12}|\bU_1,\bW_1,\psi_1)&=\frac12\big\{\psi_1\bU_1^T\bSigma_{UW}+E(\psi\bU^T)\bU_1\bW_1^T\big\}.
\end{aligned}
\end{equation}
The Cauchy--Schwarz inequality with $\|E(\psi\bU^T)\|_{\mathrm{HS}}=\|m_n\|_{\mathcal K_n}$ yields that 
\begin{equation}\label{eq:local-step4-bias-bound}
\|E(g_{12})\|_{\mathrm{HS}}\le \rho_n\|m_n\|_{\mathcal K_n}.
\end{equation}
The Cauchy--Schwarz inequality and the fourth-moment bound in Lemma~\ref{a_le_01} give
\begin{equation}\label{eq:local-step4-projection}
\begin{aligned}
E\|E(\psi\bU^T)\bU\bW^T\|_{\mathrm{HS}}^2\le \{E\|\bW\|_2^4\}^{1/2}\{E\|E(\psi\bU^T)\bU\|_{\mcH_k}^4\}^{1/2}\lesssim \ell_n\|m_n\|_{\mathcal K_n}^2.
\end{aligned}
\end{equation}
The other projection term has squared mean bounded by $C\ell_n\rho_n^2$, and the full-kernel second-moment bound $E\|g_{12}\|_{\mathrm{HS}}^2\lesssim u_n^2$ is unchanged. Consequently, the same Hoeffding decomposition as under the null, now centered at $E(g_{12})$, yields
\begin{equation}\label{eq:local-step4-G}
\begin{aligned}
\|G_n\|_{\mathrm{HS}}=O_p\bigg(\rho_n\|m_n\|_{\mathcal K_n}+\frac{\sqrt{\ell_n}\rho_n}{\sqrt n}+\frac{\sqrt{\ell_n}\|m_n\|_{\mathcal K_n}}{\sqrt n}+\frac{u_n}{n}\bigg).
\end{aligned}
\end{equation}
In particular, the two terms involving $m_n$ are the only new contributions compared with the null bound.

Combining \eqref{eq:local-step4-deterministic}--\eqref{eq:local-step4-G} and $\|\Delta\|_{\mathrm{HS}}=O_p(n^{-1/2})$, using $\rho_n^2\lesssim\ell_n$ as in the null proof, gives
\begin{equation}\label{eq:local-step4-rate}
\begin{aligned}
    \frac{n|T_{n,0}^f-T_n^0|}{\nu_n}=O_p\bigg(\frac{\sqrt{\ell_n}\rho_n}{\nu_n}+\frac{u_n}{\sqrt n\nu_n}+\frac{\sqrt n\rho_n\|m_n\|_{\mathcal K_n}}{\nu_n}+\frac{\sqrt{\ell_n}\|m_n\|_{\mathcal K_n}}{\nu_n}\bigg).
\end{aligned}
\end{equation}
The first two terms are $o(1)$ by the fitting condition in Assumption~\ref{ass_06}. For the two additional terms, the local alternative $\|m_n\|_{\mathcal K_n}^2=O(\nu_n/n)$ suffices. Indeed, $\rho_n^2\lesssim\ell_n$ and $\ell_n\rho_n^2=o(\nu_n^2)$ imply
\[
 \rho_n^4\lesssim\ell_n\rho_n^2=o(\nu_n^2),
 \quad \rho_n^2=o(\nu_n).
\]
Also, $\ell_n\le u_n$ and $u_n^2/n=o(\nu_n^2)$ give $\ell_n/(n\nu_n)\to0$. Hence
\[
\frac{\sqrt n\rho_n\|m_n\|_{\mathcal K_n}}{\nu_n}=O\bigg(\frac{\rho_n}{\sqrt{\nu_n}}\bigg)=o(1),\quad
\frac{\sqrt{\ell_n}\|m_n\|_{\mathcal K_n}}{\nu_n}=O\bigg(\sqrt{\frac{\ell_n}{n\nu_n}}\bigg)=o(1).
\]
Therefore, $n|T_{n,0}^f-T_n^0|/\nu_n=o_p(1)$. Combining this with \eqref{eq:local-corrected-oracle} proves the auxiliary local limit, and Lemma~\ref{lem:location-u-centering} completes the proof for $T_n^{f}$.
\end{proof}

\subsection{Proof of Theorems~\ref{th:emp-null}--\ref{th:emp-local}}\label{sec:auxiliary-empirical}
Throughout this subsection, the population kernel $k$ in \eqref{eq_21} corresponds to the fixed reference measure $P_Y$ and defines all population quantities. As in the fixed-reference proofs, we write $\phi_i$, $\psi_i$, $\hat\psi_i$, $T_{n,0}^f$, $T_n^{0}$ and $\hat\nu_{n,0}^f$ for the corresponding quantities evaluated at $k$. Recall that $\phi_i=k(\tY_i,\cdot)$ and
\[
 \hat\psi_i=\phi_i-\bigg(\sum_{\ell=1}^n\phi_\ell\bW_\ell^T\bigg)\bigg(\sum_{\ell=1}^n\bW_\ell\bW_\ell^T\bigg)^{-1}\bW_i.
\]
With $\psi_i$ denoting the population residual in \eqref{eq:response-population}, the two auxiliary statistics take the form
\[
 \begin{aligned}
 T_{n,0}^f&=\frac1{n(n-1)}\sum_{i\ne j}(\bU_i^T\bU_j)\langle\hat\psi_i,\hat\psi_j\rangle_{\mcH_k},\\
 T_n^{0}&=\frac1{n(n-1)}\sum_{i\ne j}(\bU_i^T\bU_j)\langle\psi_i,\psi_j\rangle_{\mcH_k}.
 \end{aligned}
\]
A decomposition is given by 
\begin{equation}\label{eq:emp-main-decomposition}
 T_{n,0}^e-T_n^0=(T_{n,0}^f-T_n^0)+(T_{n,0}^e-T_{n,0}^f).
\end{equation}
The first difference is the same regression-fitting error as in the fixed-reference section. The second is the only new term.

Write $\omega_i=1+\|\bW_i\|_2^2$ and introduce the kernel discrepancies
\[
 \delta_{ij}=k_n(\tY_i,\tY_j)-k(\tY_i,\tY_j).
\]
The coefficients of the least-squares projection onto the columns of
$\mathbb{W}$ can be expressed without an $n\times n$ matrix:
\begin{equation}\label{eq:emp-aij}
 a_{ij}=\bW_i^T\bigg(\sum_{\ell=1}^n
\bW_\ell\bW_\ell^T\bigg)^{-1}\bW_j.
\end{equation}
The inverses below are taken on the event that the sample second-moment matrix is nonsingular, which has probability tending to one. By expanding the least-squares residual inner products,
\begin{equation}\label{eq:emp-eij}
\begin{aligned}
 e_{ij}&:=\langle\hat\psi_i^e,\hat\psi_j^e\rangle_{\mcH_{k_n}}-\langle\hat\psi_i, \hat\psi_j\rangle_{\mcH_k}\\
 &=\delta_{ij}-\sum_{\ell=1}^n a_{i\ell}\delta_{\ell j}-\sum_{\ell=1}^n a_{j\ell}\delta_{i\ell} +\sum_{\ell,s=1}^n a_{i\ell}a_{js}\delta_{\ell s}.
\end{aligned}
\end{equation}
Hence
\begin{equation}\label{eq:emp-new-term}
 T_{n,0}^e-T_{n,0}^f=\frac1{n(n-1)}\sum_{i\ne j}(\bU_i^T\bU_j)e_{ij}.
\end{equation}
Moreover, $e_{ij}=e_{ji}$ since $a_{ij}=a_{ji}$ and $\delta_{ij}=\delta_{ji}$. For every $s$, it holds that
$$
\sum_{j=1}^n a_{js}\bW_j=\bigg(\sum_{j=1}^n\bW_j\bW_j^T\bigg)\bigg(\sum_{\ell=1}^n\bW_\ell\bW_\ell^T\bigg)^{-1}\bW_s=\bW_s. 
$$
Consequently, a direct expansion shows that 
$$
\sum_{j=1}^n e_{ij}\bW_j=\sum_{\ell,s=1}^n(\mathbbm1\{i=\ell\}-a_{i\ell})\delta_{\ell s}
\sum_{j=1}^n(\mathbbm1\{j=s\}-a_{js})\bW_j=\mathbf{0}
$$

\begin{proof}[Proof of Theorem~\ref{th:emp-null}] 
Recall that 
\[
u_n^2=\tr(\bSigma_U^2),\quad
 \ell_n=\|\bSigma_U\|_{\mathrm{op}},\quad
 \rho_n=\|\bSigma_{UW}\|_F.
\]
Under the null hypothesis, Lemma~\ref{lem:emp-perturbation} yields that
\begin{equation*}
 T_{n,0}^e-T_{n,0}^f=O_p\bigg(
 \frac{u_n}{n^{3/2}}+
 \frac{\sqrt{\ell_n}\rho_n}{n^{3/2}}+
 \frac{\rho_n^2}{n}\bigg).
\end{equation*}
For the population kernel, $k(\tY,\tY)=\rho(0)=1$ gives the uniform kernel moment bound. Under $H_{0,\mcA}$, Assumption~\ref{ass:emp2} gives $E(\bU| Y,\bW)=E(\bU|\bW)=\mathbf{A}\bW$ for some matrix $\mathbf{A}$. The normal equations then yield $E(\bU\psi)=E\{(\mathbf{A}\bW)\psi\}=0$, as required by the fixed-reference null argument.
Moreover, the Schur-complement inequality \eqref{app_eq_10} implies that $\rho_n^2\lesssim\ell_n$. 
By the conditions in Assumption~\ref{ass_06},
\[
 \ell_n\rho_n^2=o(\nu_n^2),\quad u_n^2/n=o(\nu_n^2).
\]
It follows that $\rho_n^4\le C\ell_n\rho_n^2=o(\nu_n^2)$, so $\rho_n^2=o(\nu_n)$. Hence
\begin{equation}\label{eq:emp-fixed-rates}
 \frac{u_n}{\sqrt n\nu_n}\to0,\quad
 \frac{\sqrt{\ell_n}\rho_n+\rho_n^2}{\nu_n}\to0,\quad
 \frac{\ell_n\rho_n^2+u_n^2/n}{\nu_n^2}\to0.
\end{equation}
Since the fixed-reference null proof gives
\[
 \frac{\sqrt{n(n-1)}T_{n,0}^f}{\sqrt2\nu_n}\overset d\to N(0,1)
\]
and the null bound in \eqref{eq:emp-fixed-rates} implies
\[
 \frac{n|T_{n,0}^e-T_{n,0}^f|}{\nu_n}
 =O_p\bigg(\frac{u_n}{\sqrt n\nu_n}
       +\frac{\sqrt{\ell_n}\rho_n}{\sqrt n\nu_n}
       +\frac{\rho_n^2}{\nu_n}\bigg)=o_p(1), 
\]
Slutsky's theorem proves the auxiliary empirical-reference null limit. Lemma~\ref{lem:location-u-centering} transfers it to $T_n^e$.
\end{proof}

\begin{proof}[Proof of Theorem~\ref{th:emp-var}]
For this $k$, the fixed-reference variance proof gives $\hat\nu_{n,0}^f{}^2/\nu_n^2\overset p\to1$.
It remains to bound
\[
 Q_n=\frac1{n(n-1)}\sum_{i\ne j}(\bU_i^T\bU_j)^2e_{ij}^2.
\]
Condition on $\mathcal F_n=\sigma\{(Y_i,\bW_i):1\le i\le n\}$. For $i\ne j$, conditional independence and Assumption~\ref{ass:emp2}  imply
\[
 \begin{aligned}
 E\{(\bU_i^T\bU_j)^2|\mathcal F_n\}=\tr\{E(\bU_i\bU_i^T| Y_i,\bW_i)E(\bU_j\bU_j^T| Y_j,\bW_j)\}\le C\omega_i\omega_j u_n^2.
 \end{aligned}
\]
Since $e_{ij}$ is $\mathcal F_n$-measurable, Lemma~\ref{lem:emp-perturbation} gives
\[
 E(Q_n|\mathcal F_n)
 \le\frac{Cu_n^2}{n(n-1)}\sum_{i,j}\omega_i\omega_j e_{ij}^2
 =O_p(u_n^2/n).
\]
The reverse triangle inequality along with conditional Markov's inequality gives
\[
 \big|\sqrt{\hat\nu_{n,0}^e{}^2}-\sqrt{\hat\nu_{n,0}^f{}^2}\big|
 \le\sqrt{Q_n}=O_p(\sqrt{u_n^2/n})=o_p(\nu_n).
\]
Combining this with population-kernel variance consistency proves consistency of $\hat\nu_{n,0}^e$. Under Assumption~\ref{ass_06}, Lemma~\ref{lem:location-u-centering} transfers this consistency to $\hat\nu_n^e$, completing the proof.  
\end{proof}

\begin{proof}[Proof of Theorem~\ref{th:emp-local}]
Write $\theta_n=\|E(\bU\otimes\psi)\|_{\mathcal K_n}^2$. The population-kernel moment and fitting conditions verified above allow us to apply the proof of Theorem~\ref{th_03}, giving
\begin{equation}\label{eq:emp-fixed-local-clt}
 \frac{\sqrt{n(n-1)}}{\sqrt2\nu_n}(T_{n,0}^f-\theta_n)\overset d\to N(0,1).
\end{equation}
Lemma~\ref{prop:emp-gaussian-transfer} gives the direct error bound
\[
 T_{n,0}^e-T_{n,0}^f=O_p\bigg(\sqrt{\frac{\ell_n\theta_n}{n}}+ \frac{\ell_n}{n}+\frac{u_n}{n^{3/2}}\bigg),
 \quad \ell_n=\|\bSigma_U\|_{\mathrm{op}},\quad
 u_n^2=\tr(\bSigma_U^2).
\]
Consequently, under \eqref{eq:emp-local},
\[
 \frac{n|T_{n,0}^e-T_{n,0}^f|}{\nu_n}
 =O_p\bigg(\sqrt{\frac{\ell_n}{\nu_n}}
       +\frac{\ell_n}{\nu_n}+\frac{u_n}{\sqrt n\nu_n}\bigg)=o_p(1).
\]
The first two terms converge to $0$ by the assumption in Theorem~\ref{th:emp-local}, and the last term vanishes by Assumption~\ref{ass_06}. 
This establishes the auxiliary empirical-reference local limit. Lemma~\ref{lem:location-u-centering} completes the proof for $T_n^e$.
\end{proof}

\section{Technical Lemmas}\label{sec:technical-lemmas}
\begin{lemma}\label{a_le_01}
    Suppose Assumption~\ref{ass_05} holds. Let $T:\mbR^{p_1}\to\mathcal H$ be a Hilbert--Schmidt map into any separable Hilbert space $\mathcal H$. Then  $E\|T\bU\|_{\mathcal H}^4\lesssim \tr^2(T\bSigma_UT^*)$
\end{lemma}
\begin{proof}
    Choose an orthonormal basis $(e_m)_m$ of $\mathcal H$ and write $w_m=T^*e_m$. Parseval's identity, Tonelli's theorem and the Cauchy--Schwarz inequality give that 
\begin{equation*}\label{eq:response-linear-image-fourth}
 \begin{aligned}
 E\|T\bU\|_{\mathcal H}^4
 &=\sum_{m,l}E\{(w_m^T\bU)^2(w_l^T\bU)^2\}\\
 &\le\sum_{m,l}\{E(w_m^T\bU)^4E(w_l^T\bU)^4\}^{1/2}\\
 &\lesssim\bigg\{\sum_mw_m^T\bSigma_Uw_m\bigg\}^2=\tr^2(T\bSigma_UT^*),
 \end{aligned}
\end{equation*}
which completes the proof. 
\end{proof}

\begin{lemma}\label{lem:emp-perturbation}
Suppose Assumptions~\ref{ass_04}--~\ref{ass:emp-kernel} hold and $E\{(1+\|\bW\|_2^2)d(Y,y_0)^4\}\le C$ for some $y_0\in\Omega$. Then  
\begin{equation}\label{eq:emp-weighted-e}
 \sum_{i,j=1}^n\omega_i\omega_j e_{ij}^2=O_p(n).
\end{equation}
Suppose Assumption~\ref{ass:emp2} also holds. Under $H_{0,\mcA}$, the error bound is
\begin{equation}\label{eq:emp-reference-null-bound}
 T_{n,0}^e-T_{n,0}^f=O_p\bigg(
 \frac{u_n}{n^{3/2}}+
 \frac{\sqrt{\ell_n}\rho_n}{n^{3/2}}+
 \frac{\rho_n^2}{n}\bigg).
\end{equation}
\end{lemma}

\begin{proof}
The proof is divided into three steps, where we control the effect of the kernel perturbation in the first step and prove \eqref{eq:emp-weighted-e} in the second step. In the third step, we control the difference between $T_{n,0}^e$ and $T_{n,0}^f$
\paragraph{Step 1. Controlling the kernel perturbation.}
For fixed $y,z$, set $q_{y,z}(v)=[d(v,y)-d(v,z)]^2$. By the reverse triangle inequality, $0\le q_{y,z}(v)\le d(y,z)^2$. For $i\ne j$, conditional on $(Y_i,\bW_i,Y_j,\bW_j)$, the average of the $n-2$ terms $q_{Y_i,Y_j}(Y_\ell)$ with $\ell\notin\{i,j\}$ is a sum of independent variables. Subtracting its population mean and keeping the two endpoint terms explicitly gives
\[
\begin{aligned}
&\quad\ \frac1n\sum_{\ell=1}^n q_{Y_i,Y_j}(Y_\ell)
       -E_{Y'}q_{Y_i,Y_j}(Y')\\
       &=\frac1n\sum_{\ell\notin\{i,j\}}\{q_{Y_i,Y_j}(Y_\ell)-E_{Y'}q_{Y_i,Y_j}(Y')\}+\frac1n\{q_{Y_i,Y_j}(Y_i)+q_{Y_i,Y_j}(Y_j)-2E_{Y'}q_{Y_i,Y_j}(Y')\}.
\end{aligned}
\]
The first term is conditionally centered with variance at most $d(Y_i,Y_j)^4/n$, and the magnitude of the second is at most $2d(Y_i,Y_j)^2/n$. The Lipschitz condition $|\rho(s)-\rho(t)|\le C|s-t|$ implies 
\begin{equation}\label{eq:emp-delta-moment}
 E(\delta_{ij}^2| Y_i,\bW_i,Y_j,\bW_j)
 \le C^2\bigg\{\frac{d(Y_i,Y_j)^4}{n}
             +\frac{4d(Y_i,Y_j)^4}{n^2}\bigg\}
 \le \frac{C_1}{n}d(Y_i,Y_j)^4.
\end{equation}
It also holds for $i=j$ since $\delta_{ii}=0$. By $d(Y_i,Y_j)^4\le8\{d(Y_i,y_0)^4+d(Y_j,y_0)^4\}$ and the moment condition $E\{(1+\|\bW\|_2^2)d(Y,y_0)^4\}\le C$ for some $y_0\in\Omega$, 
\begin{equation}\label{eq:emp-weighted-delta}
 E\bigg(\sum_{i,j=1}^n\omega_i\omega_j\delta_{ij}^2\bigg)\lesssim n.
\end{equation}

\paragraph{Step 2. The least-squares projection does not inflate the error.}
By Assumption~\ref{ass_04} and the sample eigenvalue bound established in the proof of Theorem~\ref{th_01}, we have
\[
 \bigg\|\bigg(\sum_{\ell=1}^n\bW_\ell\bW_\ell^T\bigg)^{-1}
 \bigg\|_{\mathrm{op}}=O_p(n^{-1}),\quad
 \sum_i\omega_i\|\bW_i\|_2^2=O_p(n),\quad
 \sum_i\frac{\|\bW_i\|_2^2}{\omega_i}\le n.
\]
For arbitrary real $v_1,\ldots,v_n$,
\begin{equation}\label{eq:emp-projection-scalar}
    \begin{aligned}
 \sum_i\omega_i\bigg(\sum_j a_{ij}v_j\bigg)^2&\leq\bigg\|\bigg(\sum_{\ell=1}^n\bW_\ell\bW_\ell^T\bigg)^{-1}
 \bigg\|_{\mathrm{op}}^2\bigg(\sum_i\omega_i\|\bW_i\|_2^2\bigg){\bigg\|\sum_j\bW_jv_j\bigg\|_2^2} \\
 &\le \bigg\|\bigg(\sum_{\ell=1}^n\bW_\ell\bW_\ell^T\bigg)^{-1}
 \bigg\|_{\mathrm{op}}^2\bigg(\sum_i\omega_i\|\bW_i\|_2^2\bigg)\sum_i\frac{\|\bW_i\|_2^2}{\omega_i}\sum_j\omega_j v_j^2\\
 &\le O_p(1)\sum_j\omega_j v_j^2,
\end{aligned}
\end{equation}
where the random multiplicative bound depends only on the $(\bW_i)_{i=1}^n$, and is uniform in $(v_j)_{j=1}^n$. 
Applying it to $\delta_{1j},\dots,\delta_{nj}$, and then summing over $j=1,\dots,n$ yields 
\[
 \sum_{i,j}\omega_i\omega_j \bigg(\sum_{\ell}a_{i\ell}\delta_{\ell j}\bigg)^2\leq O_p(1)\sum_{\ell,j}\omega_\ell\omega_j \delta_{\ell j}^2. 
\]
Applying \eqref{eq:emp-projection-scalar} two times, first in the $i$-index and then in the $j$-index, gives
\[
\begin{aligned}
    \sum_{i,j}\omega_i\omega_j \bigg(\sum_{\ell,s}a_{i\ell}a_{js}\delta_{\ell s}\bigg)^2\leq O_p(1)\sum_{j,\ell}\omega_j\omega_\ell \bigg(\sum_{s}a_{js}\delta_{\ell s}\bigg)^2\leq O_p(1)\sum_{\ell,s}\omega_\ell\omega_s \delta_{\ell s}^2. 
\end{aligned}
\]
These two inequalities with \eqref{eq:emp-eij} and \eqref{eq:emp-weighted-delta} yield
\[
 \sum_{i,j}\omega_i\omega_j e_{ij}^2=O_p(n),\quad
 \sum_i\omega_i^2 e_{ii}^2=O_p(n),
\]
which proves \eqref{eq:emp-weighted-e}.

\paragraph{Step 3. Bounding the new weighted U-statistic.}
To bound the error, we first define the three components of the conditional decomposition
\[
 \begin{aligned}
 \boldsymbol c_i&:=E(\bU_i|\bW_i),\\
 \boldsymbol r_i&:=E(\bU_i| Y_i,\bW_i)-\boldsymbol c_i,\\
 \boldsymbol\varepsilon_i&:=\bU_i-E(\bU_i| Y_i,\bW_i),
 \end{aligned}
\]
where $\boldsymbol r_i=0$ under the null. Conditionally on $(Y_i,\bW_i)_{i=1}^n$, $\boldsymbol\varepsilon_i$ are independent with mean zero and 
$$
\Gamma_i:=E(\boldsymbol\varepsilon_i\boldsymbol\varepsilon_i^T|Y_i,\bW_i)\preceq E(\bU_i\bU_i^T|Y_i,\bW_i)\preceq C\omega_i\bSigma_U. 
$$
Conditional Jensen's inequality gives that 
$$
E(\bU_i|Y_i,\bW_i)E(\bU_i^T|Y_i,\bW_i)\preceq E(\bU_i\bU_i^T|Y_i,\bW_i)\preceq C\omega_i\bSigma_U. 
$$
Since $\|vv^T\|_{\operatorname{op}}=\|v\|_2^2$, taking operator norms yields
\begin{equation}\label{app_eq_11}
    \|E(\bU_i|Y_i,\bW_i)\|_2^2\leq C \omega_i \ell_n. 
\end{equation}
The linearity assumption gives that $\boldsymbol c_i=\bSigma_{UW}\bSigma_W^{-1}\bW_i$, which implies that 
$$
\|\boldsymbol c_i\|_2^2\leq\|\bSigma_{UW}\|_F^2\|\bSigma_W^{-1}\|_{\operatorname{op}}^2\|\bW_i\|_2^2\le C\rho_n^2\omega_i
$$
Recall that we have proved that $\rho_n^2\lesssim\ell_n$ in \eqref{app_eq_10}. The identity $\sum_j e_{ij}\bW_j=\boldsymbol0$ implies $\sum_{j\ne i}e_{ij}\boldsymbol c_j=-e_{ii}\boldsymbol c_i$. Under the null hypothesis, expanding $\bU_i=\boldsymbol\varepsilon_i+ \boldsymbol c_i$ now gives the decomposition of $\sum_{i\ne j} e_{ij}\bU_i^T\bU_j$ as

\begin{equation}\label{eq:emp-three}
 \sum_{i\ne j} e_{ij}\bU_i^T\bU_j=\sum_{i\ne j}e_{ij}\boldsymbol\varepsilon_i^T\boldsymbol\varepsilon_j-2\sum_i e_{ii}\boldsymbol\varepsilon_i^T\boldsymbol c_i-\sum_i e_{ii}\|\boldsymbol c_i\|_2^2.
\end{equation}
We now bound each term in \eqref{eq:emp-three} in order. Conditionally on the set $\{(Y_i,\bW_i):1\leq i \leq n\}$, $e_{ij}$ and $\mathbf{c}_i$ are measurable, and $\boldsymbol{\varepsilon}_i$ are conditionally independent with zero mean. The first term satisfies that
$$
\Var\bigg(\sum_{i\ne j}e_{ij}\boldsymbol\varepsilon_i^T\boldsymbol\varepsilon_j\,\big|\,(Y_\ell,\bW_\ell)_{\ell=1}^n\bigg)
=2\sum_{i\neq j}e_{ij}^2\tr(\Gamma_i\Gamma_j)    
\le C\tr(\bSigma_U^2)\sum_{i\ne j}\omega_i\omega_j e_{ij}^2=O_p(nu_n^2).$$
Combining this bound with conditional Chebyshev's inequality, we find that the first term is $O_p(\sqrt{n}u_n)$. Similarly, it holds that 
$$
\Var\bigg(\sum_{i}e_{ii}
    \boldsymbol\varepsilon_i^T\boldsymbol c_i
    \,\big|\,(Y_\ell,\bW_\ell)_{\ell=1}^n\bigg)
    =\sum_ie_{ii}^2\boldsymbol c_i^T\Gamma_i \boldsymbol c_i\leq C\ell_n\rho_n^2\sum_i\omega_i^2e_{ii}^2=O_p(n\ell_n\rho_n^2),  
$$
which implies that the second term is $O_p(\sqrt{n\ell_n}\rho_n)$. By the Cauchy--Schwarz inequality, the last term is bounded as
\[
 \bigg|\sum_i e_{ii}\|\boldsymbol c_i\|_2^2\bigg|
       \leq \bigg(\sum_i\omega_i^2e_{ii}^2\bigg)^{1/2}\bigg(\sum_i\frac{\|\boldsymbol c_i\|_2^4}{\omega_i^2}\bigg)^{1/2}
       =O_p(n\rho_n^2).
\]
Summarizing the three bounds with \eqref{eq:emp-three} leads to 
$$
\sum_{i\ne j} e_{ij}\bU_i^T\bU_j=O_p(\sqrt n u_n+\sqrt{n\ell_n}\rho_n+n\rho_n^2). 
$$
Dividing by $n(n-1)$ yields \eqref{eq:emp-reference-null-bound}. This completes the proof.
\end{proof}

We retain the local class $\mathscr L(\tY,\bX)$ defined above, with $\psi$ computed from the population kernel $k$. Recall  $\ell_n=\|\bSigma_U\|_{\mathrm{op}}$, $u_n^2=\tr(\bSigma_U^2)$, and $\theta_n=\|E(\bU\otimes\psi)\|_{\mathcal K_n}^2$.

\begin{lemma}\label{prop:emp-gaussian-transfer}
Suppose Assumptions~\ref{ass_00}--\ref{ass:emp2} hold, $\|\bSigma_U\|_{\mathrm{op}}=o(\nu_n)$, and $E\{(1+\|\bW\|_2^2)d(Y,y_0)^4\}\le C$ for some $y_0\in\Omega$.
Suppose also that $\rho$ is twice continuously differentiable on $[0,\infty)$ and $\sup_{s\ge0}|\rho''(s)|\le C$. 
For the local alternatives $(\tY,\bX)\in\mathscr{L}(\tY,\bX)$, as $n,p_1\to\infty$, it holds that 
\begin{equation}\label{eq:emp-signal-sensitivity-bound}
 T_{n,0}^e-T_{n,0}^f=O_p\bigg(
 \sqrt{\frac{\ell_n\theta_n}{n}}+
 \frac{\ell_n}{n}+\frac{u_n}{n^{3/2}}\bigg).
\end{equation}
\end{lemma}

\begin{proof}
Retain $a_{ij}$, $\delta_{ij}$ and $e_{ij}$ from \eqref{eq:emp-aij}--\eqref{eq:emp-eij}. Recall 
\[
 \begin{aligned}
 \boldsymbol c_i&=E(\bU_i|\bW_i),\\
 \boldsymbol r_i&=E(\bU_i| Y_i,\bW_i)-\boldsymbol c_i,\\
 \boldsymbol\varepsilon_i&=\bU_i-E(\bU_i| Y_i,\bW_i),
 \end{aligned}
\]
Here the term $\boldsymbol r_i$ may not vanish. \eqref{app_eq_11} gives $\|E(\bU_i| Y_i,\bW_i)\|_2^2\le C\ell_n\omega_i$.
Applying conditional Jensen's inequality given $\bW_i$ gives $\|\boldsymbol c_i\|_2^2\le C\ell_n\omega_i$, and hence
\[
 \|\boldsymbol r_i\|_2^2\le2\|E(\bU_i| Y_i,\bW_i)\|_2^2+2\|\boldsymbol c_i\|_2^2
 \le C\ell_n\omega_i.
\]
By the triangle inequality, we have 
\begin{equation}\label{eq:emp-local-weighted-moments}
 E\{\omega_1\omega_2d(Y_1,Y_2)^s\}\le C,
 \quad s=2,4.
\end{equation}
Indeed, $d(Y_1,Y_2)^s\le 2^{s-1}\{d(Y_1,y_0)^s+d(Y_2,y_0)^s\}$, and $E\{\omega d(Y,y_0)^s\}\le C$ for $s=2,4$. These bounds also hold with $\omega_1\omega_2$ replaced by $\sqrt{\omega_1\omega_2}$, since $\omega_i\ge1$. 
Steps~1--2 of the proof of Lemma~\ref{lem:emp-perturbation} use only the kernel and moment assumptions, so their calculations also apply under the present alternatives. In particular,
\[
 \sum_{i,j}\omega_i\omega_j\delta_{ij}^2=O_p(n),\quad
  \sum_{i,j}\omega_i\omega_j e_{ij}^2=O_p(n),
\]
by \eqref{eq:emp-weighted-delta} and \eqref{eq:emp-weighted-e}, and the constants are uniform in $n$.

\paragraph{Step 1. Expanding the difference and controlling five of the six terms.}
The linearity assumption gives $\boldsymbol c_i=\bSigma_{UW}\bSigma_W^{-1}\bW_i$. Therefore $\sum_j e_{ij}\bW_j=\boldsymbol0$ implies $\sum_{j\ne i}e_{ij}\boldsymbol c_j=-e_{ii}\boldsymbol c_i$.
Expanding $\bU_i=\boldsymbol\varepsilon_i+\boldsymbol r_i+\boldsymbol c_i$
in \eqref{eq:emp-new-term} and using the symmetry of $e_{ij}$ gives
\begin{equation}\label{eq:emp-six}
\begin{aligned}
 n(n-1)(T_{n,0}^e-T_{n,0}^f) =&\sum_{i\ne j}e_{ij}\boldsymbol\varepsilon_i^T\boldsymbol\varepsilon_j +2\sum_{i\ne j}e_{ij}\boldsymbol\varepsilon_i^T\boldsymbol r_j +\sum_{i\ne j}e_{ij}\boldsymbol r_i^T\boldsymbol r_j\\
 &-2\sum_i e_{ii}\boldsymbol\varepsilon_i^T\boldsymbol c_i -2\sum_i e_{ii}\boldsymbol r_i^T\boldsymbol c_i -\sum_i e_{ii}\|\boldsymbol c_i\|_2^2.
\end{aligned}
\end{equation}
We focus on the three additional terms compared to \eqref{eq:emp-three}. By the calculations above and the Cauchy--Schwarz inequality, we have 
\begin{align*}
    \Var\bigg(\sum_{i\ne j}e_{ij}
    \boldsymbol\varepsilon_i^T\boldsymbol r_j\,\big|\,(Y_\ell,\bW_\ell)_{\ell=1}^n\bigg)&=\sum_{i}\bigg(\sum_{j\neq i}e_{ij}\boldsymbol{r}_j\bigg)^T\Gamma_i\bigg(\sum_{j\neq i}e_{ij}\boldsymbol{r}_j\bigg)\\
    &\le C\ell_n\sum_i\omega_i\bigg\|\sum_{j\neq i}e_{ij}\boldsymbol{r}_j\bigg\|_2^2\\
    &\le C\ell_n\bigg(\sum_{i,j}\omega_i\omega_j e_{ij}^2\bigg)\bigg(\sum_j\frac{\|\boldsymbol r_j\|_2^2}{\omega_j}\bigg)\\
    &=O_p(n^2\ell_n^2). 
\end{align*}
By the Cauchy--Schwarz inequality, we have
\[
 \bigg|\sum_i e_{ii}\boldsymbol r_i^T\boldsymbol c_i\bigg|
  \le C\ell_n\sum_i\omega_i|e_{ii}|
  \le C\ell_n\sqrt{n\sum_i\omega_i^2e_{ii}^2}=O_p(n\ell_n).
\]
Thus conditional Chebyshev's inequality with the proof in Lemma~\ref{lem:emp-perturbation} gives
\begin{equation}\label{eq:emp-local-r-reduction}
 T_{n,0}^e-T_{n,0}^f=\frac1{n(n-1)}\sum_{i\ne j}
 e_{ij}\boldsymbol r_i^T\boldsymbol r_j
 +O_p\bigg(\frac{\ell_n}{n}+\frac{u_n}{n^{3/2}}\bigg).
\end{equation}
It remains to sharpen the bound for the displayed sum.

\paragraph{Step 2. Removing the fitted projection from this sum.} 
Since $E(\boldsymbol r_i|\bW_i)=0$, independence and $\|\boldsymbol r_i\|_2^2\le C\ell_n\omega_i$, and Assumption~\ref{ass_04} imply
\[
 E\bigg\|\sum_i\bW_i\boldsymbol r_i^T\bigg\|_F^2
 =\sum_i E\{\|\bW_i\|_2^2\|\boldsymbol r_i\|_2^2\}
  \le Cn\ell_n E\{\|\bW\|_2^2(1+\|\bW\|_2^2)\}\le Cn\ell_n.
\]
Since $E\|\boldsymbol r_i\|_2^2\le C\ell_n E\omega_i\le C\ell_n$, we have $\sum_i\|\boldsymbol r_i\|_2^2=O_p(n\ell_n)$. The definition of $a_{ij}$ and the sample covariance bound then give
\[
\begin{aligned}
 \sum_{\ell}\bigg\|\sum_i a_{i\ell}\boldsymbol r_i\bigg\|_2^2
 &\le
 \bigg\|\bigg(\sum_i\bW_i\bW_i^T\bigg)^{-1}\bigg\|_{\mathrm{op}}
 \bigg\|\sum_i\bW_i\boldsymbol r_i^T\bigg\|_F^2
 =O_p(\ell_n).
\end{aligned}
\]
Moreover, $\sum_{i,j}\delta_{ij}^2=O_p(n)$ by \eqref{eq:emp-delta-moment} and the conditional Markov's inequality. Expanding \eqref{eq:emp-eij} over all $i,j$ and applying the Cauchy--Schwarz inequality gives
\begin{align*}
 \bigg|\sum_{i,j}(e_{ij}-\delta_{ij})\boldsymbol r_i^T\boldsymbol r_j\bigg|&\le
 2\bigg(\sum_{\ell,j}\delta_{\ell j}^2\bigg)^{1/2}
   \bigg(\sum_{\ell}\bigg\|\sum_i a_{i\ell}\boldsymbol r_i\bigg\|_2^2\bigg)^{1/2}
   \bigg(\sum_j\|\boldsymbol r_j\|_2^2\bigg)^{1/2}\\
 &\quad+
 \bigg(\sum_{\ell,s}\delta_{\ell s}^2\bigg)^{1/2}
 \sum_{\ell}\bigg\|\sum_i a_{i\ell}\boldsymbol r_i\bigg\|_2^2
 =O_p(n\ell_n).
\end{align*}
Since $\delta_{ii}=0$ and
\[
 \bigg|\sum_i e_{ii}\|\boldsymbol r_i\|_2^2\bigg|
 \le C\ell_n\sum_i\omega_i|e_{ii}|
 \le C\ell_n\sqrt{n\sum_i\omega_i^2e_{ii}^2}=O_p(n\ell_n),
\]
it follows that
\[
 \frac1{n(n-1)}\sum_{i\ne j}e_{ij}\boldsymbol r_i^T\boldsymbol r_j=\frac1{n(n-1)}\sum_{i\ne j}\delta_{ij}\boldsymbol r_i^T\boldsymbol r_j
   +O_p(\ell_n/n).
\]

\paragraph{Step 3. Expanding the kernel error as a three-index sum.}
Recall that $q_{y,z}(v)=\{d(v,y)-d(v,z)\}^2$ in Lemma~\ref{lem:emp-perturbation}, and denote
\[
 D_{y,z}(v)=\rho'(Eq_{y,z}(Y'))\{q_{y,z}(v)-Eq_{y,z}(Y')\}.
\]
Then $ED_{y,z}(Y')=0$ and $|D_{y,z}(v)|\le Cd(y,z)^2$ by the reverse triangle inequality. Taylor's inequality gives
\[
\begin{aligned}
  &\sum_{i\ne j}\sqrt{\omega_i\omega_j}
  \bigg|\delta_{ij}-\frac1n\sum_{k=1}^n D_{Y_i,Y_j}(Y_k)\bigg|\\
  &\quad\le C\sum_{i\ne j}\sqrt{\omega_i\omega_j}
 \bigg\{\frac1n\sum_{k=1}^nq_{Y_i,Y_j}(Y_k)-E_{Y'}q_{Y_i,Y_j}(Y')\bigg\}^2
 =O_p(n), 
\end{aligned}
\]
where the last bound follows by conditioning on $(Y_i,\bW_i,Y_j,\bW_j)$, using the endpoint calculation in Step~1 of Lemma~\ref{lem:emp-perturbation}, and applying \eqref{eq:emp-local-weighted-moments} with
\[
 \frac{C}{n}\sum_{i\ne j}E\{\sqrt{\omega_i\omega_j}d(Y_i,Y_j)^4\}\le Cn.
\]
Together with $|\boldsymbol r_i^T\boldsymbol r_j|\le C\ell_n\sqrt{\omega_i\omega_j}$, this yields
\[
 \frac1{n(n-1)}\sum_{i\ne j}e_{ij}\boldsymbol r_i^T\boldsymbol r_j=\frac1{n^2(n-1)}\sum_{i\neq j}\boldsymbol r_i^T\boldsymbol r_j\sum_{k=1}^nD_{Y_i,Y_j}(Y_k)+O_p({\ell_n}/{n})
\]
Moreover, \eqref{eq:emp-local-weighted-moments} and Markov's inequality give
\[
\begin{aligned}
  &\frac1{n^2(n-1)}\sum_{i\ne j}|\boldsymbol r_i^T\boldsymbol r_j|\{|D_{Y_i,Y_j}(Y_i)|+|D_{Y_i,Y_j}(Y_j)|\}\\
  &\quad\le\frac{C\ell_n}{n^2(n-1)}\sum_{i\ne j}\sqrt{\omega_i\omega_j}d(Y_i,Y_j)^2=O_p(\ell_n/n).
\end{aligned}
\]
Thus
\begin{equation}\label{eq:emp-linear-reference}
 T_{n,0}^e-T_{n,0}^f=\frac1{n^2(n-1)}\sum_{i\neq j\neq k}\boldsymbol r_i^T\boldsymbol r_jD_{Y_i,Y_j}(Y_k)+O_p\bigg(\frac{\ell_n}{n}+\frac{u_n}{n^{3/2}}\bigg),
\end{equation}
where the sum is over ordered triples of distinct indices.

For fixed $v$, let
\[
 h_n(v)=E\{\boldsymbol r_1^T\boldsymbol r_2D_{Y_1,Y_2}(v)\},
\]
where the expectation is taken over two independent observations $(Y_1,\bW_1)$ and $(Y_2,\bW_2)$. By $|D_{y,z}(v)|\le Cd(y,z)^2$, $\|\boldsymbol r_i\|_2^2\le C\ell_n\omega_i$, and \eqref{eq:emp-local-weighted-moments},
\[
 \sup_v|h_n(v)|
  \le C\ell_n E\{\sqrt{\omega_1\omega_2}d(Y_1,Y_2)^2\}\le C\ell_n.
\]
For an independent third observation, the centering identity $ED_{y,z}(Y_3)=0$ gives
\[
\begin{aligned}
 E\{h_n(Y_3)\}
 &=E\{\boldsymbol r_1^T\boldsymbol r_2D_{Y_1,Y_2}(Y_3)\}\\
 &=E\big[\boldsymbol r_1^T\boldsymbol r_2
       E\{D_{Y_1,Y_2}(Y_3)\mid Y_1,\bW_1,Y_2,\bW_2\}\big]=0.
\end{aligned}
\]

We next bound the centered three-index sum. For pairwise distinct
$i,j,k$, write
\[
 \xi_{ijk}=\boldsymbol r_i^T\boldsymbol r_jD_{Y_i,Y_j}(Y_k)-h_n(Y_k).
\]
Moreover, the Cauchy--Schwarz inequality gives
\[
 E\{(\boldsymbol r_i^T\boldsymbol r_j)^2D_{Y_i,Y_j}(Y_k)^2\}
 \le C\ell_n^2 E\{\omega_i\omega_j d(Y_i,Y_j)^4\}\le C\ell_n^2.
\]
By conditional Jensen's inequality,
$E\{h_n(Y_k)^2\}\le
 E\{(\boldsymbol r_i^T\boldsymbol r_j)^2D_{Y_i,Y_j}(Y_k)^2\}$.
It follows that
\[
 E(\xi_{ijk}^2)
 \le2E\{(\boldsymbol r_i^T\boldsymbol r_j)^2D_{Y_i,Y_j}(Y_k)^2\}+2E\{h_n(Y_k)^2\}\le C\ell_n^2.
\]
To calculate the second moment of the sum, consider two ordered triples $(i,j,k)$ and $(i',j',k')$, each with distinct indices. 
Independence across observations and the definition of $h_n$ imply
\[
\begin{aligned}
 E(\xi_{ijk}| Y_i,\bW_i,Y_j,\bW_j)
 &=\boldsymbol r_i^T\boldsymbol r_j
   E\{D_{Y_i,Y_j}(Y_k)| Y_i,\bW_i,Y_j,\bW_j\}
   -E\{h_n(Y_k)\}=0,\\
 E(\xi_{ijk}| Y_k,\bW_k)
 &=E\{\boldsymbol r_i^T\boldsymbol r_jD_{Y_i,Y_j}(Y_k)| Y_k,\bW_k\}-h_n(Y_k)=0.
\end{aligned}
\]
Taking conditional expectations in the first equality also gives
$E(\xi_{ijk}| Y_i,\bW_i)=E(\xi_{ijk}| Y_j,\bW_j)=0$.
Consequently, if the triples have no common index, independence gives $E(\xi_{ijk}\xi_{i'j'k'})=0$. If they have one common index $s$, the two summands are conditionally independent given $(Y_s,\bW_s)$, since $\boldsymbol r_t$ is a function of $(Y_t,\bW_t)$. The conditional centering proved above therefore yields
\[
 E(\xi_{ijk}\xi_{i'j'k'})
 =E\{E(\xi_{ijk}|Y_s,\bW_s)E(\xi_{i'j'k'}| Y_s,\bW_s)\}=0.
\]
For the ordered triples sharing at least two indices, the Cauchy--Schwarz gives
$$
|E(\xi_{ijk}\xi_{i'j'k'})|\le\{E(\xi_{ijk}^2)E(\xi_{i'j'k'}^2)\}^{1/2}\le C\ell_n^2.$$
Consequently,
\[
\begin{aligned}
 E\bigg\{\bigg(
 \frac1{n^2(n-1)}\sum_{i\neq j\neq k}\xi_{ijk}
 \bigg)^2\bigg\}
 \lesssim\frac{\ell_n^2}{n^2}.
\end{aligned}
\]
Chebyshev's inequality then gives
\[
 \frac1{n^2(n-1)}\sum_{i\neq j\neq k}\{\boldsymbol r_i^T\boldsymbol r_jD_{Y_i,Y_j}(Y_k)-h_n(Y_k)\}=O_p(\ell_n/n).
\]
Combining these bounds with \eqref{eq:emp-linear-reference} and simple calculations yields
\[
 T_{n,0}^e-T_{n,0}^f=\frac1n\sum_{k=1}^n h_n(Y_k)
 +O_p\bigg(\frac{\ell_n}{n}+\frac{u_n}{n^{3/2}}\bigg).
\]

\paragraph{Step 4. Bound the remaining sum by the local signal.}
The identity
$E(\boldsymbol r\otimes\phi)=E\{(\bU-\boldsymbol c)\otimes\phi\}=E(\bU\otimes\psi)$ gives $E\{\boldsymbol r_1^T\boldsymbol r_2{k(\tY_1,\tY_2)}\}=\theta_n$.
Suppose $\ell_n>0$ without loss of generality. For a constant $K\ge\max(C_1,1)$ with $\sup_v|h_n(v)|\le C_1\ell_n$ and further specified below, define a measure $\lambda$ by
\[
 \lambda(A)=\int_A\bigg\{1-\frac{h_n(v)}{K\ell_n}\bigg\}\,dP_Y(v),
 \quad A\in\mcB(\Omega).
\]
The integrand is nonnegative for every $v$, and $\lambda(\Omega)=1-E[h_n(Y)]/(K\ell_n)=1$ by $E[h_n(Y)]=0$ in Step~3. Hence $\lambda$ is a probability measure with $\lambda\ll P_Y$.

We first justify positive definiteness of the kernel induced by this measure. Let $Z_1,Z_2,\ldots$ be independent with distribution $\lambda$. Since $\lambda^{\otimes m}\ll P_Y^{\otimes m}$ for each $m$, the positive definiteness of the empirical kernel also holds when the reference points are $Z_1,\ldots,Z_m$. For any fixed $y,z\in\Omega$, by the bound $0\le q_{y,z}(v)\le d(y,z)^2$, continuity of $\rho$ and the strong law of large numbers, it holds almost surely that 
\[
\rho\bigg(\frac1m\sum_{a=1}^m q_{y,z}(Z_a)\bigg)
\to \rho\bigg(\int_\Omega q_{y,z}(v)\dd\lambda(v)\bigg)=:k_\lambda\{d(\cdot,y),d(\cdot,z)\}.
\]
For each finite collection of objects, the corresponding Gram matrices therefore converge entry-wise to that of $k_\lambda$. Since the limit is positive semidefinite, $k_\lambda$ is a positive semidefinite kernel on the distance profiles. In particular,
\[
 E\{\boldsymbol r_1^T\boldsymbol r_2{k_\lambda(\tY_1,\tY_2)}\}\ge0.
\]
By the definition of $k_\lambda$, for $y,z\in\Omega$, 
\[
 k_\lambda\{d(\cdot,y),d(\cdot,z)\}=\rho\bigg({E_{Y'}}q_{y,z}(Y')-\frac1{K\ell_n}\int h_n(v)q_{y,z}(v)\,dP_Y(v)\bigg).
\]
Since $k\{d(\cdot,y),d(\cdot,z)\}=\rho({E_{Y'}}q_{y,z}(Y'))$ and $\rho''$ is bounded, applying Taylor's inequality to $\rho$ at $E_{Y'}q_{y,z}(Y')$ in the expression for $k_\lambda$ yields
\[
\begin{aligned}
 &\bigg|{k_\lambda\{d(\cdot,y),d(\cdot,z)\}}-k\{d(\cdot,y),d(\cdot,z)\}
  +\frac{\rho'(E_{Y'}q_{y,z}(Y'))}{K\ell_n}\int h_n(v)q_{y,z}(v)\,dP_Y(v)\bigg|\\
 &\quad\le\frac{C}{K^2\ell_n^2} \bigg\{\int h_n(v)q_{y,z}(v)\,dP_Y(v)\bigg\}^2
 \le\frac{C\,d(y,z)^4}{K^2\ell_n^2}E[h_n(Y)^2],
\end{aligned}
\]
where the last inequality follows from the Cauchy--Schwarz and $0\le q_{y,z}(v)\le d(y,z)^2$. Since $E[h_n(Y)]=0$, it follows that 
\[
\begin{aligned}
 &E\bigg[\boldsymbol r_1^T\boldsymbol r_2\rho'(E_{Y'}q_{Y_1,Y_2}(Y'))\int h_n(v)q_{Y_1,Y_2}(v)\,dP_Y(v)\bigg]\\
 &\quad=\int h_n(v)E\{\boldsymbol r_1^T\boldsymbol r_2D_{Y_1,Y_2}(v)\}\,dP_Y(v)=E[h_n(Y)^2].
\end{aligned}
\]
By \eqref{eq:emp-local-weighted-moments}, the remainder remains integrable with the weights,  
\[
 E\{|\boldsymbol r_1^T\boldsymbol r_2|d(Y_1,Y_2)^4\}
 \le C\ell_n E\{\sqrt{\omega_1\omega_2}d(Y_1,Y_2)^4\}\le C\ell_n.
\]
Multiplying the Taylor remainder by $|\boldsymbol r_1^T\boldsymbol r_2|$ and taking expectations therefore gives
\[
 \bigg|E\{\boldsymbol r_1^T\boldsymbol r_2k_\lambda(\tY_1,\tY_2)\}
       -\theta_n+\frac{E[h_n(Y)^2]}{K\ell_n}\bigg|
 \le\frac{C_2}{K^2\ell_n}E[h_n(Y)^2],
\]
Choose the constant $K\ge\max(C_1,2C_2,1)$, where $C_1$ and $C_2$ do not depend on $K$ or $n$. It follows that
\[
 0\le E\{\boldsymbol r_1^T\boldsymbol r_2k_\lambda(\tY_1,\tY_2)\}
 \le\theta_n-\frac{E[h_n(Y)^2]}{K\ell_n}
              +\frac{C_2E[h_n(Y)^2]}{K^2\ell_n}
 \le\theta_n-\frac{E[h_n(Y)^2]}{2K\ell_n},
\]
implying that $E[h_n(Y)^2]\le2K\ell_n\theta_n$. Then, Chebyshev's inequality yields $n^{-1}\sum_{k=1}^n h_n(Y_k)=O_p(\sqrt{\ell_n\theta_n/n})$, which completes the proof. 
\end{proof}

\begin{lemma}[Location invariance and U-centering]\label{lem:location-u-centering}
Let $a\in\{f,e\}$ index the reference choice. For $n\ge4$, the proposed statistic $T_n^a$ and variance estimator $\hat\nu_n^a{}^2$ are invariant to common shifts of the testing or nuisance predictors. Suppose that Assumptions~\ref{ass_04}--\ref{ass_05} and $E\|\phi\|_{\mcH_k}^4\le C$ hold.  For the empirical reference measure, suppose that Assumption~\ref{ass:emp-kernel} holds. Then, with $E(\bX)=\mathbf{0}$, as $n,p_1\to\infty$,
\[
 T_n^a-T_{n,0}^a=O_p\bigg(\frac{u_n}{n^{3/2}}\bigg),\quad
 \hat\nu_n^a-\hat\nu_{n,0}^a=O_p\bigg(\frac{u_n}{\sqrt n}\bigg).
\]
Consequently, if $u_n/(\sqrt n\nu_n)\to0$, these differences are $o_p(\nu_n/n)$ and $o_p(\nu_n)$, respectively.
\end{lemma}

\begin{proof}
For either reference measure, let $\mathbf K$ and $\widehat{\mathbf K}$ denote the kernel matrix and residual Gram matrix from Section~\ref{sec:implementation}, respectively. For notational simplicity, throughout this proof, we write $\phi_i,\hat\psi_i$ and $\mcH_k$ for the corresponding features, fitted residuals and RKHS under either reference choice. Thus,
\[
 K_{ij}=\langle\phi_i,\phi_j\rangle_{\mcH_k},\quad
 \widehat{\mathbf K}=\mathbf P_W\mathbf K\mathbf P_W,\quad
 \widehat K_{ij}=\langle\hat\psi_i,\hat\psi_j\rangle_{\mcH_k}.
\]
Thus the quantities to be compared are
\[
 \begin{aligned}
 T_n^a&=\frac1{n(n-1)}\sum_{i\ne j}\tilde G_{ij}\widehat K_{ij},
 &T_{n,0}^a&=\frac1{n(n-1)}\sum_{i\ne j}G_{ij}\widehat K_{ij},\\
 (\hat\nu_n^a)^2&=\frac1{n(n-1)}\sum_{i\ne j}\tilde G_{ij}^{\,2}\widehat K_{ij}^{\,2},
 &(\hat\nu_{n,0}^a)^2&=\frac1{n(n-1)}\sum_{i\ne j}G_{ij}^{\,2}\widehat K_{ij}^{\,2}.
 \end{aligned}
\]

For $i\neq j$, a common shift $\bU_i\mapsto\bU_i+\ba$ changes $G_{ij}$ by $\ba^T\bU_i+\ba^T\bU_j+\|\ba\|_2^2$.
Direct calculations show that $\tilde G_{ij}$ remains unchanged. For the nuisance covariates,
\[
 (1,(\bX_{\mcA^c}-E\bX_{\mcA^c})^T)
 =(1,\bX_{\mcA^c}^T)
 \begin{pmatrix}
 1&-(E\bX_{\mcA^c})^T\\
 \mathbf0&\mathbf I_{p_2}
 \end{pmatrix}.
\]
Since the rightmost matrix is invertible, applying this transformation to every row of $\mathbb W$ preserves its column space and leaves $\mathbf P_W$ unchanged. The same argument holds for any constant nuisance shift. Then the formulas for $T_n^a$ and $(\hat\nu_n^a)^2$ establish their invariance. Moreover, the population regression space is also preserved by these nuisance shifts, which implies that $\psi$ is unchanged. Since the population regression includes an intercept, $E\psi=0$, and therefore
\[
 E\{(\bX_{\mcA}-E\bX_{\mcA})\psi\}
 =E(\bX_{\mcA}\psi)-(E\bX_{\mcA})(E\psi)
 =E(\bX_{\mcA}\psi).
\]
Thus centering preserves the population signal as well, justifying the zero-mean representation. Therefore, we set $E(\bX)=\mathbf0$ without loss of generality throughout the paper.

Since $\widehat K_{ii}=\|\hat\psi_i\|^2$, the intercept and the Cauchy--Schwarz give
\begin{equation}\label{eq:u-residual-properties}
 \sum_{j\ne i}\widehat K_{ij}=-\widehat K_{ii},\quad
 |\widehat K_{ij}|^2\le\widehat K_{ii}\widehat K_{jj}.
\end{equation}
For the fixed reference measure, $E\|\phi\|_{\mcH_k}^4\le C$ and Markov's inequality imply that $n^{-1}\sum_i\|\phi_i\|_{\mcH_k}^4=O_p(1)$. For the empirical reference measure, the same bound follows immediately from Assumption~\ref{ass:emp-kernel}, since
\[
 \|\phi_i\|_{\mcH}^2=k_n(\tY_i,\tY_i)=\rho(0)=1.
\]
By \eqref{app_eq_05} and the Cauchy--Schwarz inequality, the coefficient operator in \eqref{eq:response-fit} has Hilbert--Schmidt norm $O_p(1)$. Hence,
\[
 \frac1n\sum_i\|\hat\psi_i\|_{\mcH_k}^4 \le\frac8n\sum_i\|\phi_i\|_{\mcH_k}^4 +O_p(1)\frac1n\sum_i\|\bW_i\|_2^4 =O_p(1).
\]
Consequently, for both reference choices,
\begin{equation}\label{eq:u-diagonal-moments}
 \sum_i\widehat K_{ii}^{\,2}=\sum_i\|\hat\psi_i\|^4=O_p(n),\quad
 \sum_i\widehat K_{ii}
 \le\bigg(n\sum_i\widehat K_{ii}^{\,2}\bigg)^{1/2}=O_p(n).
\end{equation}
Next, recall $g_i=\sum_{j\ne i}\bU_i^T\bU_j$ and $g_\cdot=\sum_i g_i$. Independence and $E\bU=0$ give
\begin{align*}
 E(g_i^2)&=(n-1)u_n^2,\quad E(g_\cdot^2)=2n(n-1)u_n^2,\\
 E(g_i^4)&\le Cn^2 E(\bU^T\bSigma_U\bU)^2\le Cn^2u_n^4.
\end{align*}
The first two identities follow by expanding the sums, and only matching unordered pairs contribute. The fourth-moment bound follows from Assumption~\ref{ass_05} and Lemma~\ref{a_le_01} with $T=\bSigma_U^{1/2}$. Markov's inequality yields
\begin{equation}\label{eq:u-gram-orders}
 \sum_i g_i^2=O_p(n^2u_n^2),\quad
 \sum_i g_i^4=O_p(n^3u_n^4),\quad
 g_\cdot=O_p(nu_n).
\end{equation}

Substituting \eqref{eq:u-centered-gram} and using the row sums in \eqref{eq:u-residual-properties} give
\begin{equation*}
 T_n^a-T_{n,0}^a
 =\frac{2\sum_i g_i\widehat K_{ii}-g_\cdot\sum_i\widehat K_{ii}/(n-1)}{n(n-1)(n-2)}.
\end{equation*}
The Cauchy--Schwarz inequality and \eqref{eq:u-diagonal-moments}--\eqref{eq:u-gram-orders} give $T_n^a-T_{n,0}^a=O_p(u_n/n^{3/2})$. Similarly, $\sum_i g_i^2\widehat K_{ii}\le(\sum_i g_i^4)^{1/2}(\sum_i\widehat K_{ii}^{\,2})^{1/2}=O_p(n^2u_n^2)$. The reverse triangle inequality, \eqref{eq:u-centered-gram} and \eqref{eq:u-residual-properties} therefore give
 \begin{align*}
 (\hat\nu_n^a-\hat\nu_{n,0}^a)^2
 &\le\frac1{n(n-1)}\sum_{i\ne j}(\tilde G_{ij}-G_{ij})^2\widehat K_{ij}^{\,2}\\
 &\le\frac C{n^4}\bigg(\sum_i\widehat K_{ii}\bigg)\bigg(\sum_i g_i^2\widehat K_{ii}\bigg)+\frac{Cg_\cdot^2}{n^6}\bigg(\sum_i\widehat K_{ii}\bigg)^2=O_p(u_n^2/n).
 \end{align*}
This proves the variance bound. If $u_n/(\sqrt n\nu_n)\to0$, the two bounds immediately give the claimed asymptotic equivalence.
\end{proof}

\section{Further Details and Discussion on Implementation}\label{sec_discussion_imple}

\noindent\textbf{Equivalence to the theoretical statistics.}

Algorithm~\ref{alg:distance-profile-test} computes the statistic $T_n^e$ by \eqref{eq:emp-T} and and variance estimator $$\hat\nu_n^e{}^2=\sum_{i\ne j}\tilde G_{ij}^2\langle\hat\psi_i^e,\hat\psi_j^e\rangle_{\mcH_{k_n}}^2/\{n(n-1)\},$$
respectively. Indeed, expanding \eqref{eq:implementation-profile-distance} gives
\[
 L_{ij}=\frac1n\sum_{\ell=1}^n\{d(Y_\ell,Y_i)-d(Y_\ell,Y_j)\}^2
 =\|\tY_i-\tY_j\|_{\lambda_n}^2,
\]
which implies that  $K_{ij}=k_n(\tY_i,\tY_j)$. In terms of the symmetric projection matrix $\mathbf{P}_W$, the fitted residuals in \eqref{eq:response-fit} and their inner products satisfy
\[
 \hat\psi_i^e=\sum_{\ell=1}^n({P}_W)_{i\ell}\phi_\ell^e,
 \quad
 \langle\hat\psi_i^e,\hat\psi_j^e\rangle_{\mcH_{k_n}}=\sum_{\ell,s}({P}_W)_{i\ell}{K}_{\ell s}({P}_W)_{js}=\widehat{{K}}_{ij}.
\]
It follows that the $(i,j)$-th element of $\mathbf{H}$ is $\tilde G_{ij}\langle\hat\psi_i^e,\hat\psi_j^e\rangle_{\mcH_{k_n}}$ when $i\ne j$, and is $0$ when $i=j$. 
Therefore $\mathbf1_n^T\mathbf{H}\mathbf1_n=\sum_{i\ne j}{H}_{ij}$ and $\|\mathbf{H}\|_F^2=\sum_{i\ne j}H_{ij}^2$ verify the equivalence. The same argument with the fixed-reference kernel $k$ verifies the formulas for $T_n^f$ and $\hat\nu_n^f{}^2$.

\bigskip

\noindent\textbf{Numerical evaluation of fixed-reference integrals.}

Each computation below starts from the Gram matrix $\mathbf{C}^\lambda=(C^\lambda_{ij})_{i,j=1}^n\in\mbR^{n\times n}$ of the observed distance profiles in $L_2(\Omega,\lambda)$. For $1\le i,j\le n$, its entries and the squared profile distances satisfy
\begin{equation}\label{eq:implementation-profile-inner-product}
 C^\lambda_{ij}=\int_\Omega d(u,Y_i)d(u,Y_j)\dd\lambda(u),
 \quad L^\lambda_{ij}=C^\lambda_{ii}+C^\lambda_{jj}-2C^\lambda_{ij}.
\end{equation}
Numerical quadrature approximates an integral by a weighted sum. Let $r_1,\dots,r_m\in\Omega$ and $a_1,\dots,a_m$ be the points and nonnegative weights of a rule for $\lambda$, with $\sum_{\ell=1}^m a_\ell=\lambda(\Omega)$. Define $\mathbf{E}\in\mbR^{m\times n}$ by $E_{\ell i}=d(r_\ell,Y_i)$ for $1\le\ell\le m$ and $1\le i\le n$, with rows indexing reference points and columns indexing observed responses. Then
\[
 \mathbf{C}^\lambda\approx\mathbf{E}^T\diag(a_1,\dots,a_m)\mathbf{E}.
\]
Here $\diag(a_1,\dots,a_m)$ is the $m\times m$ diagonal weight matrix. Equality holds for $\lambda=\sum_{\ell=1}^m a_\ell\delta_{r_\ell}$. For spherical quadrature rules, see \cite[Chapter~5]{atkinson2012spherical}.

For geodesic distance $d(u,y)=\arccos(u^Ty)$ on $\mathbb S^2$ with normalized surface measure $\lambda_U$, the Legendre expansion of $\arccos$ and spherical-harmonic orthogonality \citep[Chapter~2]{atkinson2012spherical} instead give
\[
 C^{\lambda_U}_{ij}=\frac{\pi^2}{4}+\sum_{r=0}^\infty w_r P_{2r+1}(Y_i^TY_j),
 \quad
 w_r=\frac{\pi^2(4r+3)}{64(r+1)^4}
 \bigg\{4^{-r}\binom{2r}{r}\bigg\}^4.
\]
Here $P_\ell$ is the degree-$\ell$ Legendre polynomial normalized by $P_\ell(1)=1$, and $r=0,1,\dots$. Substituting the expansion into \eqref{eq:implementation-profile-inner-product} and simplifying the diagonal terms by $P_\ell(1)=1$ gives
\begin{equation}\label{eq:sphere-harmonic-distance}
 L^{\lambda_U}_{ij}=2\sum_{r=0}^\infty w_r\{1-P_{2r+1}(Y_i^TY_j)\}.
\end{equation}
An approximation for the infinite series retains finitely many harmonic terms, whereas quadrature uses finitely many integration points. Since $|P_\ell(t)|\le1$ on $[-1,1]$, retaining $r=0,\dots,J-1$ for an integer $J\ge1$ underestimates every $L^{\lambda_U}_{ij}$ by at most
\[
 4\sum_{r=J}^\infty w_r
 =4\bigg\{\frac{\pi^2}{4}-2-\sum_{r=0}^{J-1}w_r\bigg\}.
\]

\bigskip
\noindent\textbf{Monte Carlo calculation.}

For a probability measure $\lambda$, we first draw $y_1,\dots,y_m$ independently from $\lambda$ and independently of the data. Form $\mathbf{E}\in\mbR^{m\times n}$ with $E_{\ell i}=d(y_\ell,Y_i)$ for $1\le\ell\le m$, $1\le i\le n$, using the same draws for all pairs. 
Then we compute the $n\times n$ matrices $\mathbf{C}^{(m)}=(C^{(m)}_{ij})_{i,j=1}^n$ and $\mathbf{L}^{(m)}=(L^{(m)}_{ij})_{i,j=1}^n$ by
\[
 \mathbf{C}^{(m)}=\frac1m\mathbf{E}^T\mathbf{E},\quad
 L^{(m)}_{ij}=C^{(m)}_{ii}+C^{(m)}_{jj}-2C^{(m)}_{ij}.
\]
It follows that $\mathbf{K}=(\rho(L^{(m)}_{ij}))_{i,j=1}^n$. Steps~2--4 of Algorithm~\ref{alg:distance-profile-test} then yield approximations to $T_n^f$ and $\hat\nu_n^f{}^2$.

\bigskip
\noindent\textbf{Computational Complexity.}

Let $c_d$ denote the cost of evaluating $d$ once. Under $\lambda_n$, constructing $\mathbf D$ requires $n(n-1)/2$ distinct pairwise distances, and forming $\mathbf D^T\mathbf D$ in \eqref{eq:implementation-profile-distance} takes $O(n^3)$ operations. Thus, computing the squared profile distances costs $O(n^2c_d+n^3)$, compared with $O(mnc_d+mn^2)$ for quadrature or Monte Carlo integration with $m$ reference points. The remaining steps, including QR residualization and formation of $\mathbb U\mathbb U^T$, cost $O(n^2(q+p_1))$ in all cases. Since $q<n$, Algorithm~\ref{alg:distance-profile-test} takes $O(n^2(c_d+n+p_1))$ time and $O(n^2)$ working space.

In Simulation~4, the empirical reference measure has only $n\in\{50,100,150\}$ reference points, compared with $4096$ grid points for each non-uniform reference. This reduces both the number of distance evaluations and the length of the vectors in each inner product. For $\lambda_U$, the $O(Jn^2)$ cost of \eqref{eq:sphere-harmonic-distance} hides a substantial constant factor. With $J=128$, each pair requires $254$ successive Legendre recurrence steps, each involving several multiplications, a subtraction and a division. Under $\lambda_n$, a single optimized matrix multiplication computes all inner products in $\mathbf D^T\mathbf D$ once the geodesic distances are available.

\section{Additional Numerical Studies}\label{sec:supplementary-simulations}
\subsection{Symmetric Positive Definite Matrix}\label{sec_simu_spd}
We consider random objects taking values in the space of $5\times5$ symmetric positive semidefinite matrices, equipped with the Frobenius metric $d_F(Y,Y')=\|Y-Y'\|_F$.
Let $\mathbf I_5$ be the identity matrix and $\mathbf B=(\mathbbm{1}(r<s))_{r,s=1}^5$. Given $\bX_i$, independently generate
\begin{equation}\label{eq:sim5-spd-noise}
    \eta_i|\bX_i\sim N(\mu_i,0.1^2),\quad
    \sigma_i|\bX_i\sim\operatorname{Gamma}(10,0.1).
\end{equation}
Set $\mathbf A_i=(\eta_i+\sigma_i)\mathbf I_5+\sigma_i\mathbf B$ and $Y_i=\mathbf A_i^T\mathbf A_i$. Since $\mathbf A_i$ is upper triangular with nonzero diagonal entries almost surely, $Y_i$ is positive definite almost surely.

\noindent\textbf{Simulation 5 (Interaction Effects).}
Generate $\bX_i\sim N_p(0,\mathbf I_p)$ independently, with $\mcA^c=\{1,2,3\}$ and the same $(n,p_1)$ pairs as in Simulation~1. Suppose the parameters in \eqref{eq:sim5-spd-noise} depend on the covariates through
\[
 \mu_i=1+0.5X_{i1}+X_{i2}+2\sum_{j=1}^{p_1/2}\beta_j(X_{i,2j+2}+X_{i,2j+3}+X_{i,2j+2}X_{i,2j+3}).
\]
The coefficient vector is $\boldsymbol\beta=(\beta_1,\ldots,\beta_{p_1/2})^T$, with $\|\boldsymbol\beta\|_2\in\{0,0.5,1,1.5,2\}$. We use the same sparse and non-sparse coefficient rule as in Simulation~1, with $p_1$ replaced by $p_1/2$. We compare the proposed test with IFR of \cite{Song2026IFR} and DPE of \cite{tan2026distance}. The other settings remain the same as Simulation~1. 

Table~\ref{tab:simulation5-size-power} reports the empirical size and power based on $500$ repetitions. The proposed test maintains empirical size close to the nominal level and achieves higher power than IFR and DPE. IFR exhibits limited power especially for larger $p_1$, whereas DPE is conservative and has almost no power when $p_1=80$ or $400$.
Unlike the patterns observed in Simulations~1--3, power is not monotone in $\|\boldsymbol\beta\|_2$. Under both the sparse and non-sparse configurations, the proposed test attains its highest power at a coefficient norm of $0.5$ or $1$, with power declining at larger norms. These results imply that testing predictor significance in the presence of interaction effects remains challenging, even with relatively large coefficients.

\begin{table}[!htbp]
\centering
\caption{Empirical size and power in Simulation~5.}
\label{tab:simulation5-size-power}
\small
\setlength{\tabcolsep}{9pt}
\renewcommand{\arraystretch}{1}
\begin{tabular}{cc*{6}{c}}
\toprule
\multirow{2}{*}{$(n,p_1)$} & \multirow{2}{*}{$\|\boldsymbol\beta\|_2$} & \multicolumn{3}{c}{Non-sparse} & \multicolumn{3}{c}{Sparse} \\
\cmidrule(lr){3-5}\cmidrule(l){6-8}
 & & Ours & IFR & DPE & Ours & IFR & DPE \\
\midrule
\multirow{5}{*}{$(50,20)$} & $0.0$ & .058 & .044 & .008 & .058 & .044 & .008 \\
 & $0.5$ & .542 & .112 & .108 & .542 & .112 & .108 \\
 & $1.0$ & .500 & .110 & .100 & .500 & .110 & .100 \\
 & $1.5$ & .298 & .112 & .052 & .298 & .112 & .052 \\
 & $2.0$ & .206 & .092 & .060 & .206 & .092 & .060 \\
\midrule
\multirow{5}{*}{$(100,80)$} & $0.0$ & .054 & .050 & .002 & .054 & .050 & .002 \\
 & $0.5$ & .512 & .058 & .002 & .548 & .076 & .000 \\
 & $1.0$ & .460 & .048 & .000 & .548 & .084 & .006 \\
 & $1.5$ & .230 & .060 & .000 & .326 & .064 & .002 \\
 & $2.0$ & .166 & .054 & .000 & .198 & .066 & .006 \\
\midrule
\multirow{5}{*}{$(150,400)$} & $0.0$ & .050 & .038 & .000 & .050 & .038 & .000 \\
 & $0.5$ & .326 & .042 & .000 & .352 & .072 & .000 \\
 & $1.0$ & .284 & .058 & .000 & .354 & .064 & .000 \\
 & $1.5$ & .198 & .046 & .000 & .228 & .070 & .000 \\
 & $2.0$ & .122 & .040 & .000 & .152 & .060 & .000 \\
\bottomrule
\end{tabular}
\end{table}

\subsection{Local Power on the Two-dimensional Sphere}\label{sec:sim6}
We illustrate Theorem~\ref{th:emp-local} by comparing the proposed test based on $\lambda_n$ with its oracle counterpart based on $P_Y$. On the sphere equipped with the geodesic distance of Example~\ref{ex:03}, we specify a model for which $P_Y$ is known at every signal strength.

\noindent\textbf{Simulation 6 (Empirical and Oracle Reference Measures).}
For each observation, generate
\begin{equation}\label{eq:sim6-model}
 V_i=\big(r_nX_{i1}+\sqrt{1-r_n^2}\,\varepsilon_{i1},\varepsilon_{i2},\varepsilon_{i3}\big)^T, \quad Y_i=V_i/\|V_i\|_2,\quad 
\end{equation}
where $r_n=cp^{1/4}/\sqrt n$, $\bX_i\sim N_p(0,\mathbf I_p)$ and $\varepsilon_i\sim N_3(0,\mathbf I_3)$ are jointly independent, $i=1,\ldots,n$. We take $(n,p_1)\in\{(50,20),(100,80),(150,400)\}$ with $\mcA^c=\varnothing$. Here $p=p_1$ and $c\in\{0,0.25,\dots,2.5\}$, with $c=0$ under the null hypothesis. Since $V_i\sim N_3(0,\mathbf I_3)$ for every $c$, the oracle reference $P_Y$ is the normalized uniform surface measure $\lambda_U$ under both the null and the alternatives.

For both tests, we set the Gaussian kernel bandwidth so that $2h^2=\pi^2/2-4$. For the oracle, we evaluate the first $128$ terms of \eqref{eq:sphere-harmonic-distance} on an equally spaced grid of $2^{17}+1$ inner products in $[-1,1]$ and interpolate linearly between grid points

\begin{figure}[!htbp]
    \centering
    \includegraphics[width=0.95\linewidth]{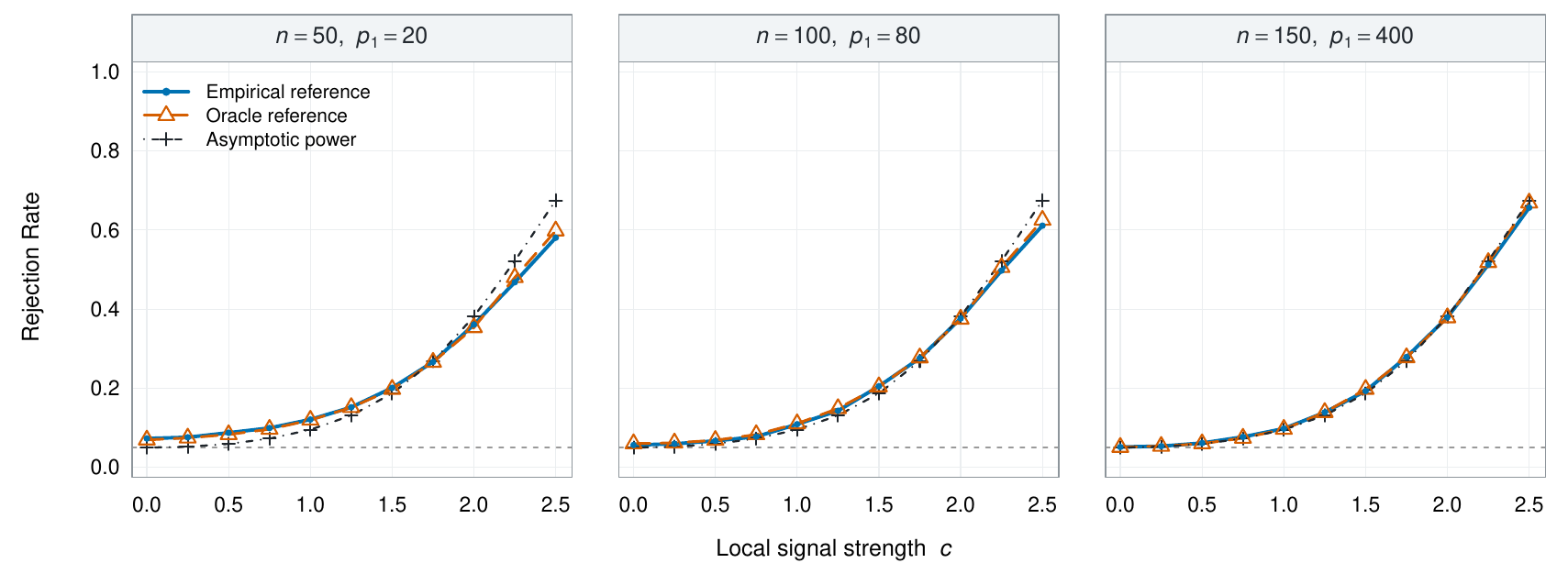}
    \caption{Empirical size and power in Simulation~6. The black dash-dotted line gives the common asymptotic power in \eqref{eq:sim6-power}. The horizontal dashed line marks the nominal level of $0.05$.}
    \label{fig:sim6-power}
\end{figure}

Figure~\ref{fig:sim6-power} compares rejection rates for the empirical and oracle tests, with reference measures $\lambda_n$ and $P_Y$, respectively. Each rate is estimated from $2000$ replications. The figure also shows the theoretical power in \eqref{eq:sim6-power}.. As $n$ and $p_1$ increase, both power curves follow the common limiting power curve in \eqref{eq:sim6-power} more closely. In the largest design, all three curves nearly coincide.

\vspace{2cm}

\noindent\textbf{Derivation of the asymptotic power.}\\
To evaluate \eqref{eq_12}, we need $\|E(\bX\psi)\|_{\mathcal K_n}^2$ and $\nu_n^2$. Since $\mcA^c=\varnothing$, $\bU_i=\bX_i$ and $\psi_i=\phi_i-\mu_\phi$. For two independent observations, the population kernel $k(\tY_1,\tY_2)$ depends only on $Y_1^TY_2$ by \eqref{eq:sphere-harmonic-distance}. By rotational symmetry, $(Y_1^TY_2)$ is uniform on $[-1,1]$ conditional on either response. Thus conditioning on either response leaves the kernel mean unchanged, and
\[
 \langle\psi_1,\psi_2\rangle_{\mcH_k} =k(\tY_1,\tY_2)-E\{k(\tY_1,\tY_2)\}.
\]

Only $X_{i1}$ contributes to the mean score, since the other coordinates are centered and independent of $Y_i$. By \eqref{eq:sim6-model}, $(X_{i1}|V_i)\sim N(r_nV_{i1},1-r_n^2)$, where $V_{i1}$ denotes the first coordinate of $V_i$. It follows that $E(X_{i1}| V_i)=r_nV_{i1}$ and $E(X_{i1}^2| V_i)=1-r_n^2+r_n^2V_{i1}^2$. Let $Y_{i1}$ denote the first coordinate of $Y_i$. Since $\|V_i\|_2$ and $Y_i$ are independent, we obtain
\begin{align*}
 E(X_{i1}| Y_i)
 &=r_n Y_{i1}E\|V_i\|_2
 =r_n\sqrt{8/\pi}\,Y_{i1},\\
 E(X_{i1}^2| Y_i)
 &=1-r_n^2+r_n^2Y_{i1}^2 E\|V_i\|_2^2
 =1-r_n^2+3r_n^2Y_{i1}^2,
\end{align*}
where $E\|V_i\|_2=\sqrt{8/\pi}$ and $E\|V_i\|_2^2=3$ follow from $\|V_i\|_2\sim\chi_3$.
Conditioning on $Y_1,Y_2$ then gives
\begin{align*}
 \|E(\bX\psi)\|_{\mathcal K_n}^2
 =E\{X_{11}X_{21}k(\tY_1,\tY_2)\}=\frac{8r_n^2}{\pi}E\{Y_{11}Y_{21}k(\tY_1,\tY_2)\}=\frac{8r_n^2}{3\pi}E\{(Y_1^TY_2)k(\tY_1,\tY_2)\},
\end{align*}
where the last equality follows by symmetry of the three coordinates.

For the variance, conditioning on $(X_{11},X_{21},Y_1,Y_2)$, the conditional expectation of  $\sum_{j=2}^p X_{1j}X_{2j}$ is $0$ and conditional variance is $p-1$. Expanding $(\bX_1^T\bX_2)^2$ therefore gives
\begin{align*}
 \nu_n^2
 &=E\{(\bX_1^T\bX_2)^2\langle\psi_1,\psi_2\rangle_{\mcH_k}^2\}\\
 &=(p-1)\Var\{k(\tY_1,\tY_2)\}
   +E\{X_{11}^2X_{21}^2\langle\psi_1,\psi_2\rangle_{\mcH_k}^2\}\\
 &=p\Var\{k(\tY_1,\tY_2)\}+O(1),
\end{align*}
where the last equality uses that the kernel is bounded and $E(X_{11}^2X_{21}^2)=1$. It then holds that $\nu_n\asymp\sqrt p$. 

Next, we verify the conditions in Theorems~\ref{th_01}--\ref{th:emp-local}. 
Thus $r_n^2=c^2\sqrt p/n$ gives \eqref{eq:emp-local} for fixed $c$, and $\|\bSigma_U\|_{\mathrm{op}}=1=o(\nu_n)$.
Since $X_{i2},\ldots,X_{ip}$ are independent standard normal variables and are independent of $(X_{i1},Y_i)$, we have
\[
 E(\bX_i\bX_i^T| Y_i)
 =\operatorname{diag}(1-r_n^2+3r_n^2Y_{i1}^2,1,\ldots,1)
 \preceq 3\mathbf I_p,
\]
where the inequality follows from $Y_{i1}^2\leq 1$ and $r_n^2\leq 1$. Since $\psi_i$ is a bounded function of $Y_i$, conditioning on $Y_i$ gives $\|\mathcal V_n\|_{\mathrm{op}}=O(1)$ and hence $\tr(\mathcal V_n^4)\leq\|\mathcal V_n\|_{\mathrm{op}}^2\nu_n^2=o(\nu_n^4)$. The mixed fourth moment in Assumption~\ref{ass_06} holds by $E\{(\bX_1^T\bX_2)^4\}=3p(p+2)=o(n\nu_n^4)$. Since $\bW_i=1$ and $E(\bX_i)=0$, the ratio in \eqref{eq:response-fitting-condition} is $p/(n\nu_n^2)=O(1/n)$.

By Theorems~\ref{th_01}--\ref{th:emp-local}, \eqref{eq_12} applies to both tests. Substituting the two expressions above into \eqref{eq_12} and taking the limit as $\sqrt{n(n-1)}r_n^2/\sqrt p\to c^2$ gives the common asymptotic power at significance level $0.05$, 
\begin{equation}\label{eq:sim6-power}
 1-\Phi\bigg(z_{0.95}-
 \frac{8c^2 E\{(Y_1^TY_2)k(\tY_1,\tY_2)\}}
 {3\pi\sqrt{2\Var\{k(\tY_1,\tY_2)\}}}\bigg)
 \approx 1-\Phi\big(z_{0.95}-0.335684c^2\big),
\end{equation}
where the approximation follows from numerical integration over the uniform distribution of $Y_1^TY_2$, with the kernel evaluated via \eqref{eq:sphere-harmonic-distance}.

\subsection{Changes in Dispersion with a Constant Conditional \fr Mean}\label{sec:sim7}

We examine whether the test detects changes in the conditional distribution of a matrix response when its conditional \fr mean \citep{petersen2019frechet} is constant. As in Simulation~5, the responses are $5\times5$ symmetric positive definite matrices equipped with the Frobenius metric.

\noindent\textbf{Simulation 7 (Scale Effects).}
Generate $\bX_i\sim N_p(\mathbf 0,\bI_p)$ independently, with $\mcA^c=\{1,2,3\}$ and $\bU_i=(X_{i4},\ldots,X_{ip})^T$. Independently of the covariates, generate independent $5\times5$ matrices $\mathbf G_i$ with independent standard normal entries. Set
\begin{equation}\label{eq:sim7-model}
 s_i=0.5+0.45\tanh(0.25X_{i1}+\bbeta^T\bU_i),\quad
 Y_i=(1-s_i)\bI_5+s_i\mathbf S_i,\quad
 \mathbf S_i=\mathbf G_i^T\mathbf G_i/5.
\end{equation}
Since $0.05<s_i<0.95$ and $\mathbf S_i$ is positive semidefinite, $Y_i$ is positive definite. 
For the space of symmetric positive semidefinite matrices equipped with the Frobenius metric, the conditional \fr mean equals the conditional matrix expectation. Direct calculations give that 
\[
 E(Y_i|\bX_i)=E(Y_i|\bX_{i,\mcA^c})=\bI_5,\quad
 E\{\|Y_i-\bI_5\|_F^2|\bX_i\}=6s_i^2,
\]
where the second identity follows because the diagonal and off-diagonal entries of $\mathbf S_i$ have variances $2/5$ and $1/5$, respectively. When $\bbeta=\mathbf 0$, the conditional distribution depends only on $X_{i1}$. For every $\bbeta\ne\mathbf 0$, the conditional \fr variance \citep{petersen2019frechet} varies with $\bbeta^T\bU_i$ at fixed $X_{i1}$, so the distributional null in \eqref{eq_02} fails while the \fr mean remains unchanged.

As in Simulation~1, we vary the signal strength over $\|\bbeta\|_2\in\{0,0.5,1,1.5,2\}$ and retain the same $(n,p_1)$ pairs and sparse and non-sparse coefficient vectors. Table~\ref{tab:simulation7-size-power} reports rejection rates for the proposed test, IFR, and DPE based on $500$ replications per setting at the nominal level of $0.05$. 
The proposed test detects changes in conditional dispersion under both sparse and non-sparse alternatives. Its empirical power exceeds $0.90$ for $\|\bbeta\|_2\geq 1$ in all three designs. IFR fails to detect these changes since the conditional \fr mean remains equal to $\bI_5$ even when $\bbeta\ne\mathbf 0$, and its rejection rates remain near $0.05$ with no systematic increase as the signal strengthens. DPE is conservative under the null and loses power in higher dimensions. Even at the strongest signal ($\|\bbeta\|_2=2$), its empirical power falls from $0.408$ at $(n,p_1)=(50,20)$ to at most $0.108$ at $(100,80)$, and it never rejects at $(150,400)$ in any of the simulated settings.

\begin{table}[!htbp]
\centering
\caption{Empirical rejection rates in Simulation~7 (scale effects).}
\label{tab:simulation7-size-power}
\small
\setlength{\tabcolsep}{9pt}
\renewcommand{\arraystretch}{1}
\begin{tabular}{cc*{6}{c}}
\toprule
\multirow{2}{*}{$(n,p_1)$} & \multirow{2}{*}{$\|\boldsymbol\beta\|_2$} & \multicolumn{3}{c}{Non-sparse} & \multicolumn{3}{c}{Sparse} \\
\cmidrule(lr){3-5}\cmidrule(l){6-8}
 & & Ours & IFR & DPE & Ours & IFR & DPE \\
\midrule
\multirow{5}{*}{$(50,20)$} & $0.0$ & .068 & .074 & .006 & .068 & .074 & .006 \\
 & $0.5$ & .878 & .046 & .146 & .894 & .054 & .150 \\
 & $1.0$ & .974 & .050 & .328 & .978 & .068 & .316 \\
 & $1.5$ & .984 & .054 & .374 & .992 & .052 & .388 \\
 & $2.0$ & .986 & .064 & .408 & .994 & .076 & .408 \\
\midrule
\multirow{5}{*}{$(100,80)$} & $0.0$ & .044 & .052 & .000 & .044 & .052 & .000 \\
 & $0.5$ & .918 & .046 & .002 & .934 & .044 & .004 \\
 & $1.0$ & .990 & .054 & .048 & .994 & .046 & .034 \\
 & $1.5$ & .994 & .040 & .084 & .996 & .050 & .084 \\
 & $2.0$ & .996 & .046 & .100 & .994 & .054 & .108 \\
\midrule
\multirow{5}{*}{$(150,400)$} & $0.0$ & .042 & .052 & .000 & .042 & .052 & .000 \\
 & $0.5$ & .756 & .068 & .000 & .728 & .054 & .000 \\
 & $1.0$ & .908 & .070 & .000 & .920 & .064 & .000 \\
 & $1.5$ & .930 & .062 & .000 & .950 & .038 & .000 \\
 & $2.0$ & .930 & .072 & .000 & .950 & .046 & .000 \\
\bottomrule
\end{tabular}
\end{table}

\subsection{Bandwidth Sensitivity with the Gaussian Kernel}\label{sec:supp-gaussian-bandwidth}
We first examine the effect of the Gaussian bandwidth on the empirical size and power of the proposed test in Simulations~1--5. For the empirical reference measure $\lambda_n$ and Gaussian kernel $K_{ij}=\exp\{-L_{ij}/(2h^2)\}$, we vary the bandwidth according to $h=ch_0$, where $h_0=\{\operatorname{median}_{i<j}(L_{ij})/2\}^{1/2}$ is the bandwidth used in Section~\ref{sec_simu} and $c\in\{0.25,0.5,0.75,1,1.5,2,3,4\}$.

\begin{figure}[!htbp]
    \centering
    \includegraphics[width=0.9\linewidth]{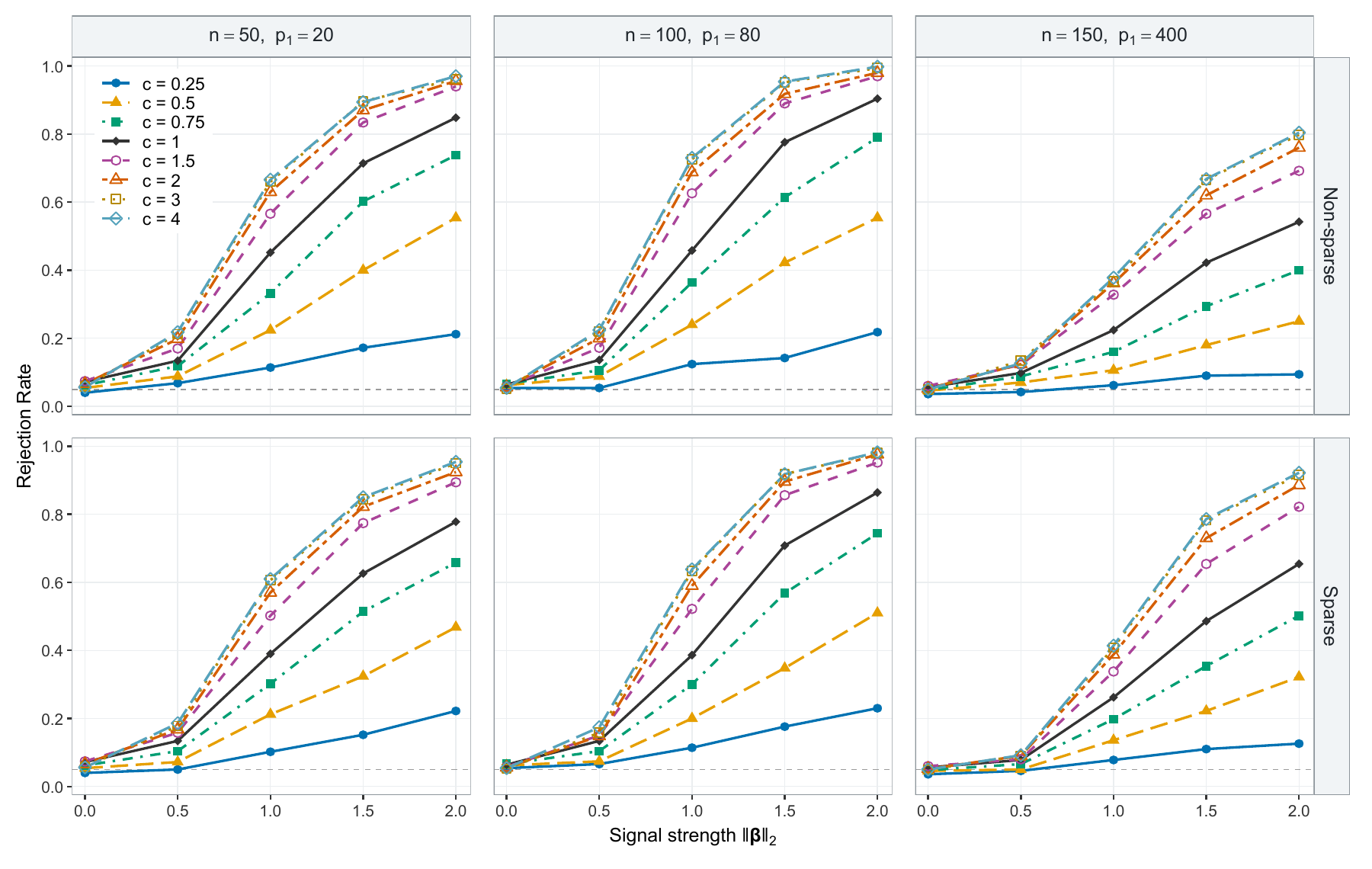}
    \caption{Gaussian bandwidth sensitivity in Simulation~1 with normal covariates.}
    \label{fig:supp-g1-s1-normal}
\end{figure}

\begin{figure}[!htbp]
    \centering
    \includegraphics[width=0.9\linewidth]{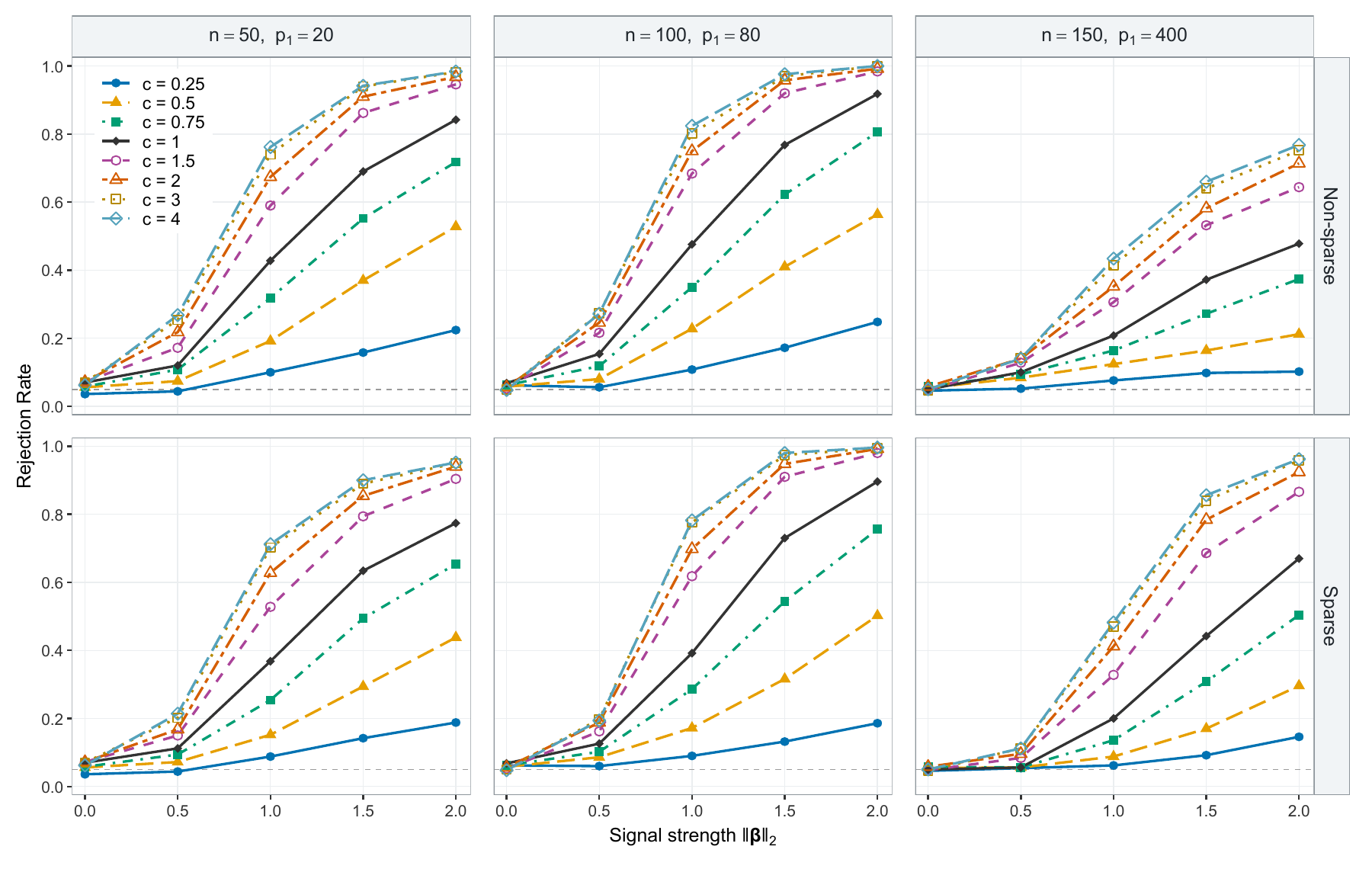}
    \caption{Gaussian bandwidth sensitivity in Simulation~1 with uniform covariates.}
    \label{fig:supp-g1-s1-uniform}
\end{figure}

\begin{figure}[!htbp]
    \centering
    \includegraphics[width=0.9\linewidth]{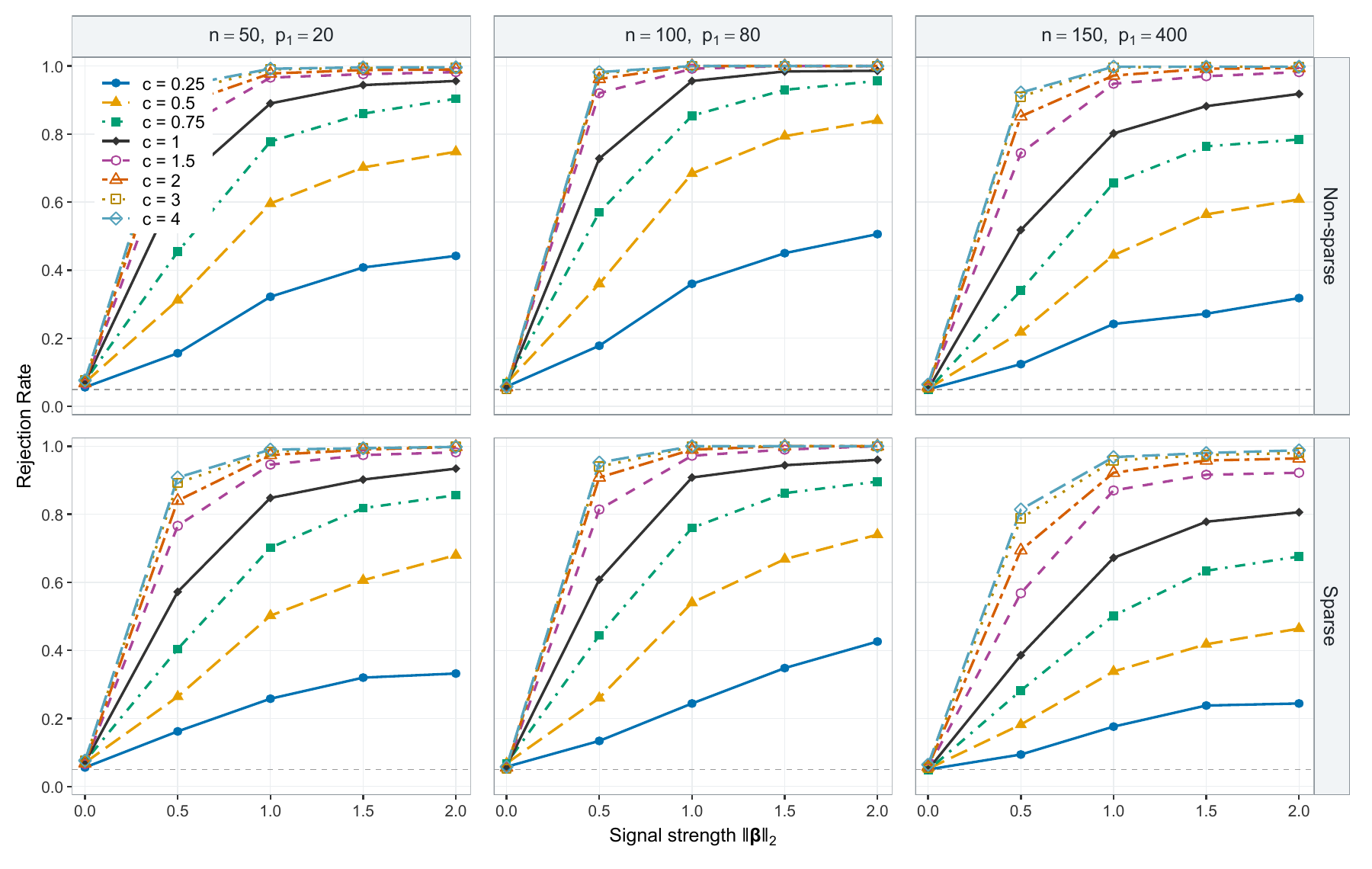}
    \caption{Gaussian bandwidth sensitivity in Simulation~2 with normal covariates.}
    \label{fig:supp-g1-s2-normal}
\end{figure}

\begin{figure}[!htbp]
    \centering
    \includegraphics[width=0.9\linewidth]{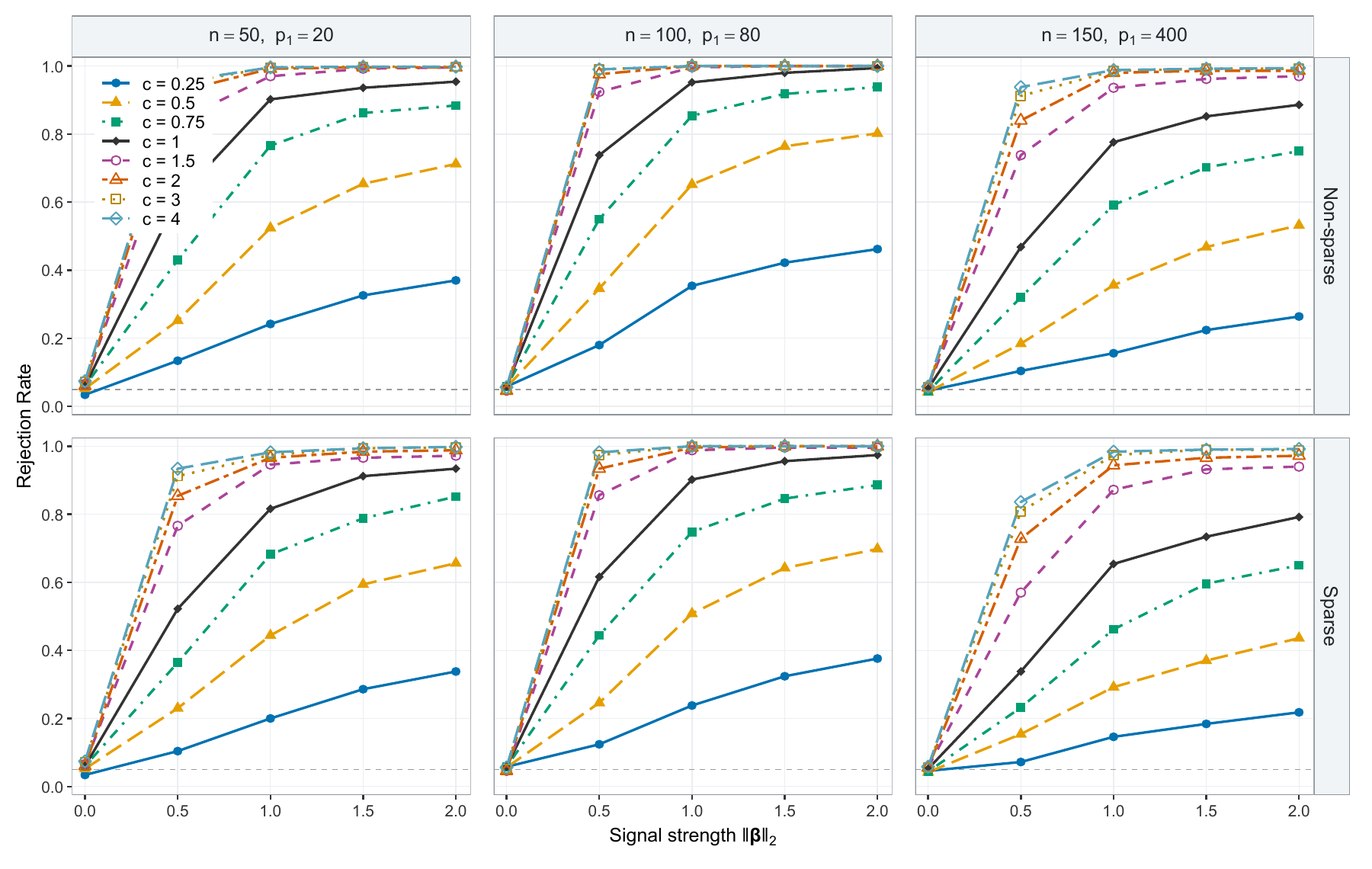}
    \caption{Gaussian bandwidth sensitivity in Simulation~2 with uniform covariates.}
    \label{fig:supp-g1-s2-uniform}
\end{figure}

\begin{figure}[!htbp]
    \centering
    \includegraphics[width=0.9\linewidth]{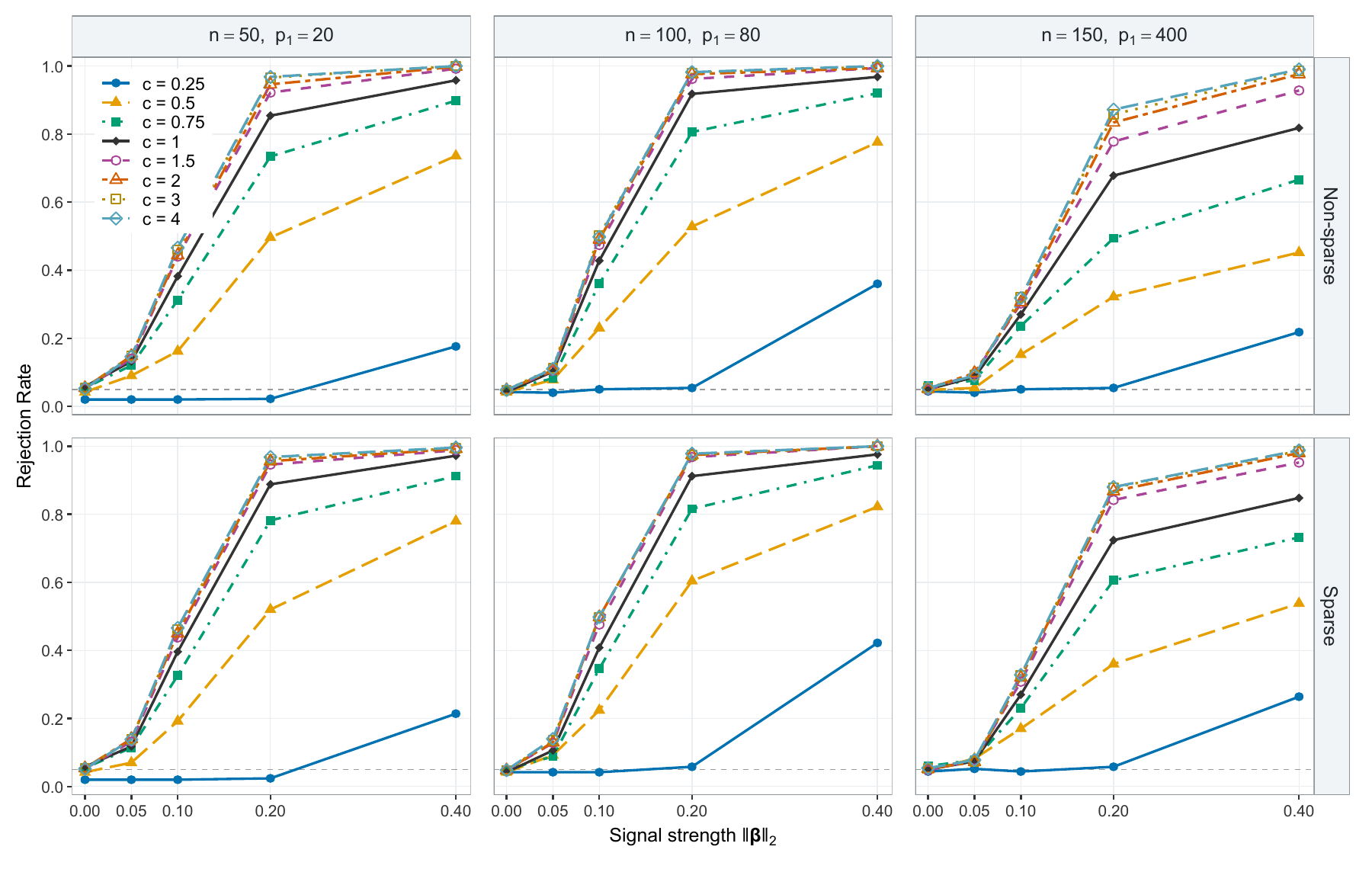}
    \caption{Gaussian bandwidth sensitivity in Simulation~3 with Bernoulli covariates.}
    \label{fig:supp-g1-s3-bernoulli}
\end{figure}

\begin{figure}[!htbp]
    \centering
    \includegraphics[width=0.9\linewidth]{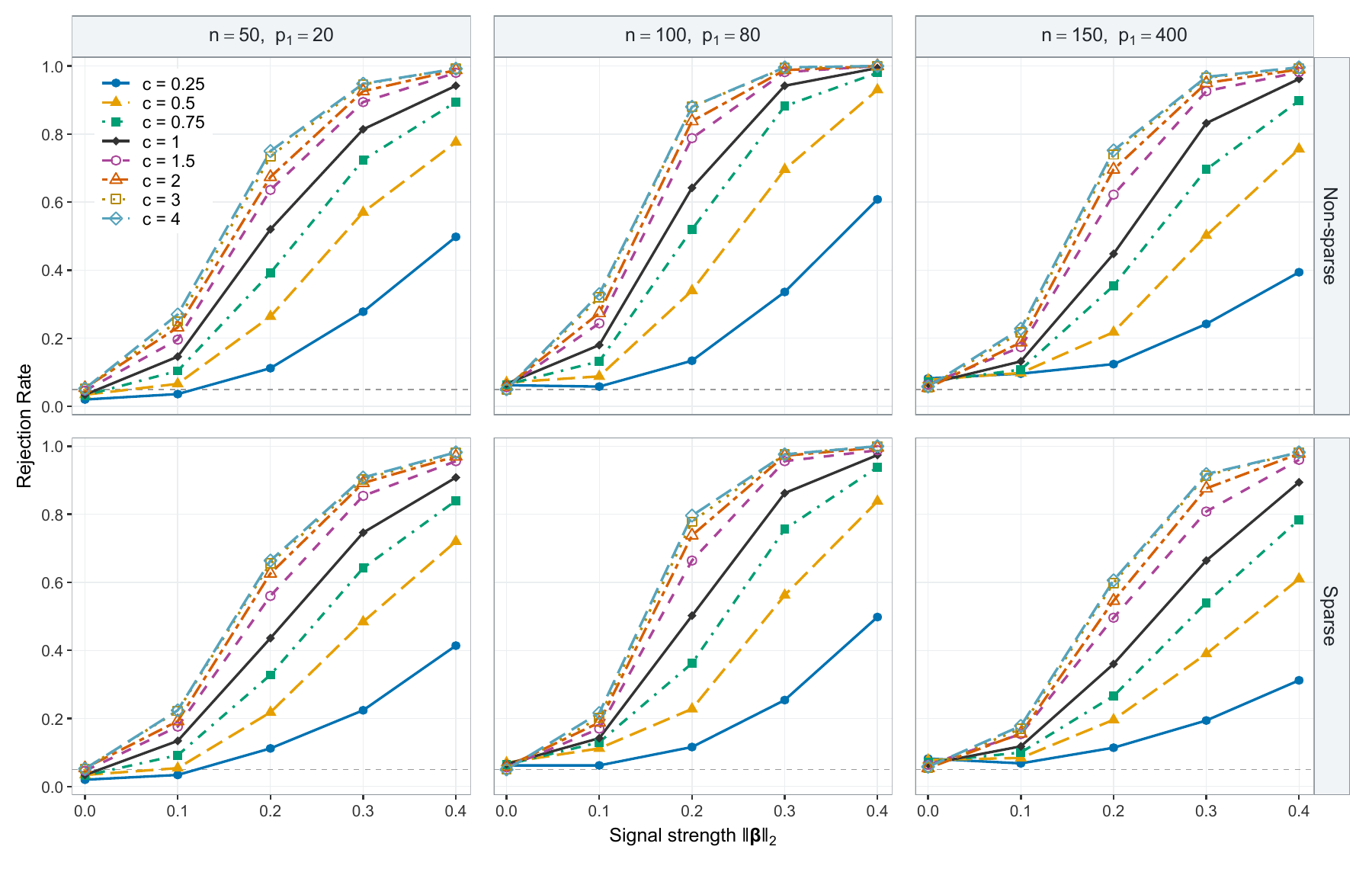}
    \caption{Gaussian bandwidth sensitivity in Simulation~4 with normal covariates.}
    \label{fig:supp-g1-s4-normal}
\end{figure}

\begin{figure}[!htbp]
    \centering
    \includegraphics[width=0.9\linewidth]{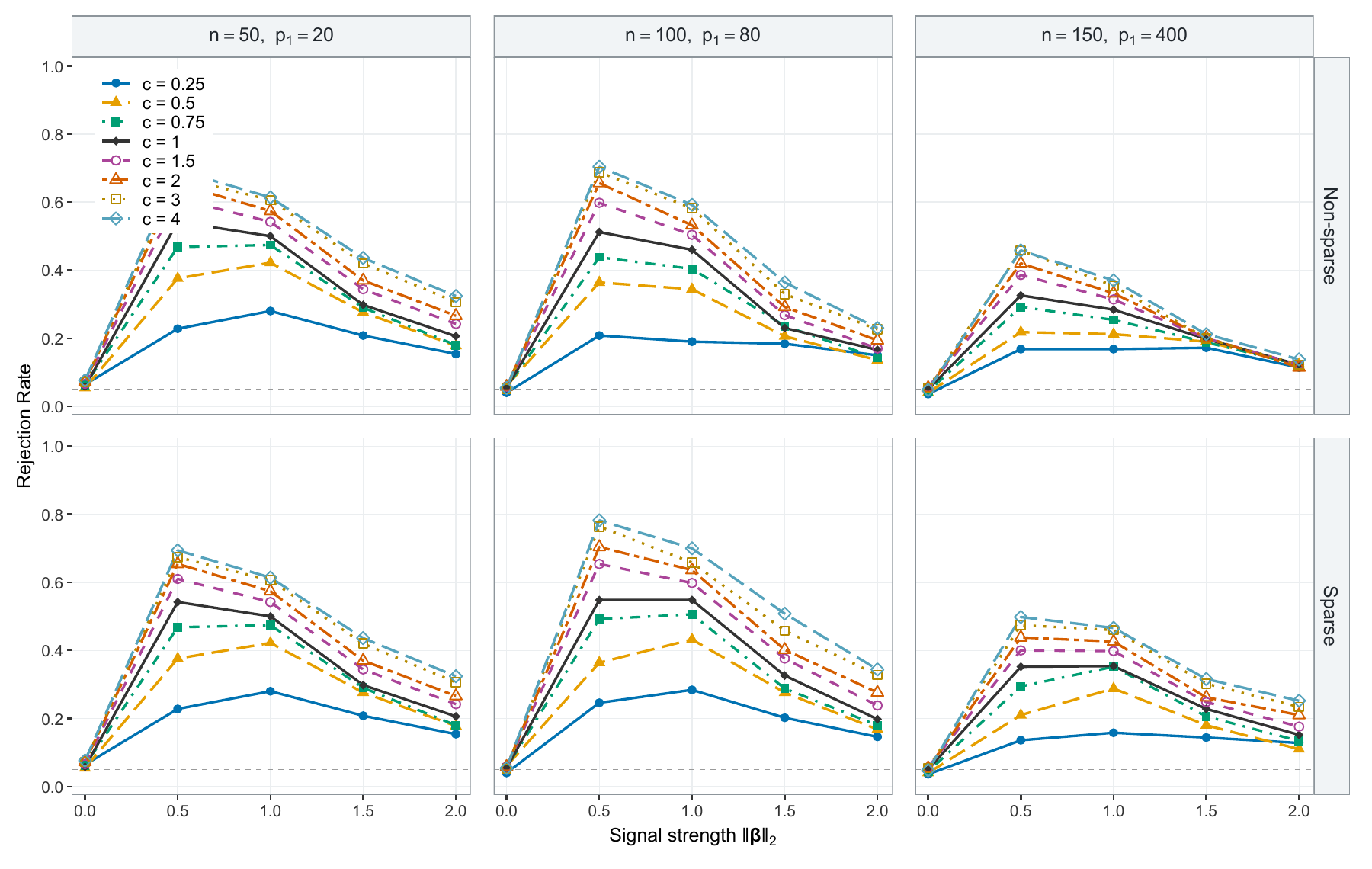}
    \caption{Gaussian bandwidth sensitivity in Simulation~5 with normal covariates.}
    \label{fig:supp-g1-s5-normal}
\end{figure}

In this and the next two subsections, we report rejection rates based on $500$ replications. The rejection rate at $\|\bbeta\|_2=0$ gives the empirical size, and the horizontal dashed line marks the nominal level of $0.05$.
Figures~\ref{fig:supp-g1-s1-normal}--\ref{fig:supp-g1-s5-normal} show that the empirical size remains close to the nominal level over a wide range of bandwidths. Under both sparse and non-sparse alternatives, a bandwidth well below $h_0$ can substantially reduce power. Increasing the bandwidth beyond $h_0$ generally improves power, although the gains diminish as the bandwidth increases.

\subsection{Kernel and Bandwidth Comparisons}\label{sec:supp-kernel-bandwidth}
We next compare the Gaussian, Laplace, and rational quadratic (RQ) kernels under $\lambda_n$, with bandwidth $h=c h_0$ and $c\in\{0.5,1,2\}$. For the Gaussian and RQ kernels, we set $h_0=\{\operatorname{median}_{i<j}(L_{ij})/2\}^{1/2}$, whereas for the Laplace kernel, we set $h_0=\operatorname{median}_{i<j}\sqrt{L_{ij}}$.
In terms of the squared profile distance $L_{ij}$, the latter two kernels are $\exp\{-\sqrt{L_{ij}}/h\}$ and $\{1+L_{ij}/(2h^2)\}^{-1}$, respectively. We include the Laplace kernel for comparison only, as it fails the Lipschitz condition in Assumption~\ref{ass:emp-kernel} at zero.

\begin{figure}[!htbp]
    \centering
    \includegraphics[width=0.9\linewidth]{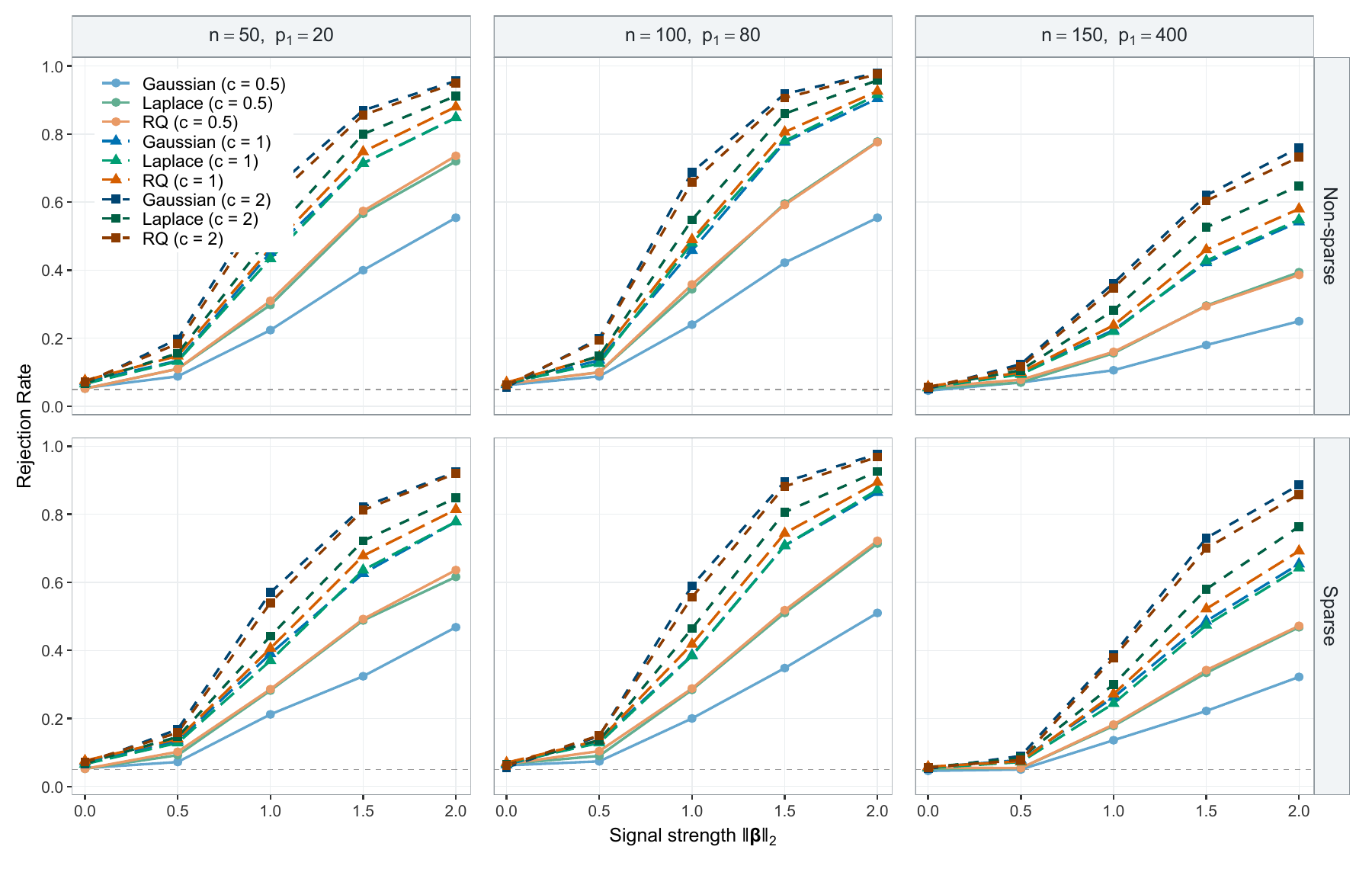}
    \caption{Kernel and bandwidth comparison in Simulation~1 with normal covariates.}
    \label{fig:supp-g2-s1-normal}
\end{figure}

\begin{figure}[!htbp]
    \centering
    \includegraphics[width=0.9\linewidth]{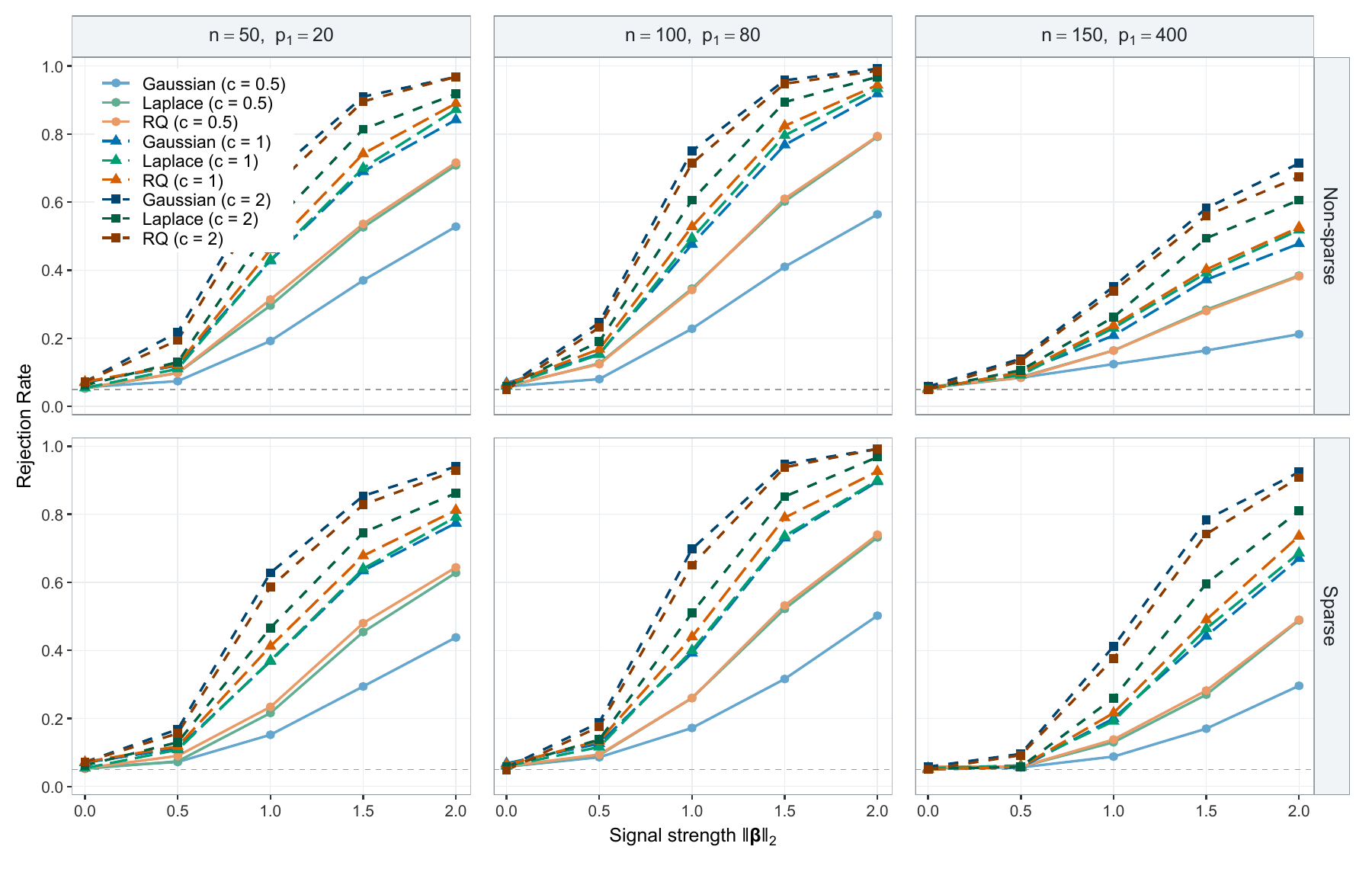}
    \caption{Kernel and bandwidth comparison in Simulation~1 with uniform covariates.}
    \label{fig:supp-g2-s1-uniform}
\end{figure}

\begin{figure}[!htbp]
    \centering
    \includegraphics[width=0.9\linewidth]{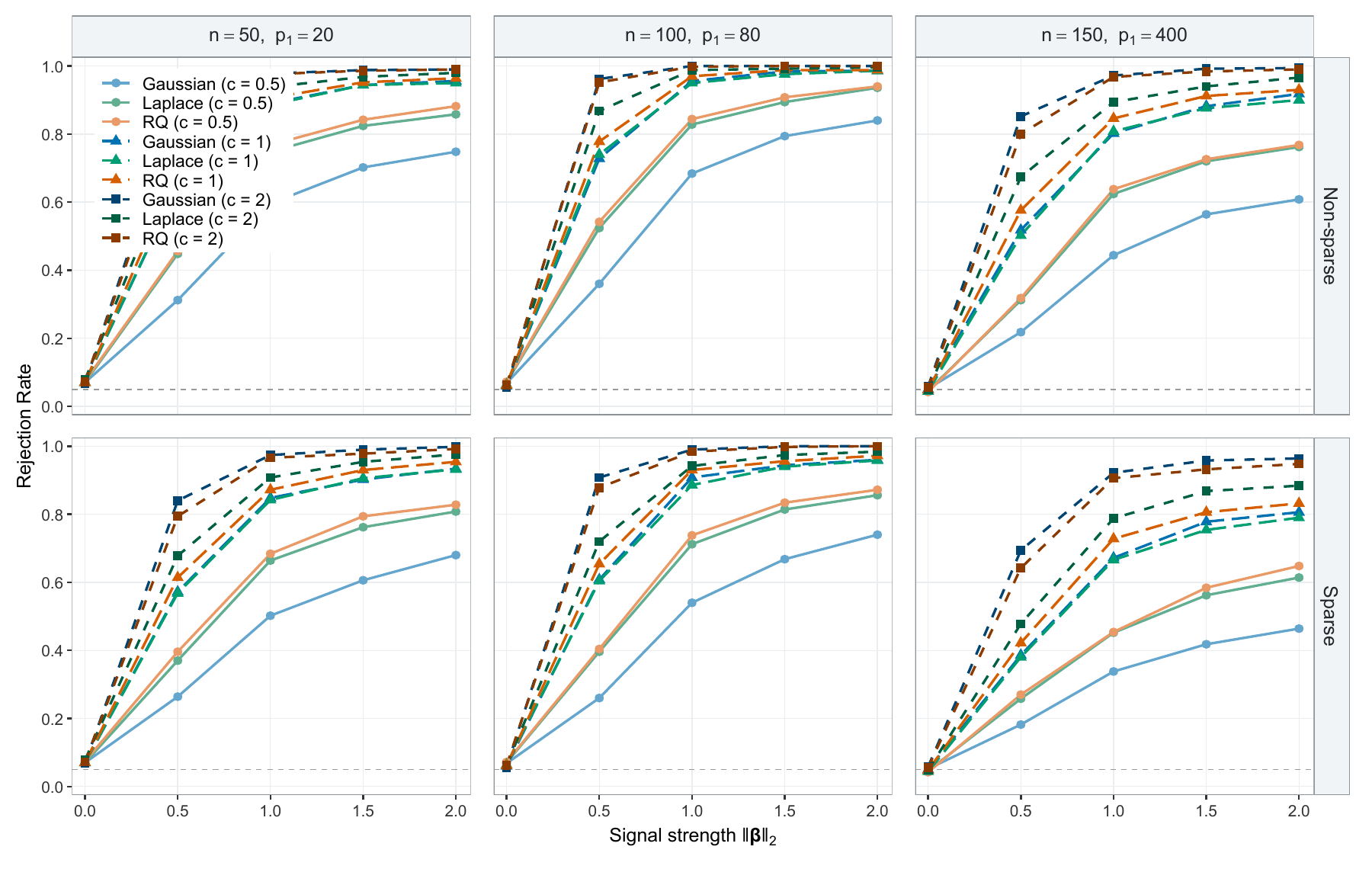}
    \caption{Kernel and bandwidth comparison in Simulation~2 with normal covariates.}
    \label{fig:supp-g2-s2-normal}
\end{figure}

\begin{figure}[!htbp]
    \centering
    \includegraphics[width=0.9\linewidth]{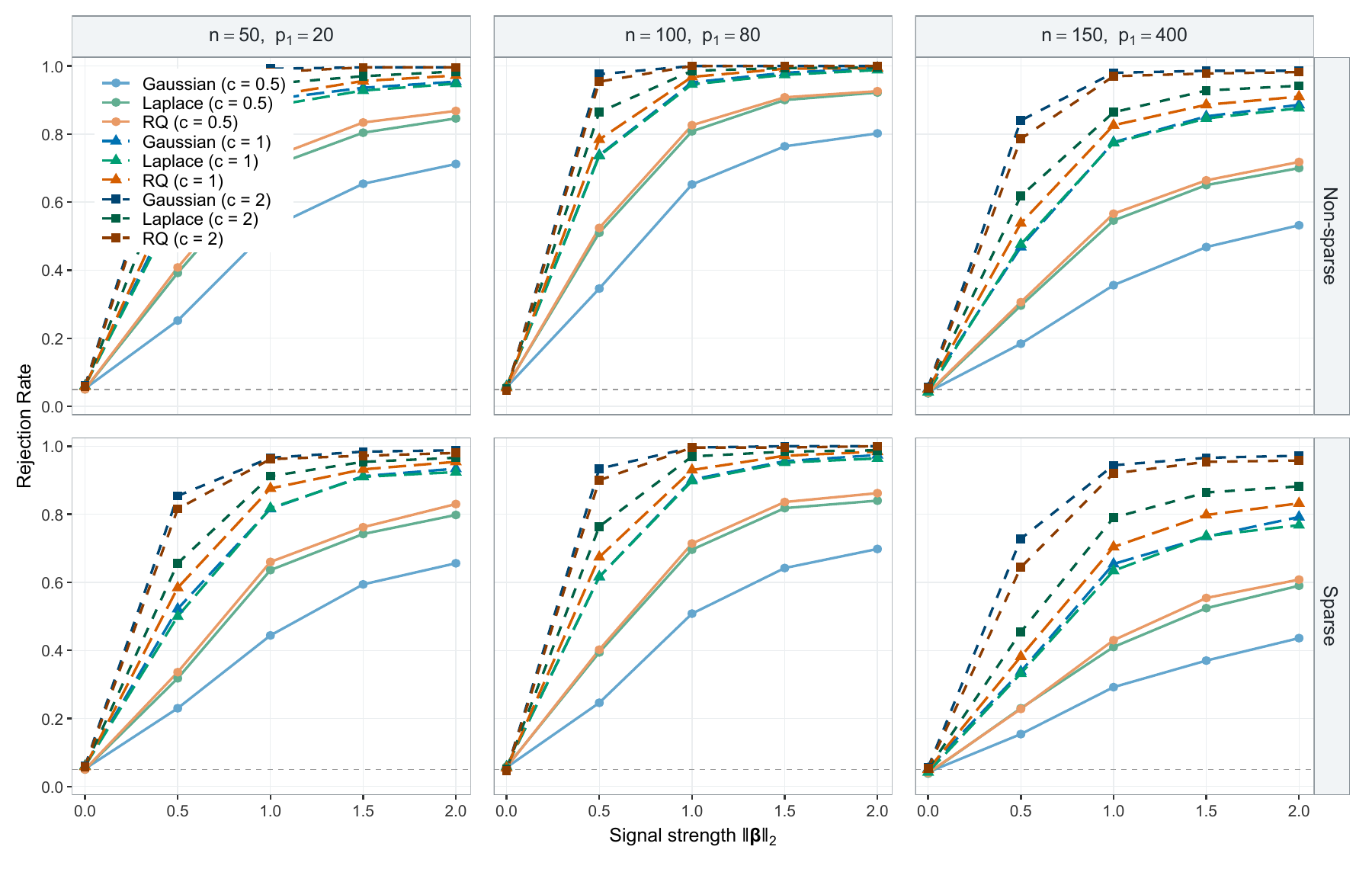}
    \caption{Kernel and bandwidth comparison in Simulation~2 with uniform covariates.}
    \label{fig:supp-g2-s2-uniform}
\end{figure}

\begin{figure}[!htbp]
    \centering
    \includegraphics[width=0.9\linewidth]{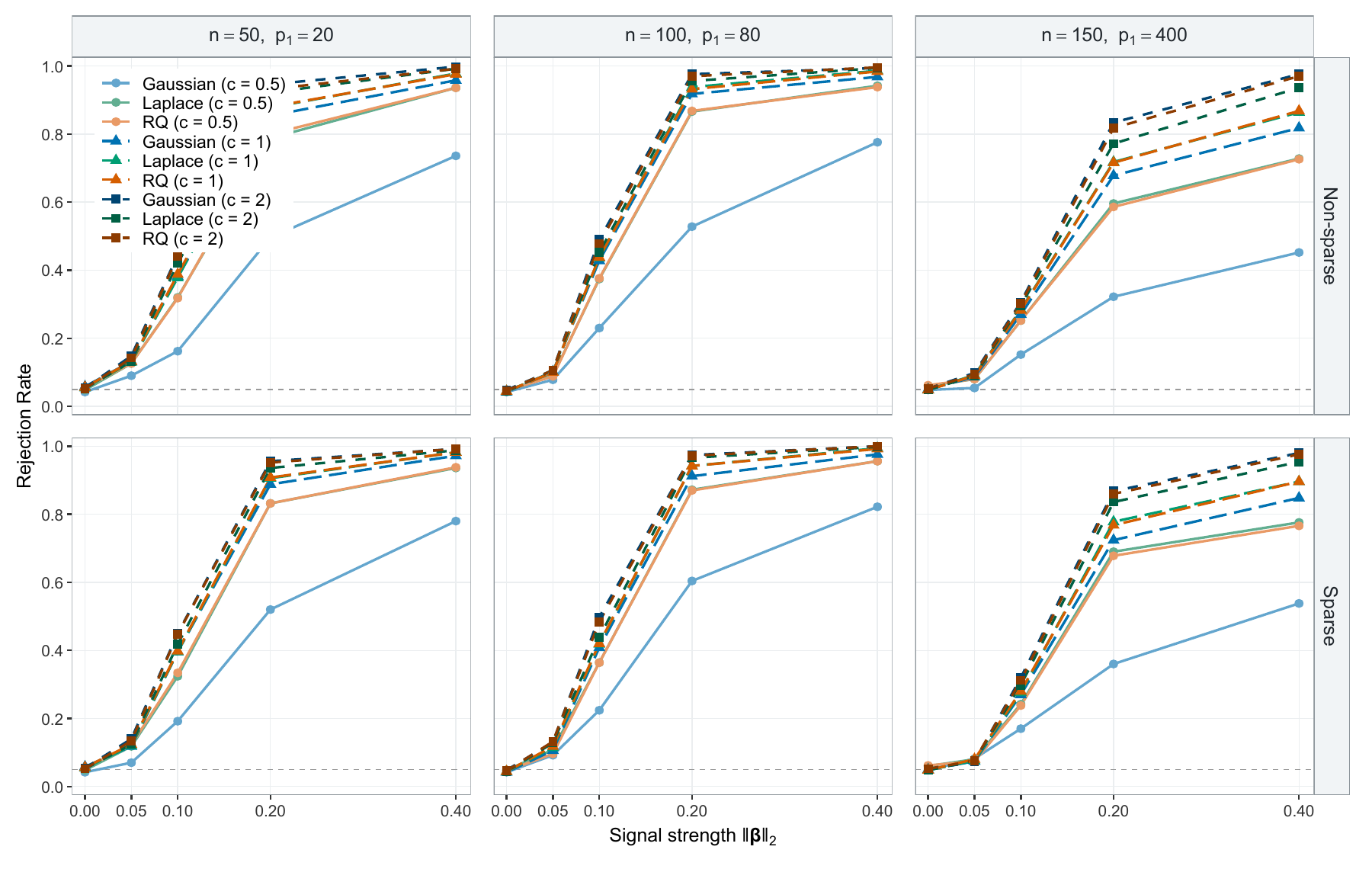}
    \caption{Kernel and bandwidth comparison in Simulation~3 with Bernoulli covariates.}
    \label{fig:supp-g2-s3-bernoulli}
\end{figure}

\begin{figure}[!htbp]
    \centering
    \includegraphics[width=0.9\linewidth]{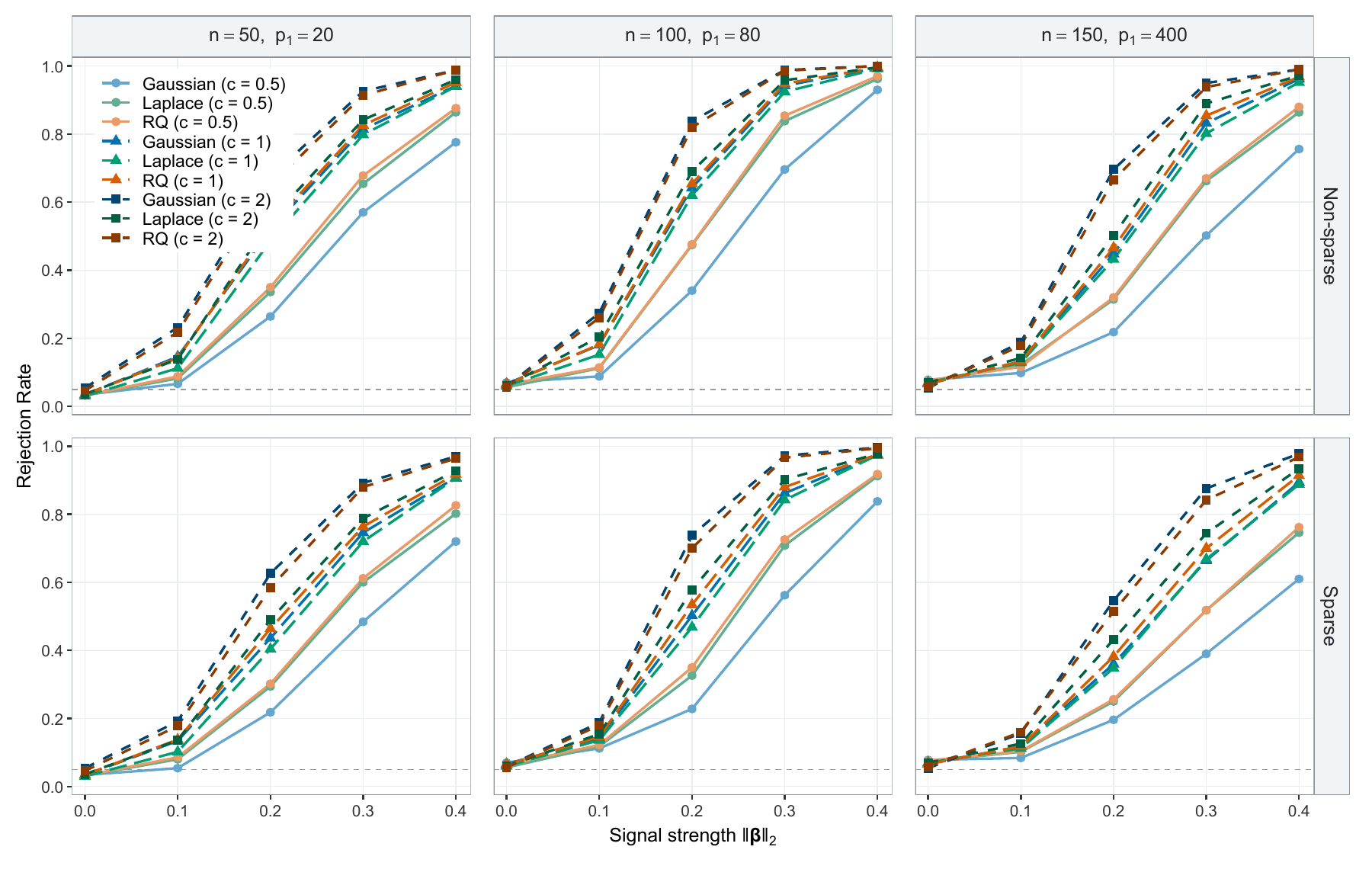}
    \caption{Kernel and bandwidth comparison in Simulation~4 with normal covariates.}
    \label{fig:supp-g2-s4-normal}
\end{figure}

\begin{figure}[!htbp]
    \centering
    \includegraphics[width=0.9\linewidth]{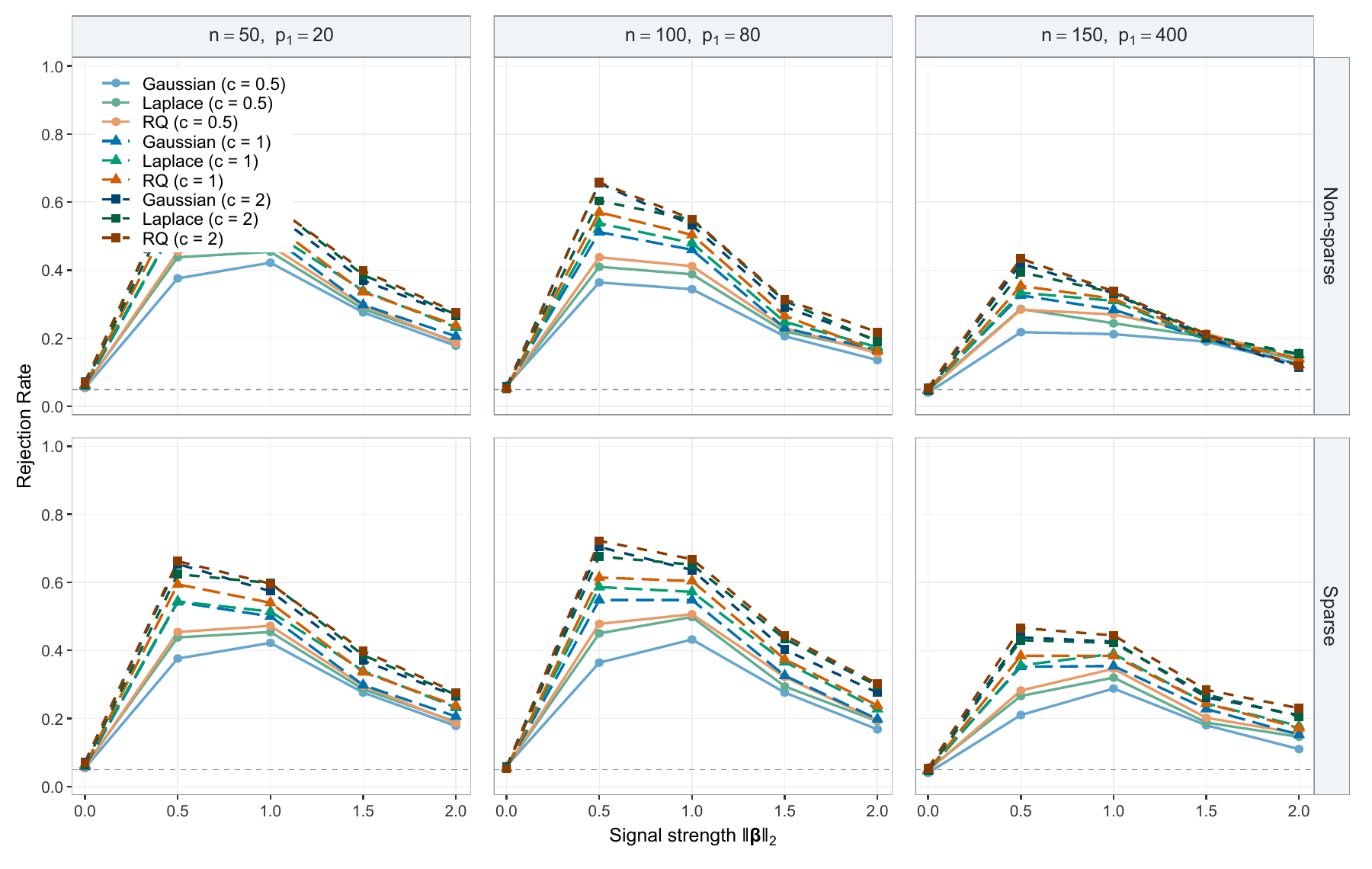}
    \caption{Kernel and bandwidth comparison in Simulation~5 with normal covariates.}
    \label{fig:supp-g2-s5-normal}
\end{figure}

Figures~\ref{fig:supp-g2-s1-normal}--\ref{fig:supp-g2-s5-normal} show that the three kernels yield similar empirical sizes, but their relative power depends on the bandwidth. At the smallest multiplier, the Laplace and RQ kernels generally have higher power than the Gaussian kernel. The Gaussian kernel benefits most from increasing the bandwidth. At the largest multiplier, the Gaussian and RQ kernels have similar power and generally outperform the Laplace kernel.

\subsection{Sensitivity to the Number of Reference Points}\label{sec:supp-reference-points}
For the two non-uniform reference measures $\lambda_{e_1}$ and $\lambda_{e_2}$ in Simulation~4, we approximate the integrals by normalized weighted quadrature on grids of size $1\times4$, $2\times8$, $4\times16$, $8\times32$ and $16\times64$, giving $M\in\{4,16,64,256,1024\}$ reference points. For each replication and reference measure, we select the Gaussian bandwidth by the median rule on the $16\times64$ grid and hold it fixed across grid sizes.

\begin{figure}[!htbp]
    \centering
    \includegraphics[width=0.9\linewidth]{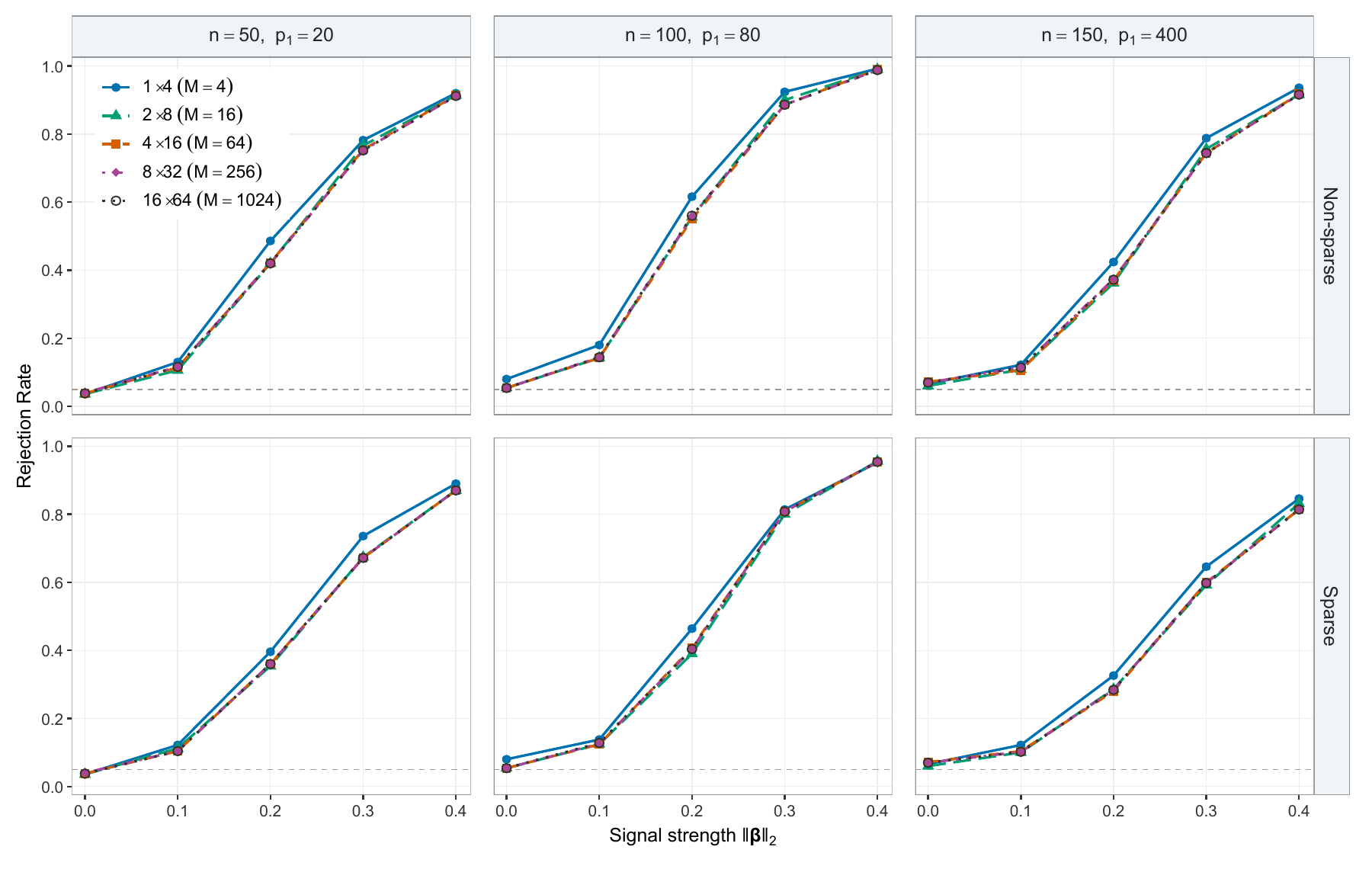}
    \caption{Reference-point sensitivity in Simulation~4 under $\lambda_{e_1}$.}
    \label{fig:supp-ref-e1}
\end{figure}

\begin{figure}[!htbp]
    \centering
    \includegraphics[width=0.9\linewidth]{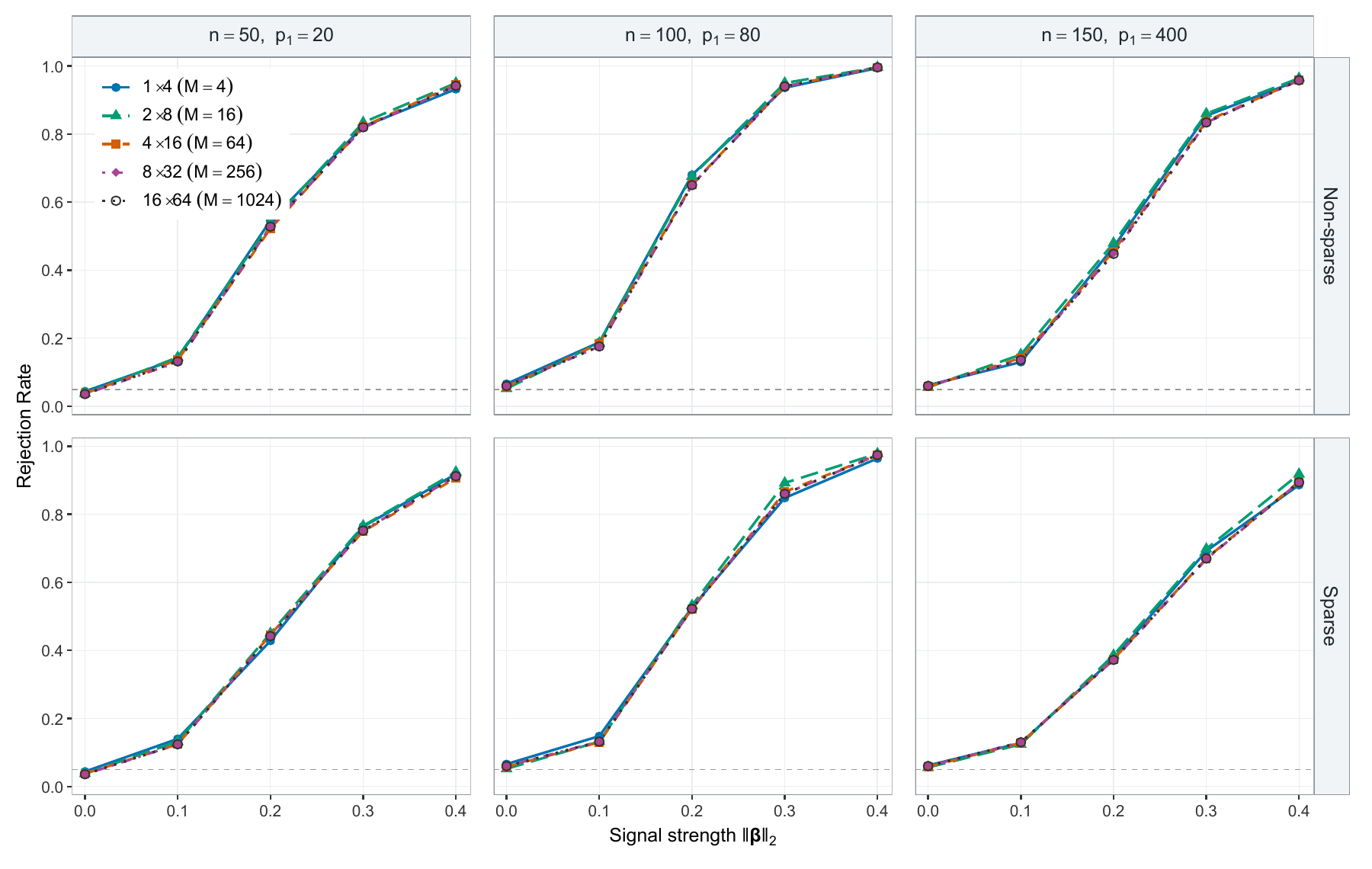}
    \caption{Reference-point sensitivity in Simulation~4 under $\lambda_{e_2}$.}
    \label{fig:supp-ref-e2}
\end{figure}

Figures~\ref{fig:supp-ref-e1} and~\ref{fig:supp-ref-e2} show that a very coarse grid can noticeably affect power. For both reference measures, the rejection rates on the three finest grids nearly coincide. Thus, once the grid is moderately fine, further refinement has little effect on either empirical size or power.

\subsection{Female age-at-death distributions}
\label{sec:mortality}

We examine the joint association of country-level indicators with female age-at-death distributions and assess whether association remains after adjustment for a small screened set. Female death counts for 2021 come from the United Nations World Population Prospects 2024 (\url{https://population.un.org/wpp/}), and the predictors are drawn from the World Bank World Development Indicators (\url{https://datatopics.worldbank.org/world-development-indicators/}).

For each country, female death counts at ages 0--99 and 100+ are normalized to a probability distribution, with the 100+ category coded as age 100. After matching countries and excluding aggregate regions, we retain indicators with at most 20\% missingness, remove countries with more than 10\% missingness across these indicators, and retain nonconstant indicators with at most 10\% missingness in the remaining countries. This yields 165 countries and 548 indicators. Missing predictor values are replaced by column medians, and the columns are standardized. To reduce redundancy before testing, we first select the top 25 candidates in a preliminary Fr\'echet-SIS ranking (Section~\ref{sec_realdata}) and remove two exact linear redundancies from this set. We then remove the variable with the largest variance inflation factor in each of five successive steps, recalculating the factors after each deletion. 

We first apply the proposed global test to all 541 indicators, with only an intercept as the control. The empirical reference measure, Gaussian distance-profile kernel and median bandwidth rule are as in Section~\ref{sec_realdata}. Our method yields that $p=0.000$ under the normal approximation. This provides strong evidence of an aggregate association under that calibration, but does not identify which indicators contribute information after adjustment for others. We therefore proceed to screening and remaining-group tests.

We rank the 541 indicators by increasing marginal general residual sum of squares MGRSS from Fr\'echet-SIS. A smaller MGRSS indicates a closer marginal fit. Let $\mathcal S_d$ contain the first $d$ indicators in this ranking. For each $d=1,\ldots,30$, we include $\mathcal S_d$ and an intercept in the control design and jointly test the other $541-d$ indicators. Thus each test asks whether the remaining group is associated with the distributional response after accounting for the screened controls. Table~\ref{tab:mortality-indicators} combines the ranking with these tests, where the indicator in row $d$ is added to the preceding controls, and the reported $p$-value concerns the entire remaining group, rather than that individual indicator.

\begin{table}[!htbp]
\centering
\begin{threeparttable}
\small
\caption{Screened indicators and remaining-group tests in the 541-indicator panel.}\label{tab:mortality-indicators}\label{tab:mortality-size-path}
\setlength{\tabcolsep}{5pt}
\renewcommand{\arraystretch}{1.05}
\begin{tabular}{@{}rp{11.5cm}r@{}}
\toprule
$d$ & Indicator added to controls (unit) & $p$-values \\
\midrule
1 & Population ages 00-04, female (\% of female population) & $5.99\times10^{-37}$ \\
2 & Birth rate, crude (per 1,000 people) & $1.59\times10^{-19}$ \\
3 & Population ages 0-14 (\% of total population) & $2.73\times10^{-9}$ \\
4 & Population ages 05-09, female (\% of female population) & $2.72\times10^{-9}$ \\
5 & Age dependency ratio, young (\% of working-age population) & 0.0298 \\
6 & Mortality rate, neonatal (per 1,000 live births) & 0.0600 \\
7 & Mortality rate, infant, male (per 1,000 live births) & 0.0182 \\
8 & Universal health coverage (UHC) service coverage index & 0.0091 \\
9 & Fertility rate, total (births per woman) & 0.0051 \\
10 & Mortality rate, infant, female (per 1,000 live births) & 0.0037 \\
11 & Population ages 05-09, male (\% of male population) & 0.0045 \\
12 & Population ages 50-54, female (\% of female population) & 0.0065 \\
13 & Population ages 50-54, male (\% of male population) & 0.0223 \\
14 & Population ages 55-59, female (\% of female population) & 0.0172 \\
15 & Population ages 55-59, male (\% of male population) & 0.0253 \\
16 & Life expectancy at birth, female (years) & 0.0419 \\
17 & Mortality rate, under-5 (per 1,000 live births) & 0.1985 \\
\midrule
18 & Population ages 15-19, female (\% of female population) & 0.2208 \\
19 & Mortality rate, under-5, female (per 1,000 live births) & 0.2571 \\
20 & Population ages 60-64, male (\% of male population) & 0.3213 \\
21 & Population ages 45-49, female (\% of female population) & 0.3823 \\
22 & Population ages 60-64, female (\% of female population) & 0.3977 \\
23 & Survival to age 65, female (\% of cohort) & 0.5210 \\
24 & Life expectancy at birth, total (years) & 0.5442 \\
25 & People using at least basic sanitation services (\% of population) & 0.5927 \\
26 & Population ages 65-69, male (\% of male population) & 0.4950 \\
27 & Population ages 45-49, male (\% of male population) & 0.5004 \\
28 & Adolescent fertility rate (births per 1,000 women ages 15-19) & 0.5856 \\
29 & Population ages 65-69, female (\% of female population) & 0.5567 \\
30 & Population ages 15-19, male (\% of male population) & 0.5884 \\
\bottomrule
\end{tabular}
\end{threeparttable}
\end{table}

The leading indicators describe population age structure, fertility, early-life mortality and health-service coverage. Normalizing death counts removes differences in country size, but not differences in population age composition. The response therefore reflects both the population exposed at each age and the mortality risks at those ages. The high ranks of both male and female age-share indicators suggest shared demographic structure across the predictors. Moreover, life expectancy and mortality indicators summarize aspects of the response itself, so their prominence partly reflects overlapping demographic information.

After adjustment for the first 17 indicators, the remaining-group test gives $p=0.1985$, and all reported values for $d=17,\ldots,30$ exceed 0.05. This is consistent with much of the detectable association being shared with the leading demographic and health indicators. The isolated crossing at $d=6$ ($p=0.0600$), followed by $p<0.05$ for $d=7,\ldots,16$, also shows that the path cannot serve as a simple stopping rule. The set $\mathcal S_{17}$ is thus a descriptive summary of the observed pattern. 

\subsection{Daily taxi-network Laplacians}
\label{sec:taxi}

The New York City Taxi and Limousine Commission provides detailed records on yellow and green taxi trips, including pick-up and drop-off dates, locations, trip distances, payment methods, and passenger counts. These records are available at \url{https:// www.nyc.gov/site/tlc/about/tlc-trip-record-data.page}. The data is analyzed within the \fr regression framework in \cite{Qiu2024} and \cite{liu2026fr}. 
We focus our analysis on the trip records in the Manhattan area over a period of $1092$ days from January 1, 2017, to December 31, 2019, excluding three outlier days. We group the 66 taxi zones in the Manhattan area into 13 regions following the community district profiles in \url{https://communityprofiles.planning.nyc.gov}. Each network is uniquely associated with a $13\times 13$ graph Laplacian, as Example~\ref{ex:02}. 

We collect $15$ covariates, including daily weather information (\url{https://www.wunderground.com/history/daily/us/ny/new-york-city/KLGA/date}), and credit, cash, dispute, MTWT, FS, fare amount, tip amount, tolls amount, trip distance, average passenger count, temperature, wind speed, precipitation, pressure and humidity. All covariates are standardized marginally. Additionally, we add 1000 noise variables generated independently of the observed responses and predictors, and standardize each noise column in the same way. We consider normal, uniform, $t_5$, exponential and mixed noise. The mixed setting contains $250$ variables from each of the other four distributions. Each setting uses one prespecified fixed-seed noise realization.

We examine the joint association between daily taxi networks and their predictors. We write the augmented predictor vector as $\bX=(X_1,\ldots,X_p)^T$, where $p=1015$, the first 15 coordinates are the original predictors, and the remaining 1000 coordinates are noise. We test $H_{0,\mcA}:Y\indep\bX_\mcA|\bX_{\mcA^c}$. For the global test, $\mcA=[p]$ and $(p_1,p_2)=(1015,0)$. For the pure-noise partial test, we set $\mcA=\{16,\dots,p\}$ and $(p_1,p_2)=(1000,15)$ to assess the association of the noise variables with the response conditional on the 15 original predictors. As in the preceding applications, we use the empirical reference measure, Gaussian distance-profile kernel and median bandwidth rule.

\begin{table}[!htbp]
\centering
\begin{threeparttable}
\small
\caption{Taxi-network tests after adding 1000 standardized noise variables.}\label{tab:taxi-tests}
\setlength{\tabcolsep}{12pt}
\begin{tabular}{@{}lrr@{}}
\toprule
Noise & Global $p$ & Noise partial $p$ \\
\midrule
Normal & $2.53\times10^{-160}$ & 0.5614 \\
Uniform & $1.21\times10^{-164}$ & 0.9095 \\
$t_5$ & $5.45\times10^{-195}$ & 0.4918 \\
Exponential & $9.30\times10^{-193}$ & 0.3558 \\
Mixed & $5.54\times10^{-168}$ & 0.8313 \\
\bottomrule
\end{tabular}
\end{threeparttable}
\end{table}

Table~\ref{tab:taxi-tests} reports the results. The global tests are highly significant across all five noise settings, with $p$-values ranging from $5.45\times10^{-195}$ to $2.53\times10^{-160}$. The global tests provide strong evidence of joint association even after 1000 irrelevant variables are added. After adjustment for the original predictors, all five partial tests for the noise group have $p>0.05$ (range 0.3558--0.9095). Thus, the partial tests detect no additional association between the constructed noise group and the network response, consistent with the independence of the noise variables from the observed data by construction.

\end{appendices}

\end{document}